\documentclass[pra,twocolumn,superscriptaddress,showpacs,amsmath,amstex,amssymb,citeautoscript]{revtex4-1}

\newcommand{\vect}[1]{\boldsymbol{#1}}

\usepackage[T1]{fontenc}
\usepackage[utf8]{inputenc}
\usepackage{lipsum}
\usepackage{amsmath}
\usepackage{amssymb}
\usepackage{bbm}
\usepackage{braket}
\usepackage{xcolor}
\usepackage{pifont}
\usepackage[mathscr]{euscript}
\usepackage[shortlabels]{enumitem}
\usepackage[justification=justified]{subcaption}
\usepackage{graphicx}
\usepackage{booktabs}
\usepackage[table]{xcolor}
\usepackage{multirow}
\usepackage{centernot}
\usepackage{lipsum}
\allowdisplaybreaks
\usepackage{float}
\usepackage{graphicx}
\usepackage{dsfont}
\usepackage{comment}
\usepackage[colorlinks=true]{hyperref}
\hypersetup{
    bookmarks=true,         
    unicode=false,          
    pdftoolbar=true,        
    pdfmenubar=true,        
    pdffitwindow=false,     
    pdfstartview={FitH},    
    pdftitle={Twisted superlattices beyond homobilayers: \\ Classification, energetic and geometric band flattening, and candidate materials},    
    pdfauthor={Küppers et al.},     
    pdfsubject={},   
    pdfcreator={},   
    pdfproducer={}, 
    pdfkeywords={} {} {}, 
    pdfnewwindow=true,      
    colorlinks=true,       
    linkcolor=blue, 
    citecolor=blue,        
    filecolor=magenta,      
    urlcolor=blue           
}

\usepackage{bbm}

\newcommand{\equref}[1]{Eq.~(\ref{#1})}
\newcommand{\equsref}[2]{Eqs.~(\ref{#1}) and (\ref{#2})}
\newcommand{\secref}[1]{Sec.~\ref{#1}}
\newcommand{\refcite}[1]{Ref.~\onlinecite{#1}}
\newcommand{\refscite}[1]{Refs.~\onlinecite{#1}}

\newcommand{\tableref}[1]{Table~\ref{#1}}
\newcommand{\appref}[1]{Appendix~\ref{#1}}

\newcommand{\SI}{supplement}
\newcommand{\sbte}{Sb$_2$Te$_3$}
\newcommand{\Ang}{\text{\AA}}
\newcommand{\meV}{\,\text{meV}}
\newcommand{\eV}{\,\text{eV}}

\DeclareRobustCommand{\figref}[1]{%
  \ifvmode                      
    \leavevmode Figure~\ref{#1}%
  \else\ifhmode
    \ifnum\spacefactor>2000     
      Figure~\ref{#1}%
    \else
      Fig.~\ref{#1}%
    \fi
  \else
    Fig.~\ref{#1}%
  \fi\fi}

\newcommand{\sign}{\,\text{sign}}
\renewcommand{\approx}{\simeq}

\newcommand{\ie}{i.e.~}
\newcommand{\eg}{e.g.~}
\newcommand{\sect}[1]{\vspace{0.4em}{\it #1.}---}
\renewcommand{\vec}[1]{\boldsymbol{#1}}

\definecolor{wrongultramarine}{rgb}{1,0.5,0}

\newcommand{\db}{{\delta b}}
\newcommand{\vdb}{{\vect{\db}}}
\newcommand{\vk}{{\vect{k}}}
\newcommand{\vkappa}{{\vect{\kappa}}}
\newcommand{\vq}{{\vect{q}}}
\newcommand{\vv}{{\vect{v}}}
\newcommand{\vc}{{\vect{c}}}
\newcommand{\vG}{{\vect{G}}}
\newcommand{\vP}{{\vect{P}}}

\newcommand{\mbz}{{\mathrm{mBZ}}}

\newcommand{\one}{\mathds{1}}
\newcommand{\ints}{\mathbb{Z}}
\newcommand{\rank}{\mathrm{rank}}
\newcommand{\Order}[1]{\mathcal{O}\!\left(#1\right)}
\newcommand{\nn}{\nonumber}
\newcommand{\sx}{{\sigma_x}}
\newcommand{\sy}{{\sigma_y}}
\newcommand{\sz}{{\sigma_z}}
\newcommand{\trs}{\ifmmode\mathrm{TRS}\else TRS \fi}
\newcommand{\ctz}{\ifmmode C_{2z}\else $C_{2z}$ \fi}
\newcommand{\zb}{\ifmmode\mathrm{ZB}\else ZB \fi}
\usepackage[normalem]{ulem}

\begin{document}

\title{Twisted superlattices beyond homobilayers: \\ Classification, energetic and geometric band flattening, and candidate materials}

\author{Henrie L.~Küppers}
\thanks{These two authors contributed equally.}
\affiliation{Institute for Theoretical Physics III, University of Stuttgart, 70550 Stuttgart, Germany}
\affiliation{Max Planck Institute for Solid State Research, Heisenbergstrasse 1, Stuttgart 70569, Germany}

\author{Bernhard Putzer}
\thanks{These two authors contributed equally.}
\affiliation{Institute for Theoretical Physics III, University of Stuttgart, 70550 Stuttgart, Germany}

\author{Mathias S.~Scheurer}
\affiliation{Institute for Theoretical Physics III, University of Stuttgart, 70550 Stuttgart, Germany}

\begin{abstract}
	Engineering flat bands by hybridizing electronic pockets through the stacking and twisting of two-dimensional materials has seen remarkable progress in recent years. Thus far, the main focus has been on small twist angles and stacks of either identical materials or materials with the same symmetries and very similar band structures, most notably twisted multi-layer graphene or twisted transition metal dichalcogenides. Driven by the remarkably large space of possibilities, we here systematically study the opportunities provided by moiré superlattices of two different materials, with in general different band structures, symmetry groups, and lattice constants, also allowing for twist angles of arbitrary size. We start with a general classification of regions in parameter space with an asymptotically crystalline band structure description and show that they all fall into a finite number of classes based on the structure of the underlying continuum model. We distinguish two different mechanisms of band flattening---energetic and geometric. The latter is universally determined by the geometry of the lattice and the high-symmetry momentum points with active bands.
	In contrast, the former is less universal as it depends on energetic details and can be reached by tuning a gate voltage or twist angle to ``magic’’ values. We demonstrate that the geometric band flattening is reproduced in tight-binding models, even when lattice relaxation is included, and prove that it can be accompanied by non-trivial quantum geometry and topology. Finally, we identify multiple candidate material combinations, using systematic database screenings and large-scale first principles calculations. We hope that our work will set the stage for future experiments exploring the rich physics of these exotic flat-band moiré systems.
\end{abstract}

\maketitle

\section{Introduction}
Since the experimental discovery \cite{Cao2018Apr1,Cao2018Apr2} of correlated physics when two graphene sheets are twisted against each other by an angle $\theta$ close to the ``magic angle’’ of about $1^\circ$, the field of ``twistronics’’ has become an integral and very active part of condensed matter research \cite{Andrei2021Mar,Nuckolls2024Jul,Yang2026Aug}. Similar to the second very active “players” in the field, the frequently studied twisted transition metal dichalcogenides \cite{PhysRevLett.122.086402,Wang2020Aug}, graphene has its low-energy degrees of freedom in the vicinity of the $K$ (and $K’$) points in its hexagonal Brillouin zone. Although the lattices are technically only commensurate and a moiré band structure is only well defined at certain discrete twist angles, expanding the bands around $K$ and $K’$ effectively creates a continuum theory, that is controlled for small energies and $\theta$, and allows for a band structure description for continuously varying $\theta$ \cite{lopesdossantosGrapheneBilayerTwist2007,meleCommensurationInterlayerCoherence2010,Bistritzer2011,lopesdossantosContinuumModelTwisted2012,balentsGeneralContinuumModel2019}. Intuitively, this is because the continuum approximation does not ``resolve’’ the underlying microscopic graphene lattices anymore and instead focuses on the moiré scale. Additional advantages of such continuum models are that the computation of the moiré band structure is computationally cheaper than the full diagonalization of a large tight-binding unit cell for small $\theta$ and that they also only depend on a few parameters, revealing the universal aspects of the band structure; this is why continuum models have become the central tool to capture electronic moiré band structures at small twist angles.

Apart from these most frequently studied $K$-point materials, there are also studies where layers with pockets at different high-symmetry points (HSPs) have been studied \cite{Kariyado2019,PhysRevB.104.125427,Kennes2020Feb,Kariyado2023,eugenio2023twisted,PhysRevB.104.035136,PhysRevB.105.165422,PhysRevResearch.3.033156,Lian2020,Wang2024,Cano2021,Fujimoto2022,PhysRevB.109.085104,PhysRevB.110.125143}. Most recently, twisted $M$-point materials, as could potentially be realized in twisted group IV and IVB TMDs \cite{Calugaru2025,Lei2025}, kagomé metals \cite{Ingham2025} or transition metal carbides \cite{l88b-67d2}, are attracting an increasing amount of attention \cite{de2025role,li2025emergent,cualuguaru2026mixed, vasiliou2026hidden,park2026intervalleycoherenceflavorpolarization,klebl2026extendedswavesuperconductivitympoint}. However, by and large, the main focus has been on twisted homobilayers, i.e., twisting two identical materials or two materials with at least the same symmetries and active pockets around the same HSPs, and in almost all cases \cite{Pal2019,Scheer2022,Li2025Supermoire} for small twist angles. While there are multiple studies where a structurally distinct substrate acts to create a potential modulation in another system, see, e.g., \cite{Wallbank2013,Leech2016,Scheer2023Kagome,Lu2022,Crepel2023,Ye2023,Chen2025,Wu2022,Sarma2025}, the studies focusing on the active band hybridization of two compounds with different symmetries and/or active pockets around different HSPs are much rarer. Apart from \refscite{Zhang2014,Dunbrack2022}, where the hybridization of topological insulator surface cones with graphene was studied in a continuum model, \refcite{PhysRevB.110.125143} provides an exception which is particularly relevant to us: it specifies the conditions under which an approximate band structure description in the form of a continuum model becomes possible, even when the Bravais lattices of the constituent materials differ; this will form the starting point of our analysis here.

Given two Bravais lattices and that the relevant low-energy electronic degrees of freedom are in the vicinity of a non-empty set of HSPs in each layer, there are discrete sets of lattice ratios $\eta=\eta^*$ and of twist angles $\theta=\theta^*$ in the vicinity of which an approximate crystalline description within a continuum model with sizeable moiré reconstruction emerges. For this reason, we refer to these sets $(\theta^*,\eta^*)$ as crystalline reference points (CRPs) \cite{PhysRevB.110.125143}. We here perform a systematic classification of all such CRPs based on the structure of the resultant continuum models. We show that, despite the vastly different twist angles and lattice ratios, many CRPs are described by continuum models of the same form and thus belong to the same class. Since approaching the CRP corresponds to reducing the effective moiré Brillouin zone (mBZ), the moiré bands become more and more flat. While the ratio $\eta$ is set by the materials under consideration, one can vary the twist angle $\theta$, which is thus expected to give rise to a minimal bandwidth for $\theta$ near $\theta^*$. Since the origin of this effect can be understood geometrically from the position of the HSPs and the Brillouin zones of the constituent materials, we refer to these angles as ``geometric magic angles’’ (GMAs). Note the difference to the magic angle \cite{Bistritzer2011} of twisted bilayer graphene, which is associated with a fine tuning of energy scales; in some of our model calculations, we also identify these ``energetic’’ band flattening effects, both upon tuning the twist angle and upon tuning the displacement field; the latter is naturally understood by noting that the displacement field can tune the relevant pockets of the heterobilayer to be in resonance.

We also study large-scale tight-binding models to verify that the band flattening near GMAs is a robust phenomenon beyond continuum models that also survives lattice relaxation. Since the band flattening is related to the shrinking of the mBZ and, thus, the divergence of a moiré length scale, one could naively expect that this can only lead to ``atomic flat bands’’, i.e., bands without any form of quantum geometry or even non-trivial topology. However, as we show using analytical arguments and performing large-scale continuum-model calculations, this is not the case---the bands can retain quantum geometry and even finite Chern numbers upon approaching a GMA.
Finally, we perform high-throughput screenings of material databases and identify a list of candidate material combinations that could be used to realize specific CRPs and their associated rich flat-band physics. We verify and illustrate their properties using first principles calculations for selected material combinations.

The remainder of this article is organized as follows. Section \ref{continuum model} introduces our formalism and presents our general classification of CRPs and continuum models. The tight-binding and relaxation calculations can be found in \secref{TightBindingRelaxation}, while \secref{sec:topological-flat-bands} focuses on the topological properties when a GMA is approached. Finally, \secref{Candidates} discusses candidate material combinations. A summary and outlook can be found in \secref{SummaryConclusion}.

\section{Classification}\label{continuum model}
Continuum models, such as the well-known Bistritzer-MacDonald model \cite{lopesdossantosGrapheneBilayerTwist2007,meleCommensurationInterlayerCoherence2010,Bistritzer2011,lopesdossantosContinuumModelTwisted2012,balentsGeneralContinuumModel2019} for twisted bilayer graphene, describe the properties of hybridized bilayers on moiré scales at a fraction of the computational cost of large-scale tight-binding or DFT calculations; they also allow for continuous tuning of the twist angle between the layers, without running into commensurability issues and typically only depend on few parameters. As such, they provide the most universal and effective description of moiré band structures and will thus be used as the starting point for our classification. To this end, we will employ the general scheme some of us introduced in \refcite{PhysRevB.110.125143} to construct effective continuum models for twisted heterostructures of arbitrary lattices with electron pockets at arbitrary HSPs. Here, we briefly review the construction and fix our notation. More details can be found in \appref{app:continuum-model}.

\subsection{Setup and continuum models}
The reciprocal lattices in the individual layers $\ell\in \{1,2\}$, which are twisted against each other with a relative angle $\theta$, are denoted by $\Lambda_\ell(p)$. Since we are not limited to bilayers with equal lattices, we account for a relative lattice constant mismatch with the scaling factor $\eta$ \footnote{Depending on the types of Bravais lattice involved, $\eta$ can have multiple components.} and collect both parameters in $p=(\theta, \eta)$. The low-energy states of layer $\ell$ are located around HSPs $\vP_\ell^j(p)$ of the (rotated) Brillouin zone. To keep the notation as simple as possible, we will first build the framework for a single pocket in each layer, dropping the $j$ label, and only later discuss the interplay of simultaneous reconstructions at multiple HSPs.
We expand all momenta as $\vkappa = \vP_\ell + \vq$ with small patch momentum $\vq$ obeying $|\vq| < \Omega$. Since each layer has discrete rather than continuous translational invariance, tunneling processes between the layers only conserve momentum up to a reciprocal lattice vector. As such, a state with momentum $\vkappa = \vP_1 + \vq$ in layer 1 couples to a state at $\vkappa' = \vP_2 + \vq'$ in layer 2 only if $\vkappa + \vG_1 = \vkappa' + \vG_2$ for some $\vG_\ell \in \Lambda_\ell(p)$. In terms of the patch momenta, this requires $\vP_1 + \vG_1$ and $\vP_2 + \vG_2$ to coincide up to the small difference $\vq - \vq'$, \ie up to the size of the patch.

\begin{figure}[tb]
	\centering
	\includegraphics[width=\linewidth]{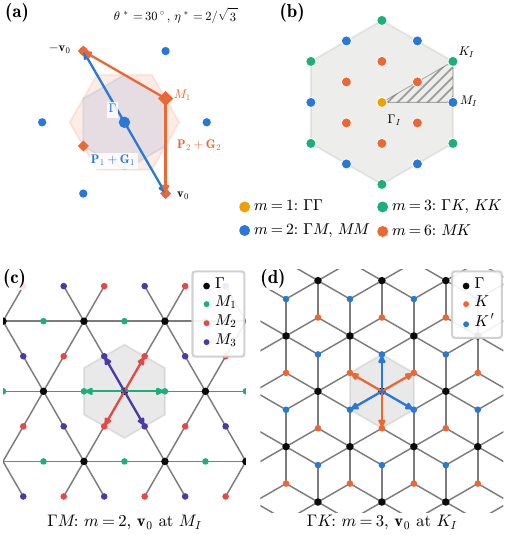}
	\caption{(a) Momentum match of a single $\Gamma M_1$ pocket pair of two triangular lattices at the CRP $\theta^* = 30^\circ$, $\eta^* = 2/\sqrt{3}$. Circles are the tunneling momenta $\vP_1 + \vG_1$ of layer 1 (blue, $\vP_1 = \Gamma$), diamonds those of layer 2, $\vP_2 + \vG_2$ (orange, $\vP_2 = M_1$), together with the Brillouin zones of both layers. Where a circle and a diamond coincide, momentum is matched exactly; the arrows mark the two leading channels $\vP_1 + \vG_1 = \vP_2 + \vG_2 = \pm\vv_0$, whose length $|\vv_0|$ equals that of the shortest reciprocal lattice vector of layer 1. (b) Positions of $\vv_0$ in the Wigner-Seitz cell of a hexagonal $I$ that are realized by two triangular lattices, colored by the joint order $m$ of the respective pocket pairs; the irreducible wedge is shaded. (c), (d) Leading-order momentum-space lattices of the $\Gamma M$ and the $\Gamma K$ reconstruction of two triangular lattices, including all symmetry related pockets. Sites are the states $\ket{\vq, \ell}$ of the respective pocket, bonds are the leading channels with amplitude $T(\vv_0)$, and the arrows mark the momentum transfers $\vdb_v$ from one site to its partners in the other layer. The shaded hexagon is the mBZ, placed such that every pocket sits at the HSP of matching order. The three $\Gamma M_i$ chains glued at the common $\Gamma$ sites form a triangular Lieb lattice (c), the $\Gamma K$ and $\Gamma K'$ pairs together a dice lattice (d).}
	\label{fig:crp-overview}
\end{figure}

Assuming that the interlayer tunneling amplitude $T(\vkappa + \vG_1)$ associated with this process decays rapidly with $|\vkappa + \vG_1|$ [see \appref{app:continuum-model} for details], only the first few shells of $\vG$ vectors contribute with relevant amplitudes. Within any finite amount of these shells and for small $\Omega$, such momentum coincidences become exact at a discrete set of isolated points $p^*=(\theta^*, \eta^*)$ in parameter space, at which the set of matched momenta
\begin{equation}\label{eq:def-V}
	V = \left(\vP_1 + \Lambda_1\right)\cap\left(\vP_2 + \Lambda_2\right)
\end{equation}
contains a non-zero momentum. We refer to such points as \textit{crystalline reference points} (CRPs). The reason we explicitly exclude the trivial case $V=\{\bf 0\}$ is that it merely describes a direct coupling of the two pockets without momentum transfer, \ie without moiré reconstruction. \figref{fig:crp-overview}(a) shows such a CRP for a single $\Gamma M_1$ pocket pair of two triangular lattices at $\theta^* = 30^\circ$ and $\eta^* = 2/\sqrt{3}$: the tunneling momenta $\vP_1 + \vG_1$ of layer 1 and $\vP_2 + \vG_2$ of layer 2 coincide at $\pm\vv_0$, the two shortest elements of $V$.

As the example already suggests, generically, such reconstructions can appear at a non-trivial set of twist angles, which do not need to be small nor simple fractions easily anticipated by the lattice rotational symmetry (as opposed to $30^\circ$ in our current example). We will discuss several such cases below, see \tableref{tab:materialcandidates}, and also refer to \tableref{triangular lattices characterisation} for the leading (i.e., with smallest $|\vec{v}_0|$) CRPs of two triangular Bravais lattices. In \appref{TwoSquareDetails}, we also discuss two square lattices.

A CRP sets the anchor for the continuum model, which is constructed for nearby lattice parameters $\theta = \theta^* + \epsilon_\theta$ and $\eta = \eta^*(1+\epsilon_\eta)$ with $|\epsilon_\theta|, |\epsilon_\eta| \ll 1$. Without loss of generality, we can assign the detuning to layer 2, whose reciprocal lattice points are transformed by $R_\epsilon =\one + \mathcal{D} + \Order{\epsilon^2}$ with
\begin{equation}
	\mathcal{D} = \epsilon_\eta \one + \epsilon_\theta (-i\sy).
\end{equation}
A tunneling process now scatters patch momenta $\vq$ in layer 1 to $\vq' = \vq - \vdb_v$ in layer 2, with the small momentum transfer
\begin{equation}\label{eq:def-db}
	\vdb_v = \mathcal{D} \vv,
\end{equation}
for $\vv \in V$. Each coincident momentum provides its own coupling channel; however, in practice the associated amplitude $T(\vq + \vv)  \approx T(\vv)$ is small for large $|\vv|$ and only a small subset of $V$ contributes---the key reason (on top of additional symmetry constraints) why the continuum model only depends on a few parameters. The corresponding $\vdb_v$ define the mBZ, and the number of linearly independent $\vdb_v$ is the dimension of the reconstruction.

The resulting continuum model can conveniently be viewed as a hopping model in momentum space \cite{Bistritzer2011}. A state with patch momentum $\vq$ in layer 1 is scattered to $\vq - \vdb_v$ in layer 2, from where it can return to layer 1 at $\vq - \vdb_v + \vdb_{v'}$, and so on. Repeated tunneling thus connects $\vq$ only to a discrete set of momenta, which form the sites of a lattice in momentum space. Its two sublattices are the two layers, and the $\vdb_v$ are the bonds connecting them, with hopping amplitude $T(\vv)$.
Schematically, the tunneling part of the Hamiltonian reads
\begin{equation}\label{eq:schematic-ham}
	H_{\rm inter} = \sum_{\vq}\sum_{\vv\in V} T(\vv)\, \ket{\vq - \vdb_v, 2}\bra{\vq, 1} + \text{h.c.},
\end{equation}
where $\ket{\vq, \ell}$ denotes a state with patch momentum $\vq$ in layer $\ell$. \figref{fig:crp-overview}(c) and (d) show two examples; in \secref{sec:crp-characterization} we will discuss how these ``momentum-space lattices'' can be constructed systematically.

\subsection{Geometric magic angles}\label{sec:geometric-magic-angles}
The momentum transfers \eqref{eq:def-db} are proportional to the distance from the CRP. Given two lattices with appropriate scale ratio $\eta^*$, tuning the relative twist angle $\theta\rightarrow\theta^*$ shrinks the $\mbz$ to a point, while the tunneling amplitudes $T(\vv)$ remain finite. This has a simple but far-reaching consequence on the band structure. The only momentum dependence of the continuum moiré Hamiltonian enters with the single layer dispersions $\epsilon_\ell(\vec{q})$ of the respective patch, and how they vary over the $\mbz$. For bands within a fixed energy window around the Fermi level, this is expected to imply that the bandwidth is bounded by the maximal group velocity $v^\mathrm{max}$ within the mBZ times the size of the latter, \ie
\begin{equation}
	\omega \leq v^\mathrm{max}|\vdb|\rightarrow 0,
\end{equation}
and the bands become flat upon approaching $\theta^*$.

We thus describe a mechanism which generically leads to flat bands upon approaching a CRP. We call the corresponding angles $\theta^*$ \textit{geometric magic angles} (GMAs), since the flatness is dictated by pure geometry of the reciprocal lattices alone and, in particular, does not depend on fine-tuned ratios between kinetic and potential energy scales. This is to be strictly contrasted with the magic angles known in twisted bilayer graphene \cite{Bistritzer2011}, which occur when the ratio of intra- and interlayer energy scales are fine-tuned to specific ratios. At finite distances from GMAs, there can also be such energetic magic angles, as we will see below.

Another important point to mention is that, depending on the dimension of the reconstruction, \ie the independent $\vdb_v$, the bands either flatten in all directions at GMAs in the case of a full two-dimensional (2D) reconstruction, or only along one direction if there is a single $\vdb_v$ (or multiple linearly dependent ones, \eg $\vdb$ and $-\vdb$). In this case we find flat bands along $\vdb$ while the other direction is still dispersive. We will see examples of all of these cases below and further show that GMAs can retain non-trivial quantum geometry and topology.

\subsection{Characterization of CRPs}\label{sec:crp-characterization}
As argued in the previous sections, many properties of the moiré reconstructions do not depend on the exact twist angle but rather are determined by the nearby CRP, which will be characterized exhaustively in this section. All lattices and HSPs are considered in the lab frame at some $p=p^*$. By definition of a CRP, $V$ in \equref{eq:def-V} contains at least one non-zero momentum and much of the relevant physics is determined by the few elements of $V$ closest to the origin. As we show now, the structure of $V$ is almost entirely fixed by the coincident reciprocal lattice
\begin{equation}
	I = \Lambda_1\cap\Lambda_2. \label{DefinitionI}
\end{equation}
When considering the difference of two elements of $V$, the HSPs in \equref{eq:def-V} cancel and the result lies in both reciprocal lattices and thus in $I$. Adding an element of $I$ to an element of $V$ always produces another element of $V$, therefore
\begin{equation}\label{eq:V-set-shift}
	V = \vv + I,
\end{equation}
for any $\vv \in V$. For instance, in \figref{fig:crp-overview}(a), $V$ is the set of points where a circle and a diamond coincide (only two such points are visible in the figure).
$I$ is the intersection of two Bravais lattices and thus is itself a Bravais lattice of rank $r\leq 2$ with basis $\left(\vc_1, \dots, \vc_r\right)$. $V$ inherits its discreteness via \equref{eq:V-set-shift}. In two dimensions, $r=2$ corresponds to full commensurability of the two lattices right at the CRP. $I$ inherits all rotational symmetries shared by both lattices; for two square or two triangular lattices it is thus of the same type and an $r=1$ reconstruction is excluded. In contrast, $r=1$ corresponds to partial commensurability and can only occur if \ctz is the only in-plane rotation shared by both lattices, as is the case when a square lattice is twisted against a triangular lattice. Finally, $r=0$ corresponds to the fully incommensurate case, i.e., $I =\{0\}$ at finitely many shells. With the pockets located at HSPs, $I =\{0\}$ can only ever lead to $V=\emptyset$ or $V=\{0\}$, and thus cannot host moiré physics, which also motivates the definition of at least one non-zero momentum in \equref{eq:def-V}. In the following, we will keep $r$ general, but keep in mind that the only non-trivial cases are $r=1$ and $r=2$.

The shifts in \equref{eq:V-set-shift} are strongly constrained. To see this, we define the order $m_\ell$ of an HSP $\vP_\ell$ as the smallest integer such that $m_\ell \vP_\ell \in \Lambda_\ell$ and the joint order $m$ of a pocket pair, as the least common multiple, $m=\mathrm{lcm}(m_1, m_2)$. Multiplying any $\vv \in V$ by $m$ lands in both lattices, \ie $m\vv \in I$, and
\begin{equation}
	\vv = \sum_{i=1}^r \alpha_i \vc_i, \qquad \alpha_i = \frac{j_i}{m}, \label{vDefinition}
\end{equation}
where $j_i \in \ints$ and the fact that $m$ is the smallest such integer implies that $m$ and $j_i$ are coprime, i.e., $\gcd(m, j_1, \dots, j_r) = 1$. As a canonical representative, we choose the shortest $\vv\in V$, denoted as $\vv_0$, which also sets the dominant tunneling amplitude $T(\vv_0)$. This is equivalent to folding any element of $V$ back into the Wigner-Seitz (WS) cell of $I$.

Crucially, this leaves only finitely many possibilities. In two dimensions, every HSP has order $m_\ell \in \{1, 2, 3\}$ such that the joint order is restricted to $m \in \{1, 2, 3, 6\}$. Together with the coprime condition, $\vv_0$ can only sit in a few isolated locations in the WS cell of $I$. Unless the Hamiltonian explicitly breaks rotational symmetries of the lattice, $\vv_0$ can further be reduced to the irreducible wedge of the WS cell. All other positions are equivalent and originate from symmetry related pocket pairs (\eg $K'$ instead of $K$ or $M_2$ instead of $M_1$ in the hexagonal case). Every CRP is thus characterized by the symmetry of $I$ and one of a handful of positions of $\vv_0$ in its irreducible wedge, that together with the size of $I$'s lattice vectors define $\lvert\textbf{v}_0\rvert$.
As the tunneling matrix element $T(\vq)$ decays with increasing $\lvert\vq\rvert$, moiré reconstructions near short‑period commensurabilities, where the reconstructed superlattice $I$ has short basis vectors, are expected to exhibit a stronger reconstruction. Since no assumption on the lattice types, the twist angle, or the lattice mismatch has entered, this classification is complete: any moir\'e reconstruction in the vicinity of a CRP falls into one of these classes, whose dimension and momentum-space lattice we work out in the following.

To provide an example, for hexagonal $I$, realized by two triangular lattices, all possible positions of $\vv_0$ are shown in \figref{fig:crp-overview}(b). Within the irreducible wedge, only four of them are unique, $\Gamma_I$, $M_I$, $K_I$, and $K_I/2$, one for each joint order $m = 1, 2, 3, 6$.

\subsubsection{Dimension of the reconstruction}
The position of $\vv_0$ in the WS cell directly determines the number $n_0$ of equi-norm vectors that contribute at leading order in $T(\vv_0)$ and, via \equref{eq:def-db}, the nature of the reconstruction. Let us illustrate this with a $\Gamma K$ reconstruction in the hexagonal case. The joint order of these pockets is $m = 1\times 3$ and $\vv_0$ is located at the $K_I$ point of the WS cell of $I$, see \figref{fig:crp-overview}(b). There is a total of $n_0=3$ equi-norm vectors, corresponding to the three copies of $K_I$ in the WS cell in \figref{fig:crp-overview}(b), and the leading-order reconstruction is immediately 2D. A reconstruction of order $m=2$, \eg $\Gamma M$ or $MM$, in contrast only has $n_0=2$, with $\vv_0 \in \{M_I, -M_I\}$, since $M_I$ appears twice in \figref{fig:crp-overview}(b). A single pocket pair therefore gives a one-dimensional (1D) reconstruction with symmetric momentum transfers $\pm\vdb$ to leading order.

Such a 1D reconstruction does not necessarily remain 1D, even when focusing on the leading order $\vv_0$. The symmetry images of the two HSPs are in general expected to host low-energy modes as well, and the corresponding pocket pairs reconstruct simultaneously. For the $\Gamma M$ reconstruction this already restores the 2D physics [\figref{fig:crp-overview}(c)]: $M_1$ couples to $\Gamma$ via $\pm\vdb$, but since $\Gamma$ is invariant under rotations, the same modes at $\Gamma$ also couple to the symmetry related $M_2$ and $M_3$ via $\pm C_3\vdb$ and $\pm C_3^2\vdb$, which yields linearly independent momentum transfers and hence a 2D reconstruction. This argument does not transfer to $MM$, where only $M_iM_i$ pairs couple (there is no analogue of the $M_1 \rightarrow \Gamma \rightarrow M_2$ process) such that the leading-order reconstruction consists of three decoupled 1D chains. Restoring the 2D character then requires the first subleading channels $T(\vv_1)$, with $|\vv_1|$ the second-shortest length occurring in $V$ \cite{Calugaru2025,Lei2025,Ingham2025}.

Generally, the dimension of the reconstruction is always $\rank\, I$ via \equref{eq:V-set-shift}, when sufficient subleading orders are included, even for a single pocket in each layer. However, depending on the decay behavior of the respective amplitudes $T(\vv)$, those corrections might be suppressed and the system can appear quasi $r_l$-dimensional, with $r_l<\rank\, I$; note that both $r_l=0$ and $r_l=1$ are possible here. The general strategy to capture the full dimensionality is to keep adding bonds, $T(\vv_0), T(\vv_1), \dots$ until the network is connected and there are no isolated clusters of momentum states. In all considered examples, this happens at the first subleading order.

No matter how many subleading channels are taken into account, the reconstruction remains crystalline to any order: since $V$ is a shifted copy of the lattice $I$, see \equref{eq:V-set-shift}, any two momentum transfers differ only by a lattice vector, and all channels connect the same discrete set of momenta. Subleading channels do not generate new momentum states, they merely add longer-range bonds between the existing ones and can be thought of as next nearest neighbor (and beyond) hoppings in the language of the momentum-space hopping model of \equref{eq:schematic-ham}. It is hence natural to introduce lattices in momentum space, which define the discrete momenta between which electrons can scatter.

\begin{table*}[tb]
	\centering
	\caption{Momentum-space lattices at leading order, \ie keeping only the $n_0$ channels of length $|\vv_0|$, for all pocket combinations of square and triangular lattices. The column ``$\vv_0$ at'' gives the position of $\vv_0$ in the Wigner-Seitz cell of $I$, with $\Gamma_I$ denoting its center; for $\rank\, I = 1$ the two signs correspond to the two symmetry related pocket pairs (\eg $\Gamma K$ and $\Gamma K'$). The column ``valleys'' counts the decoupled sets of pockets that remain disconnected to all orders in the tunneling and hence reconstruct independently. The last two columns give the lattice formed by a single pocket pair and the lattice obtained when all symmetry images of both pockets carry low-energy states. ``Lieb'' denotes a lattice with additional sites on its bond midpoints ($M$ on the triangular lattice for $\Gamma M$, $M$ on the $KK'$ honeycomb for $MK$, and $X$ on the square lattice for $\Gamma X$ and $XM$). Entries marked by $^\dagger$ do not span $\rank\, I$ at leading order; there the first subleading channel $|\vv_1| > |\vv_0|$ is required to generate an extended reconstruction. If the second order is considered in the relevant cases below, all reconstructions reach their full dimension, $\rank\, I$.}
	\label{tab:crp-lattices}
	\begin{tabular*}{\textwidth}{@{}ll@{\extracolsep{\fill}}ccccc@{\extracolsep{\fill}\hspace{2\tabcolsep}}l@{}}
		\hline\hline
		$I$                         & Pockets                            & $m$ & $\vv_0$ at & $n_0$ & valleys & one pocket pair & all symmetry related pockets \\
		\hline
		$\rank\, I = 1$             & $\Gamma\Gamma$                     & 1   & $0$        & 1     & 1       & on-site         & on-site$^\dagger$ \\
		(square $+$ triangular)     & $\Gamma M$, $\Gamma X$, $MM$, $XM$ & 2   & $\pm\vc/2$ & 2     & 1       & uniform chain   & uniform chain \\
		& $\Gamma K$                         & 3   & $\pm\vc/3$ & 1     & 1       & dimer           & trimer $K\Gamma K'$$^\dagger$ \\
			& $MK$, $XK$                         & 6   & $\pm\vc/6$     & 1     & 1       & dimer           & trimer $KMK'$$^\dagger$ \\
		\hline
		hexagonal                   & $\Gamma\Gamma$                     & 1   & $\Gamma_I$ & 1     & 1       & on-site         & on-site$^\dagger$ \\
		(triangular $+$ triangular) & $\Gamma M$                         & 2   & $M_I$      & 2     & 1       & chain           & triangular Lieb \\
		& $MM$                               & 2   & $M_I$      & 2     & 3       & chain           & decoupled chains ($C_3$ related)$^\dagger$ \\
		& $\Gamma K$                         & 3   & $K_I$      & 3     & 1       & honeycomb       & dice \\
		& $KK$                               & 3   & $K_I$      & 3     & 2       & honeycomb       & two decoupled honeycombs \\
		& $MK$                               & 6   & $K_I/2$    & 1     & 1       & dimer           & honeycomb Lieb \\
		\hline
		square                      & $\Gamma\Gamma$                     & 1   & $\Gamma_I$ & 1     & 1       & on-site         & on-site$^\dagger$ \\
		(square $+$ square)         & $\Gamma X$, $XM$                   & 2   & $X_I$      & 2     & 1       & chain           & Lieb \\
		& $XX$                               & 2   & $X_I$      & 2     & 2       & chain           & decoupled chains ($C_4$ related)$^\dagger$ \\
		& $\Gamma M$, $MM$                   & 2   & $M_I$      & 4     & 1       & square          & square, two sublattices \\
		\hline\hline
	\end{tabular*}
\end{table*}

\begin{figure*}[tb]
	\centering
	\includegraphics[width=\linewidth]{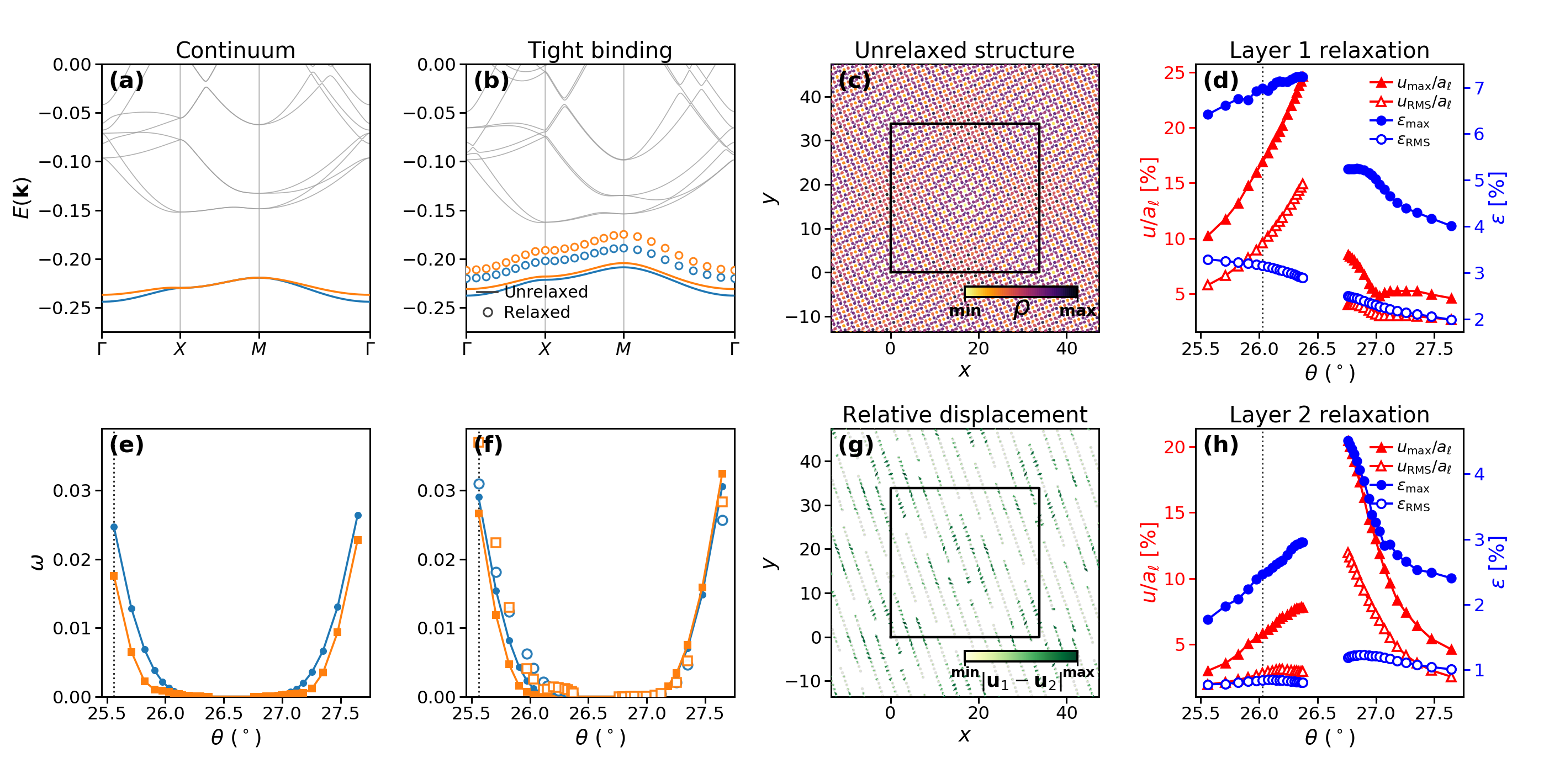}
	\caption{Comparison of the continuum model (a) band structure and (e) band width with the tight-binding model (b) band structure and (f) band width without relaxation (solid lines) and with relaxation (circles). The long range moiré pattern is highlighted in (c) showing atom positions of the two layers as dots and triangles with the color indicating the distance to the other layer's nearest atom. (g) The relative displacement between two closest atoms of different layers to highlight regions where the relaxation is not a common translation of the atoms. Displacement of atoms $u/a_\ell$ in either layer measured in percent of the lattice constant and bond strain $\varepsilon$ of the relaxation for each twist angle shown in (d,h). We show both the maximum value as well as the RMS value of both quantities.}
	\label{fig:SQ RELAXATION}
\end{figure*}

\subsubsection{Momentum-space lattices}
The examples above suggest a simple recipe for the momentum-space lattice of any CRP. Every pocket pair contributes two copies of $\mathcal{Q} = \mathcal{D}I$, one for each pocket, displaced relative to each other by the leading momentum transfers $\vdb_0 = \mathcal{D}\vv_0$, which form the bonds of the resulting hopping graph. Since all symmetry images of an HSP ($M_{1,2,3}$, or $K$ and $K'$) host low-energy states unless a rotational symmetry is explicitly broken, all pocket pairs reconstruct simultaneously. Related pairs that share a pocket, such as $\Gamma M_1$ and $\Gamma M_2$, share the respective copy of $\mathcal{Q}$. This is what glues otherwise independent reconstructions together, exactly as the 2D network arose in the $\Gamma M_i$ example above and shown in \figref{fig:crp-overview}(c). If two copies do not share a pocket, they remain decoupled and should be regarded as independent reconstructions distinguished by an additional valley index. In the $KK$ and $K'K'$ case at the CRP $p^*=(0^\circ , 1)$ this yields two decoupled copies, one for each valley, of honeycomb momentum-space lattices well-known from the Bistritzer-MacDonald model \cite{Bistritzer2011}.

Applying this to all pocket combinations of square and triangular lattices gives the characterization in \tableref{tab:crp-lattices}\@. \figref{fig:crp-overview}(c) and (d) show the momentum-space lattices of two of the entries. For $\Gamma M$ [\figref{fig:crp-overview}(c)], each pair $\Gamma M_i$ forms a chain along $C_3$ related directions, and the three chains, glued at the common $\Gamma$ site, give a triangular lattice of $\Gamma$ sites with an $M_i$ site on every bond, \ie a triangular Lieb lattice. For $\Gamma K$ [\figref{fig:crp-overview}(d)], a single pocket pair already forms a honeycomb lattice and the $C_{2z}$ partner $\Gamma K'$ adds a second honeycomb that shares its $\Gamma$ sites, so that the complete momentum-space lattice is a dice lattice. The same gluing acts in the $MK$ case, where a single pair is only a dimer ($n_0=1$), but every $M_i$ couples to both $K$ and $K'$ and every $K$ to all three $M_i$, so that $K$ and $K'$ form a honeycomb lattice whose bonds are decorated by the $M_i$ sites, \ie a honeycomb Lieb lattice which is analyzed in more detail and illustrated in \appref{app:crp-classification} and \figref{fig:crp-appendix}(f), respectively. The CRP parameters $(\theta^*, \eta^*)$ of these three reconstructions are listed in \tableref{triangular lattices characterisation}.

Whenever the leading channels of all simultaneously reconstructing pocket pairs span $r=\rank\, I$, the reconstruction has full dimension already at leading order. The exceptions are marked using $\dagger$ in \tableref{tab:crp-lattices}. They are the $\Gamma\Gamma$ pairs, for which $\vv_0 = 0$ and the leading coupling is purely on-site ($r_l=0$); the $MM$ pairs of triangular-triangular and the $XX$ pairs of square-square heterostructures, whose chains never meet ($r_l=1 < r=2$); and, for $\rank\, I = 1$, the pairs with $m=3$ and $m=6$, where a pocket and its $C_{2z}$ partner only form a dimer or a trimer ($r_l=0$). In all of these cases, an extended moir\'e reconstruction requires the first subleading channel $|\vv_1| > |\vv_0|$. If and how much this matters depends on concrete material details.
Explicit visualizations of the momentum-space lattices for two such cases, including the subleading hoppings required for $r$-dimensional reconstruction, are shown in \figref{fig:crp-appendix}(d) and (e) of \appref{app:crp-classification} using the square-triangular bilayer ($\rank\,I = 1$) with $\Gamma K$ reconstruction and triangular-triangular bilayer ($\rank\,I = 2$) with $MM$ reconstruction as examples.

\section{Tight-binding and relaxation}\label{TightBindingRelaxation}
To verify that the band flattening at the GMA is not just an artifact of our continuum-model description, the band structure of a continuum model developed around the CRP with $\theta^* \approx 26.56^\circ$ and $\eta^* = 0.894$ for the $\Gamma M$ reconstruction of two square lattices is calculated and benchmarked against tight-binding models (see \appref{TwoSquareDetails} for details). The first two columns of \figref{fig:SQ RELAXATION} show a close agreement between the models. We see that the tight-binding and continuum-model band structures with identical lattice parameters and twist angles in \figref{fig:SQ RELAXATION}(a,b) look very similar; notably, they both feature two low-energy flattened bands (highlighted in color) that are separated in energy from the rest of the spectrum. Also the evolution of the bandwidth of those bands with twist angle $\theta$ agrees well, although the tight-binding and continuum-model parameters are kept fixed here and are not readjusted when varying $\theta$. In particular, we see that the band flattening effect in the vicinity of the GMA in the continuum model is also present within the tight-binding framework.

Motivated by the strong relaxation of twisted bilayer graphene at small twist angles and the creation of domains \cite{PhysRevB.96.075311, Yoo2019}, we also study the impact of lattice relaxation in our tight-binding model here. To this end, we take a phenomenological model for the elastic energies, see \appref{TwoSquareDetails}, which we minimize to relax the lattice structure in \figref{fig:SQ RELAXATION}(c). This leads to a spatially varying relative displacement of the tight-binding sites between the two layers shown in \figref{fig:SQ RELAXATION}(g) and, therefore, to bond strain within each layer. To make the effect prominent, we chose elastic parameters yielding very large relaxation with intralayer bond strains having $\varepsilon_\mathrm{RMS}$ of around two to three per cent, see \figref{fig:SQ RELAXATION}(d,h), and even larger maximal values of $\varepsilon$ of up to seven per cent. While the relaxation shifts the absolute band energies, see empty circles in \figref{fig:SQ RELAXATION}(b), even such a large relaxation does not remove the band flattening upon approaching the GMA, see open symbols in \figref{fig:SQ RELAXATION}(f).

In the \SI, we perform a similar analysis for another CRP of two triangular-lattice models and also find very good agreement between tight-binding and continuum models, with and without relaxation.

\begin{figure*}[tbh]
	\centering
	\includegraphics[width=\textwidth]{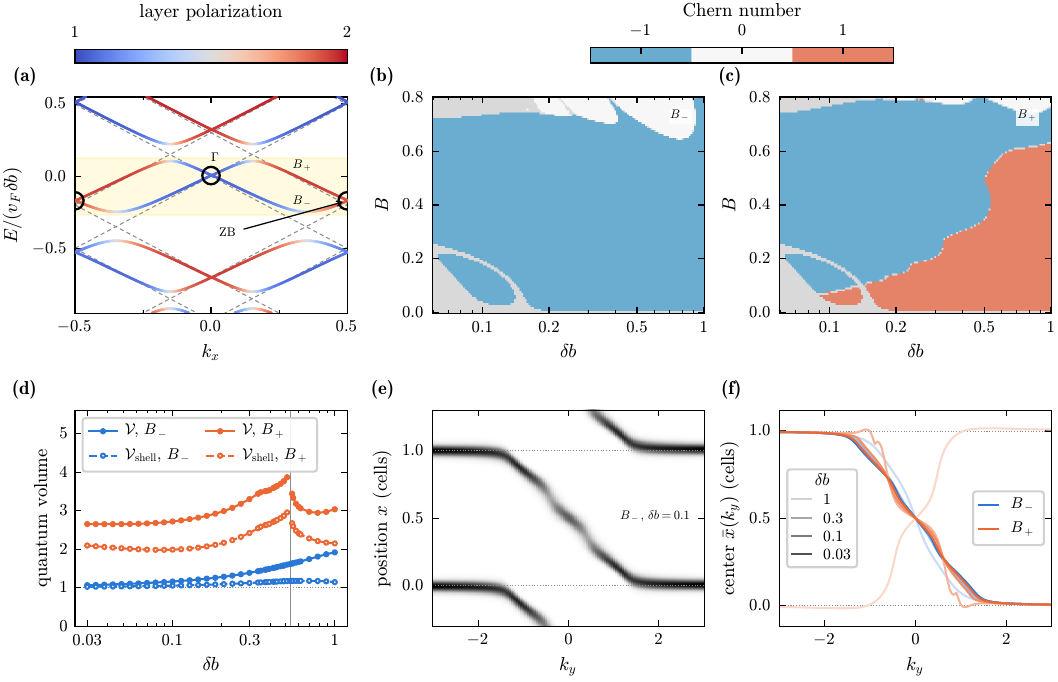}
	\caption{(a) Band structure of twisted topological insulators along the $k_y=0$ cut at $B=0$ for $M_y$-preserving parameters (dashed) as well as the $M_y$-broken case (solid lines). The color indicates the layer polarization of the respective states, from layer $\ell=1$ (blue) to layer $\ell=2$ (red). The highlighted window contains the two bands of interest, $B_\pm$, and the circles mark their Dirac nodes at $\Gamma$ and the zone boundary ($\zb$). (b), (c) Chern numbers $C_-$ and $C_+$ of the lower and upper band, respectively, as a function of $\db$ and the magnetic field $B$, computed with the method of \refcite{Fukui2005}; gray marks points where the respective band is not isolated. For $B\lessapprox0.2$ the gap between the two central bands closes and reopens between $\db = 0.1$ and $0.2$ without changing the Chern numbers. (d)--(f) Quantum geometry and Wannier centers of $B_\pm$ along the ray $B=0.4$. (d) Quantum volume $\mathcal{V}=\frac{1}{\pi}\int \mathrm{d}^2k\,\sqrt{\det g}$, with $g$ the quantum metric of the band (solid), and the volume $\mathcal{V}_{\rm shell}$ obtained in the same way from the state reduced to the momentum shells, \ie with layer and pseudospin traced out (dashed), such that $\mathcal{V}_{\rm shell}\leq \mathcal{V}$. The dotted line marks the lower bound $\mathcal{V}\geq|C|=1$; at the vertical line ($\db\approx0.53$) $B_+$ touches the band above, which changes $C_+$ [cf.\ (c)]. (e) Real-space density of the hybrid Wannier function of $B_-$ at $\db=0.1$ as a function of $k_y$ and the position $x$ along the reconstruction direction, in units of the moir\'e unit cell. The density is periodic in $x$; the dotted lines mark $x=0$ and $x=1$, \ie one moir\'e cell. (f) Wannier centers $\bar x(k_y)$ of $B_-$ and $B_+$, in the same units, for the values of $\db$ given in the legend (light to dark with decreasing $\db$). Across the $k_y$ range each center travels by the Chern number of its band in units of the moir\'e cell, i.e., by $-1$, except for $B_+$ at $\db=1$, where $C_+=+1$. Parameters (energies in units of $v_F\db$ at $\db=1$): $E_1=0$, $E_2=-0.7$, $b_y=b_z=0$ throughout; (a) $a_0=0.05$, $b_0=0.04$ with $a_z=b_x=0$ (dashed) and $a_z=0.1$, $b_x=0.06$ (solid); (b)--(f) $a_0=0.5$, $a_z=0.3$, $b_0=0.4$, $b_x=0.2$.}
	\label{fig:minimal-chern-model}
\end{figure*}

\section{Topological flat bands}\label{sec:topological-flat-bands}
In \secref{sec:geometric-magic-angles}, we argued that the moiré bands become flat upon approaching a GMA, $\theta\rightarrow \theta^*$. Since this is the consequence of the divergence of an effective moiré length scale, $1/\db$,  one might wonder whether the system then necessarily approaches an effectively atomic limit, without any quantum geometry. We here show that this is not necessarily the case.

To choose a concrete example, we consider the continuum model of \refcite{PhysRevB.110.125143} for the interface of two twisted topological insulators, whose surface Dirac cones form a $\Gamma\Gamma$ pocket pair, $\vP_1 = \vP_2 = 0$. In the language of \secref{sec:crp-characterization}, the leading channel is purely on-site and an extended reconstruction only arises through the first subleading channels [cf.\ \tableref{tab:crp-lattices}]. For simplicity we restrict ourselves to $\rank\, I = 1$, as realized by a square lattice on a triangular lattice. The reconstruction is then 1D and captured by the single momentum transfer $\vdb = \mathcal{D}\vc$ of \equref{eq:def-db}, whose magnitude $\db = |\vdb| \propto \epsilon$ measures the distance from the CRP, such that the GMA is approached for $\db\rightarrow 0$. Pocket pairs away from $\Gamma\Gamma$, for which the leading channel is not on-site, and 2D reconstructions are explored in the \SI, where we also find that topology and geometry can survive. The moiré Hamiltonian reads
\begin{align}
	H_{nm}(\vk) = &
	\begin{pmatrix}
		h^{(n)}_1(\vk) & T_0            \\
		T_0^\dagger    & h^{(n)}_2(\vk)
	\end{pmatrix} \delta_{n,m} \nn                \\
	              & + \begin{pmatrix}
		                  0           & T_- \\
		                  T_+^\dagger & 0
	                  \end{pmatrix} \delta_{n-1, m}
	+
	\begin{pmatrix}
		0           & T_+ \\
		T_-^\dagger & 0
	\end{pmatrix} \delta_{n+1, m},\label{Ham}
\end{align}
where $n,m$ label the sites $\vk + n\vdb$ of the resulting momentum-space chain, which we refer to as momentum shells. To connect better to standard notation, we denote the patch momenta by $\vk$ (as opposed to $\vq $ in \secref{continuum model}).
The tunneling matrix $T_0$ describes the on-site channel and couples states within the same shell, while $T_\pm$ describe the subleading channels and couple adjacent shells; we refer to \appref{app:tfb-model} for their explicit form and only note here that they are chosen to respect time-reversal symmetry (TRS, $\Theta = \sy\mathcal{K}$, where $\mathcal{K}$ denotes complex conjugation) and \ctz symmetry ($\ctz = \sz$). The individual layers are described by the Dirac Hamiltonian
\begin{equation}
	h^{(n)}_\ell(\vk) = v_F \db (k_x + n) \sy - v_F k_y \sx + E_\ell \sigma_0 + B\sz,\label{eq:single-layer-ham}
\end{equation}
where $k_x \in [-\frac12, \frac12)$ is measured in units of $\db$ along $\vdb$, while $k_y$ is not reconstructed and remains unbounded. The Zeeman term $B \sz$ breaks \trs and will be used to gap out the Dirac cones; $E_1 \neq E_2$ describes the finite energetic offset between the Dirac cones of the two different materials.

The resulting band structure along $k_y=0$ is shown in \figref{fig:minimal-chern-model}(a). The two highlighted bands, $B_\pm$, are isolated from the rest of the spectrum and touch only at two Dirac nodes, at $\Gamma=(0,0)$ and at the zone boundary $\zb=(\pm\frac12, 0)$. As the layer polarization [color in \figref{fig:minimal-chern-model}(a)] indicates, each node can be attributed to one layer and originates from a copy of the bare Dirac cone of that layer, dressed by the moir\'e reconstruction. Since the parent cones of both layers share the same chirality, their half-integer Chern contributions add up to yield Chern numbers $C_\pm = \pm 1$ for $B_{\pm}$ once the Zeeman term gaps them out (see \appref{sec:methods-topological-flat-bands} for an analytical derivation).

These Chern numbers are remarkably robust, as can be seen by considering the three possible types of gap closings. (i) At generic momenta, $\ctz$ symmetry forces any gap closing at $\vk^*$ to be accompanied by a second one at $-\vk^*$. The Chern transfer between two bands is therefore even and cannot trivialize the $|C_\pm|=1$ bands, away from \ctz invariant momenta.
(ii) A gap closing between $B_+$ and $B_-$ at $\Gamma$ or $\zb$ leaves the Chern numbers unchanged once the gap reopens: as we detail in \appref{sec:methods-topological-flat-bands}, using the mirror symmetry $M_y = \sigma_y$ ($k_y\rightarrow -k_y$), one can show that a sign reversal of the Zeeman-induced mass of the effective Dirac Hamiltonian around $\Gamma$ or $\zb$ will also swap the chirality of the Dirac cones. As a result, its (half-integer) contribution to the Chern number will not change sign.
(iii) The only remaining mechanism to trivialize the Chern bands $B_\pm$ is thus a gap closing between these bands and an adjacent band (above or below) at $\Gamma$ or $\zb$. Thus, as long as the gaps to the adjacent bands at $\Gamma$ and $\zb$ stay open, $C_\pm$ remain odd and hence non-zero.

We confirm this numerically in \figref{fig:minimal-chern-model}(b,c), which show the Chern numbers $C_\pm$ of $B_\pm$ as a function of $\db$ and the magnetic field $B$. For $\db \sim 1$ and moderate fields, we find $C_\pm = \pm 1$, for the reasons explained above, while large fields trivialize the bands. Tuning down $\db$ first leads to a crossing between the upper band and the one above it at $k_y\neq0$, where, in line with (i), the Chern transfer is even, $C_+=+1\rightarrow C_+=-1$, while the lower band is not affected. For small fields, the gap between the two central bands closes [gray areas in the lower left corner of \figref{fig:minimal-chern-model}(b,c)], but, as predicted by (ii), the Chern numbers return to their initial values once it reopens. Most importantly, there is a broad range of magnetic fields for which the topological bands with $C_-=C_+=-1$ persist in the limit $\db\rightarrow0$.

To characterize these bands beyond their Chern numbers, we follow their quantum geometry along the cut $B=0.4$ in \figref{fig:minimal-chern-model}(d-f). The quantum volume $\mathcal{V}=\frac{1}{\pi}\int \mathrm{d}^2k\,\sqrt{\det g}$ \cite{PhysRevB.104.045103}, with $g$ the quantum metric, is bounded from below by $|C|$. For the lower band, $\mathcal{V}$ decreases all the way to $\mathcal{V}=1$, saturating the bound, while the upper band saturates to a larger value [\figref{fig:minimal-chern-model}(d)]. To locate the origin of the geometry, we additionally compute the volume $\mathcal{V}_{\rm shell}$, which corresponds to the state reduced to the momentum shells, \ie with the layer and pseudospin traced out, such that $\mathcal{V}_{\rm shell}\leq \mathcal{V}$. Close to the GMA, $\mathcal{V}_{\rm shell}$ accounts for most of the volume traced out by the Bloch states in both bands, indicating that the geometry (and with it the topology) sits in the shell degree of freedom, \ie in the position of the Wannier center within the moir\'e cell. In the lower band, $B_-$, it even saturates to $\mathcal{V}_{\rm shell} \rightarrow \mathcal{V}$ upon approaching the GMA.

We make this more explicit using hybrid Wannier functions \cite{RevModPhys.84.1419}, which are localized along the direction of reconstruction $x$ while remaining Bloch-like in $k_y$. For $B_-$ we compute the $k_y$-resolved density
\begin{equation}
	\rho(x, k_y) = \sum_{\ell, \sigma}\int_{-1/2}^{1/2} \mathrm{d}k_x\, |\psi_{\vk}(x; \ell, \sigma)|^2,
\end{equation}
with $\psi_\vk$ the Bloch states of the band. For $B_\pm$, we further compute the hybrid Wannier centers ($\ket{u_{\vec{k}}}$ is the periodic part of the Bloch states in the $k_x$-periodic gauge)
\begin{equation}
	\bar{x}(k_y) = \frac{1}{2\pi}\int_{-1/2}^{1/2} \mathrm{d}k_x\, i\langle u_\vk| \partial_{k_x}u_\vk\rangle,
\end{equation}
\ie the Berry phase along $k_x$, which gives the center in units of the moir\'e cell and is defined modulo one. The density, shown in \figref{fig:minimal-chern-model}(e), is well localized within a single moir\'e cell along the direction of reconstruction at fixed $k_y$. However, due to the spin-momentum-locked structure of the Dirac Hamiltonians [\equref{eq:single-layer-ham}], its center moves across exactly one moir\'e cell as $k_y$ is swept, which corresponds to the Chern number of the band \cite{PhysRevLett.102.107603}.

\figref{fig:minimal-chern-model}(f) shows the centers $\bar{x}(k_y)$ of both bands for different values of $\db$. For $B_+$, the transition from $C_+ = +1 \rightarrow -1$ is clearly seen in the change of the travel between large and small $\db$. Close to the GMA, all curves collapse onto each other and the Wannier centers travel linearly across one moir\'e cell as a function of $k_y$.

Chern bands also persist deep in the $M_y$-broken parameter space, where we find $|C|>1$ as we approach the GMA limit. These results are documented in the \SI~for pocket pairs of joint order $m=2$ [cf.\ \tableref{tab:crp-lattices}], which, in contrast to the $\Gamma\Gamma$ pair considered here, have no on-site channel. There we treat both a quasi-1D ($\rank\, I = 1$) and a 2D ($\rank\, I = 2$) reconstruction, and also discuss the idealness of the Chern bands.

\begin{table*}[tb]
	\centering
	\caption{Table of material candidates. Lattice~1 (2) and HSP~1 (2) denote the Bravais lattice and the high-symmetry point hosting the relevant pocket of material~1 (2). The CRP is specified by $\theta^*$ and $\eta^*=b_2/b_1$; $Q=\max(|\vv_0|/b_1,|\vv_0|/b_2)$ is the momentum $|\vv_0|$ at which the two layers couple at the CRP, in units of the smaller reciprocal lattice constant (for $\Gamma$--$\Gamma$ CRPs, the shortest nonzero coincidence momentum); the smaller $Q$, the stronger the interlayer tunneling. $\Delta\eta=|\eta/\eta^*-1|$ is the deviation of the ratio $\eta$ of the two materials from $\eta^*$; we focused on deviations of at most $4\%$. $\Delta E=E_1-E_2$ is the energy offset between the relevant pockets of material~1 and material~2, where an experimental estimate is indicated by $_{\text{exp}}$. The table footnotes state where the lattice constants entering $\Delta\eta$ and the values of $\Delta E$ come from. Compounds with references have been realized experimentally in single or at least in few-layer form, except for WCu$_2$S$_4$ and MoCu$_2$S$_4$, of which only thicker nanosheets have been reported so far. }\label{TabelMaterials}
	\begin{ruledtabular}
		\begin{tabular}{ccccccccccc}
			Lattice 1  & Lattice 2  & HSP 1    & HSP 2    & $\theta^*$       & $\eta^*$ & $Q$  & Material 1                            & Material 2                            & $\Delta \eta$                 & $\Delta E$ [eV]                             \\ \hline
			square     & triangular & $M$      & $K$      & $\pm 0.66^\circ$ & 1.035    & 1.58 & WCu$_2$S$_4$ \cite{Wu2017Jan,Che2026} & Zn$_2$P$_2$S$_6$ \cite{Du2016Feb}     & $1.6\%$\footnotemark[1]       & $-0.04$\footnotemark[2]                     \\
			           &            &          &          & $\pm 0.66^\circ$ & 1.035    & 1.58 & WCu$_2$S$_4$ \cite{Wu2017Jan,Che2026} & Cd$_2$P$_2$S$_6$ \cite{Du2016Feb}     & $2.9\%$\footnotemark[1]       & 0.03\footnotemark[2]                        \\
			           &            &          &          & $\pm 0.66^\circ$ & 1.035    & 1.58 & MoCu$_2$S$_4$ \cite{Chen2014Nov}      & Zn$_2$P$_2$S$_6$ \cite{Du2016Feb}     & $1.0\%$\footnotemark[1]       & $-0.04$\footnotemark[2]                     \\
			           &            &          &          & $\pm 0.66^\circ$ & 1.035    & 1.58 & MoCu$_2$S$_4$ \cite{Chen2014Nov}      & Cd$_2$P$_2$S$_6$ \cite{Du2016Feb}     & $3.5\%$\footnotemark[1]       & 0.03\footnotemark[2]                        \\
			           &            & $M$      & $\Gamma$ & $\pm 4.1^\circ$  & 0.801    & 2.65 & WCu$_2$S$_4$ \cite{Wu2017Jan,Che2026} & Y$_2$I$_6$                            & $2.3\%$\footnotemark[1]       & $-0.02$\footnotemark[2]                     \\
			           &            &          &          & $\pm 4.1^\circ$  & 0.801    & 2.65 & MoCu$_2$S$_4$ \cite{Chen2014Nov}      & Y$_2$I$_6$                            & $1.7\%$\footnotemark[1]       & $-0.02$\footnotemark[2]                     \\
			           &            & $\Gamma$ & $K$      & $0^\circ$        & 0.866    & 1.15 & HgI$_2$                               & AgInP$_2$S$_6$ \cite{Gao2021Aug}      & $3.6\%$\footnotemark[1]       & 0.06\footnotemark[2]                        \\
			           &            & $\Gamma$ & $\Gamma$ & $\pm 3.43^\circ$ & 1.118    & 2.24 & Bi$_2$O$_2$Se \cite{Wu2017Bi2O2Se}    & InSe (2--3 layers) \cite{Hamer2019}   & 0.06--0.47\%\footnotemark[3]  & $-0.11\pm0.13_\mathrm{exp}$\footnotemark[4] \\ \hline
			triangular & triangular & $\Gamma$ & $K$      & $30^\circ$       & 1.732    & 1.00 & Sb$_2$Te$_3$ \cite{Jiang2012Jan}      & graphene \cite{Bian2016,Boschker2015} & $\leq 0.1\%$\footnotemark[3]  & 0 to 0.3\footnotemark[5]                    \\
			           &            &          &          & $\pm10.89^\circ$ & 1.309    & 2.00 & Bi$_2$Se$_3$ \cite{Zhang2010}         & WS$_2$ \cite{Katoch2018}              & 0.20--0.35\%\footnotemark[3]  & $\leq -0.06$\footnotemark[6]                \\
			           &            &          &          & $\pm10.89^\circ$ & 1.309    & 2.00 & Bi$_2$Se$_3$ \cite{Zhang2010}         & MoS$_2$ \cite{Berg2017}               & 0.04--0.10\%\footnotemark[3]  & $\leq 0.2_\mathrm{exp}$\footnotemark[6]     \\
			           &            & $\Gamma$ & $M$      & $30^\circ$       & 1.155    & 1.00 & Bi$_2$Te$_3$ \cite{Li2010}            & SnSe$_2$ \cite{Wang2020SnSe2}         & 0.02--0.33\%\footnotemark[3]  & $-0.03$\footnotemark[2]                     \\
			           &            & $M$      & $M$      & $0^\circ$        & 1        & 0.50 & SnS$_2$ \cite{Sun2012}                & ZrS$_2$ \cite{Zhang2015}              & $\leq 0.66\%$\footnotemark[3] & $-0.22$\footnotemark[2]                     \\
			           &            &          &          & $\pm21.79^\circ$ & 1        & 1.32 & SnS$_2$ \cite{Sun2012}                & ZrS$_2$ \cite{Zhang2015}              & $\leq 0.66\%$\footnotemark[3] & $-0.22$\footnotemark[2]                     \\
			           &            &          &          & $\pm12.52^\circ$ & 0.951    & 2.29 & SnS$_2$ \cite{Sun2012}                & SnSe$_2$ \cite{Wang2020SnSe2}         & 0.36--0.39\%\footnotemark[3]  & 0.10\footnotemark[2]                        \\
			           &            & $M$      & $K$      & $30^\circ$       & 1.299    & 1.50 & CdI$_2$ \cite{Zhao2021}               & MoSe$_2$ \cite{Wilson2017}            & 0.50--0.85\%\footnotemark[3]  & $-0.12$\footnotemark[2]                     \\
			           &            &          &          & $\pm10.89^\circ$ & 1.146    & 1.32 & GaS \cite{Lu2021}                     & WS$_2$ \cite{Katoch2018}              & 0.57--0.91\%\footnotemark[3]  & $0.77_\mathrm{exp}$\footnotemark[7]         \\
			           &            & $K$      & $K$      & $0^\circ$        & 1        & 0.58 & MoSe$_2$ \cite{Wilson2017}            & WSe$_2$ \cite{Wilson2017}             & 0.18--0.30\%\footnotemark[3]  & $-0.30_\mathrm{exp}$\footnotemark[7]        \\
			           &            &          &          & $\pm13.90^\circ$ & 1.109    & 2.31 & MoTe$_2$ \cite{Zakhidov2020}          & WS$_2$ \cite{Katoch2018}              & 0.42--0.60\%\footnotemark[3]  & 0.18\footnotemark[2]                        \\
		\end{tabular}
	\end{ruledtabular}
	\footnotetext[1]{Lattice constants from PBE relaxations of the monolayers (C2DB, MC2D).}
	\footnotetext[2]{HSE06 band edges of the isolated monolayers relative to the vacuum level, from C2DB.}
	\footnotetext[3]{Measured bulk lattice constants from the COD and the ICSD; ranges and upper bounds reflect the spread of the reported values.}
	\footnotetext[4]{From band edges measured on separate samples of Bi$_2$O$_2$Se \cite{Liu2022Bi2O2Se,Zhang2025Bi2O2Se} and of two- and three-layer InSe \cite{Hamer2019}; the quoted value is the center and half-width of the resulting range.}
	\footnotetext[5]{Not measured on the heterostructure; estimated from measurements on separate samples and DFT. For our DFT result for a single quintuple layer, see \SI~\ref{app:tb}.}
	\footnotetext[6]{One-sided bound: the Dirac point of Bi$_2$Se$_3$ \cite{song2010topological} is bounded by its measured work function \cite{takane2016work}; the valence-band edge is the HSE06 value from C2DB for WS$_2$ and the measured one \cite{Berg2017} for MoS$_2$.}
	\footnotetext[7]{Measured on samples containing both materials, Ref.~\cite{Lu2021} for GaS/WS$_2$ and Ref.~\cite{Wilson2017} for MoSe$_2$/WSe$_2$.}
	\label{tab:materialcandidates}
\end{table*}

\section{Candidate materials}\label{Candidates}
Having established the general classification, stability, and topology of flat moiré bands near CRPs in heterobilayers, we finally address the question of which material combinations could be used to realize some of these exotic moiré systems in future experiments. To this end, we performed a systematic search through material databases \footnote{We used the C2DB \cite{Haastrup2018Sep,Gjerding2021Jul} and MC2D \cite{Mounet2018Mar,Campi2023Jun} databases of computed monolayers for the structures, band structures, and band edges relative to the vacuum level, the X2DB database of experimentally realized two-dimensional materials (\url{https://x2db.fysik.dtu.dk}) to identify compounds that have been synthesized in thin form, and measured bulk lattice constants from the COD \cite{Grazulis2009,Grazulis2012} and the ICSD \cite{Zagorac2019}. The databases were accessed in November and December 2026.}, scanning through combinations of materials with lattice ratios corresponding to CRPs with momentum transfer of at most thrice the length of the primitive reciprocal lattice vectors and pockets around the correct HSPs (besides potentially additional pockets that will not be reconstructed at the same time). For simplicity, we focus on materials with square or triangular Bravais lattices. We further estimated the energetic offset $\Delta E$ of the relevant pockets of the two materials through Anderson alignment of DFT band edges and, where available, experimental data. Giving preference to materials that have been realized experimentally in mono- or at least few-layer form and focusing on combinations where a solid-dielectric dual gate setup is expected to be capable of tuning the pockets to resonance, $\Delta E\rightarrow 0$, through a displacement field $D= \varepsilon_0 E_\perp$, we present in \tableref{TabelMaterials} a variety of candidate configurations.
We can see that there are platforms for a broad variety of non-trivial CRPs with different moiré band structures, for triangular-triangular and triangular-square lattice combinations.

To illustrate one specific example in \tableref{TabelMaterials} in more detail, let us focus on single and bilayer graphene combined with Sb$_2$Te$_3$, which can realize a CRP when approaching a twist angle of $30^\circ$ since the ratio of lattice constants is close to the CRP value $\eta^*\approx 1.732$. We chose this example since here even the combination of materials has been realized experimentally \cite{Jiang2012Jan,Boschker2015,Bian2016,Yin2022,Munoz2026}, however, to the best of our knowledge, not with the intention of approaching the aforementioned CRP. We also note previous first principles studies \cite{Jin2013,Zollner2021,Naimer2023,Munoz2026} that focused on the induced spin-orbit coupling effects in graphene.

\begin{figure}
	\centering
	\includegraphics[width=\linewidth]{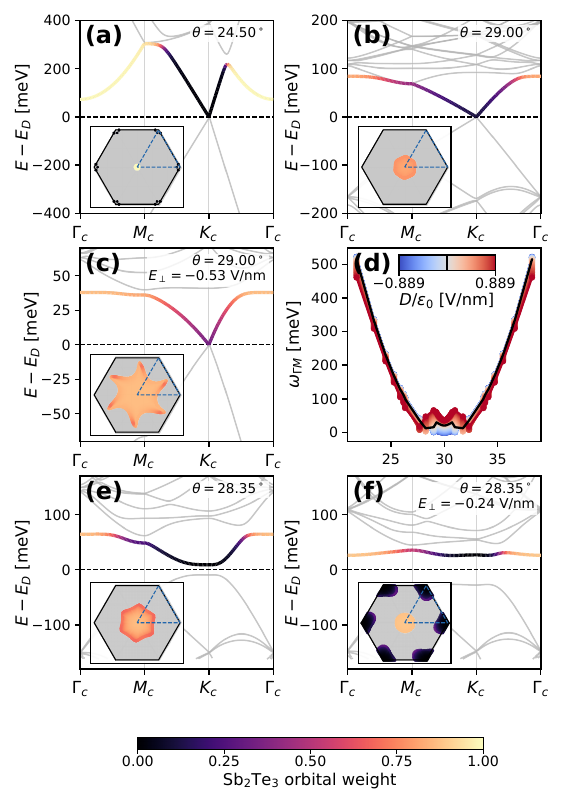}
	\caption{(a-c) Band structure of the fitted tight-binding model of the Sb$_2$Te$_3$/graphene interface at different twist angles and displacement fields $E_\perp = D/\varepsilon_0$. The insets show the area of the mBZ, in which $|E(\vk) - E(\Gamma)|\leq 1\,$meV. (d) Bandwidth of the $\Gamma M$ high symmetry path. The black line marks $D=0$. In close proximity to the GMA, the band width $\omega$ is dominated by the energetic offset at $\Gamma_c$ to $K_c$ and may be tuned by an external voltage to create 2D flat band regions. (e-f) Show the same effect present  at the Sb$_2$Te$_3$ - AB stacked graphene interface. The hybridization lifts the quadratic band degeneracy at $K_c$ and results in an isolated band with voltage dependent flat regions.}
	\label{fig:sb2te3Bands}
\end{figure}

We performed large-scale DFT calculations in supercells approaching the CRP (see \SI~\ref{app:tb}) and extracted an effective tight-binding description of the moiré heterostructure of a single quintuple layer of Sb$_2$Te$_3$ combined with graphene. This allows us to study angles much closer to $30^\circ$; the results are shown in \figref{fig:sb2te3Bands}.

To begin with single-layer graphene on Sb$_2$Te$_3$,
\figref{fig:sb2te3Bands}(a) shows that, far away from the CRP, the bandwidth of the moiré-hybridized band is primarily determined by the dispersive nature of the bands themselves. The finite energetic offset $\Delta E$ between the graphene Dirac cone and the electron pocket of Sb$_2$Te$_3$, which has been folded onto the $\Gamma_c$ point of the mBZ, bears little relevance.
Approaching the twist angle of the GMA results in band flattening driven by the shrinking mBZ.
In the process, $\Delta E$ becomes increasingly relevant and can determine the limitation of the flattening of the positive energy branch of the Dirac cone, as can be seen in \figref{fig:sb2te3Bands}(b).

Applying a displacement field $D=\varepsilon_0 E_\perp$ to the heterostructure, e.g., via dielectric gates, allows to tune the offset $\Delta E$ (see \SI~\ref{app:tb}). This can then be used to create an extended region in the Brillouin zone with a quasi-flat band, see \figref{fig:sb2te3Bands}(c) including its inset. Note that this requires fine tuning of the gate voltage to a specific value that is determined by energetic details and can, thus, be thought of as a ``magic gate voltage''.
The twist-angle and $D$ dependence of the band flattening along the $\Gamma_c-M_c$ line is shown in \figref{fig:sb2te3Bands}(d) and provides a summary of the observed behavior: further away from $\theta^*$, $D$ is not essential; approaching it at fixed $D$ reveals a minimum of the band width at an energetic ``magic angle'' that is not equal to $\theta^*$ (and $D$ dependent). Closer to $\theta^*$, fine tuning of $D$ allows to minimize the bandwidth further.

While flattening parts of the electron branch of the graphene Dirac cone is very interesting, we can also realize isolated flat bands, by using bilayer graphene instead (see \SI~\ref{app:bilayer}). In \figref{fig:sb2te3Bands}(e,f), this is illustrated where again the overall bandwidth can be reduced significantly by appropriate choice of the applied displacement field.

We note that in both cases, quantum geometry survives in the aforementioned flat-band regimes, as can be seen from the orbital weight indicated in color in the band structure plots of \figref{fig:sb2te3Bands}.

\section{Summary and Conclusion}\label{SummaryConclusion}
In this work, we provided a systematic approach to moiré engineering with two different materials with in general different space group symmetries, different band structures, i.e., pockets at different HSPs, and not necessarily small twist angles nor (nearly) identical lattice constants. We started by performing a classification of the different crystalline reference points (CRPs) \cite{PhysRevB.110.125143} in the vicinity of which an approximately crystalline description in terms of band theory applies. We showed that the underlying continuum models are characterized by the vector $\vec{v}$, defined in \equref{vDefinition}, in the irreducible wedge of the Wigner-Seitz cell of the coincident reciprocal lattice $I$ in \equref{DefinitionI}. For instance, for two triangular lattices, all such reference points belong to one of the four types associated with the four points in the hatched area in \figref{fig:crp-overview}(b); meanwhile, there are already 75 distinct CRPs even when only including configurations with a momentum transfer of up to two times the reciprocal lattice vector length of the individual layers. The momentum-space lattice characterizing the continuum model and the effective dimensionality of the band structure are the same for each CRP belonging to the same type, i.e., with the same $\vec{v}$ in \equref{vDefinition} in the irreducible Wigner-Seitz cell. Table~\ref{tab:crp-lattices} presents all momentum-space lattices for two square, two triangular, and a triangular-square lattice combination.

Since approaching a CRP is associated with the contraction of the effective moiré Brillouin zone, the bands are generically expected to become flat. We have shown, see, e.g., \figref{fig:SQ RELAXATION} for two square lattices, that the band flattening when approaching the associated ``geometric magic angle’’ is correctly reproduced in tight-binding models, even when lattice relaxation is taken into account. Remarkably, under certain conditions, these flat bands can retain non-zero quantum geometry and even a finite Chern number as can be seen in \figref{fig:minimal-chern-model}(b,c). While this is also true for 2D moiré band structures, in our model with moiré reconstruction in only one direction ($k_x$ direction), this can be intuitively understood as a result of the spectral flow of the hybrid Wannier functions’ centers upon tuning the non-compact momentum variable $k_y$, see \figref{fig:minimal-chern-model}(e,f).

We further performed a systematic search through material databases to identify candidate materials for future experiments. The results, summarized in \tableref{TabelMaterials}, clearly show that there are many potential combinations that could realize a variety of different CRPs and moiré band structures in heterobilayers. For illustrative purposes, we chose Sb$_2$Te$_3$ paired with single- and bilayer-graphene since experiments have already realized this material combination \cite{Jiang2012Jan,Boschker2015,Bian2016,Yin2022,Munoz2026}, albeit with a different focus. Based on large-scale DFT calculations, we constructed minimal tight-binding models that demonstrate different forms of band flattening upon approaching the CRP and the presence of quantum geometry due to the $\vec{k}$-dependent hybridization of the materials, see \figref{fig:sb2te3Bands}. Moreover, these models illustrate the interplay between geometric and energetic band flattening: close to the CRP the band width can have additional magic angles or magic gate voltages---tuning through them will lead to a local minimum of the band width. The values of these angles and voltages depend on energetic details of the systems, and are thus less universal than the geometric band flattening.

Taken together, we have shown that moiré superlattices based on heterobilayers close to CRPs provide remarkably rich physics. Due to the universal emergence of flat bands, we are optimistic that these platforms will offer a versatile playground for the interplay of strong correlations and quantum geometry with a huge variety of different symmetries, band structures, flavor quantum numbers, and reduced or mixed effective dimensionality. Finally, we believe that our theoretical classification will likely also prove useful for the application of quantum twisting microscopes \cite{inbar2023quantum,wei2025dirac} to materials beyond graphene, where the proximity to lattice commensurability between different lattices also plays an important role.

\begin{acknowledgments}
	M.S.S.~thanks D.~Sedov for discussions. H.L.K.~thanks M.~M.~Muehlbauer for discussions. All authors also thank L.~Pupim for discussions and a previous collaboration \cite{PhysRevB.110.125143}. B.P.~and M.S.S.~further acknowledge funding by the European Union (ERC-2021-STG, Project 101040651---SuperCorr). Views and opinions expressed are however those of the authors only and do not necessarily reflect those of the European Union or the European Research Council Executive Agency. Neither the European Union nor the granting authority can be held responsible for them.

	The authors used AI agents (Claude Opus and Fable) to perform extensive literature searches, verify selected calculations, assist coding and data visualization scripts, and for help with language editing. We critically evaluated all AI suggestions, independently verified the scientific results and references. The authors take full responsibility for the content of this manuscript.
\end{acknowledgments}

\newpage
\bibliography{draft_Refs}

\onecolumngrid
\newpage

\begin{appendix}
	\section{Review of continuum model}\label{app:continuum-model}

	Here we briefly review the derivation of the continuum model of arbitrary bilayers introduced in \refcite{PhysRevB.110.125143}, which is based on the Bistritzer-MacDonald model \cite{Bistritzer2011} and extended to arbitrary lattices and low-energy pockets. The untwisted reciprocal lattices shall be denoted by $\Lambda^{(0)}_\ell = \{n_1\vec{b}^\ell_1 + n_2\vec{b}^\ell_2|n_1, n_2 \in \ints \}$. We work inside the lab frame where the reciprocal lattices $\Lambda_\ell = R(\theta_\ell)\Lambda^{(0)}_\ell$ are rotated by an angle $\theta_\ell$, and the relative twist angle is denoted by $\theta = \theta_2 - \theta_1$. Furthermore, the ratio of (reciprocal) lattice constants will be denoted by $b_2 / b_1 = \eta$, which defines the relative twist and scale parameter $p = (\theta, \eta)$.

	In the two-center approximation, the interlayer tunneling only depends on the difference between the Wannier centers. The interlayer matrix elements in the Bloch basis $\ket{\vkappa, \ell}$ can thus be written as
	\begin{equation}\label{eq:inter-layer-tunneling-bloch}
		\bra{\vkappa', 2}H_{\rm inter}\ket{\vkappa, 1} = \sum_{\vG_1 \in \Lambda_1}\sum_{\vG_2 \in \Lambda_2} T(\vG_1 + \vkappa) \delta_{\vkappa + \vG_1, \vkappa' + \vG_2},
	\end{equation}
	where $\vkappa$ and $\vkappa'$ are taken from their respective rotated (and scaled) Brillouin zones and $T(\vq)$ are the Fourier components of the interlayer tunneling $t(\vec{r})$.

	Since we are not restricted to bilayers of identical materials, the low-energy pockets in each layer may be located at independent HSPs $\vP_\ell$, again given in the rotated and scaled basis. This opens the door for a patch theory where each momentum can be expanded as $\vkappa = \vP_1 + \vq$ and $\vkappa' = \vP_2 + \vq'$ with small deviations $\vq^{(\prime)}$. Momentum conservation then reads $\vq - \vq' = (\vP_2 + \vG_2) - (\vP_1 + \vG_1)$, meaning that two momentum states only couple if there exist $\vG_1$, $\vG_2$ in their respective reciprocal lattices, such that $\vP_1 + \vG_1$ and $\vP_2 + \vG_2$ almost coincide. Since the tunneling $T(\vq)$ is expected to decay rapidly with $|\vq|$, only $\vG_\ell$ in the first few shells yield a meaningful contribution. Exact coincidences at isolated points in parameter space $p = p^* = (\theta^*, \eta^*)$ are called crystalline reference points (CRPs) and yield a good starting point to explore the nature of the emergent moir\'e physics, as discussed in \appref{app:crp-classification}. For now it is only relevant that such points exist.

	Further, we use the convention that deviations from the CRP are assigned to layer $\ell=2$. Slightly away from it, at $\theta = \theta^* + \epsilon_\theta$ and $\eta = \eta^*(1+\epsilon_\eta)$, the momenta in layer 2 are rotated and rescaled by $R_\epsilon = (1+\epsilon_\eta)R(\epsilon_\theta) = \one + \mathcal{D} + \Order{\epsilon^2}$, with
	\begin{equation}
		\mathcal{D} = \epsilon_\eta \one + \epsilon_\theta (-i\sy) = \begin{pmatrix} \epsilon_\eta & -\epsilon_\theta \\ \epsilon_\theta & \epsilon_\eta \end{pmatrix},
	\end{equation}
	while layer 1 keeps its lattice $\Lambda_1 = \Lambda_1(p^*)$ and HSP $\vP_1 = \vP_1^*$. Two momenta $\vv = \vG_1^* + \vP_1^* = \vG_2^* + \vP_2^*$ which coincide exactly at $p^*$ are then split by
	\begin{equation}\label{eq:app-def-db}
		\vdb_v = R_\epsilon(\vG_2^* + \vP_2^*) - (\vG_1^* + \vP_1^*) = \mathcal{D}\vv + \Order{\epsilon^2}.
	\end{equation}
	Inserting $\vkappa = \vP_1^* + \vq$ and $\vkappa' = R_\epsilon \vP_2^* + \vq'$ together with $\vG_1 = \vG_1^*$ and $\vG_2 = R_\epsilon\vG_2^*$ into the momentum conservation of \equref{eq:inter-layer-tunneling-bloch} yields
	\begin{equation}
		\vq' = \vq + (\vG_1^* + \vP_1^*) - R_\epsilon(\vG_2^* + \vP_2^*) = \vq - \vdb_v,
	\end{equation}
	\ie the tunneling couples the patch momentum $\vq$ in layer 1 to $\vq - \vdb_v$ in layer 2, as stated in \equref{eq:def-db} of the main text. The corresponding amplitude is
	\begin{equation}\label{eq:tunneling-amplitude}
		T(\vq +\vG^*_1 + \vP^*_1) \approx T(\vq'+\vG^*_2 + \vP^*_2) \approx T(\vG^*_1 + \vP^*_1) = T(\vv),
	\end{equation}
	where corrections of order $|\vq|$ and $\epsilon |\vv|$ in the argument have been dropped. If there are multiple coincident momenta $\vv$ of the same length $|\vv|$, each of them provides a separate momentum channel $\vdb_v = \mathcal{D} \vv$, and the linearly independent $\vdb_v$ span the mBZ. Possible $\vv$ with larger but comparable $|\vv|$ provide subleading channels. The set of all coincident momenta is the set $V$ of \equref{eq:def-V}, whose structure is analyzed in \appref{app:crp-classification}.

	For twisted bilayer graphene $p^*=(0,1)$ and both $\vP_\ell^*$ lie at the $K$ point. The three shortest $\vv$ have length $|K|$ and define the three tunneling processes $|\vdb_v| = \epsilon_\theta |K|$ which share relative angles of $120^\circ$.

	\section{More details for classification of CRPs}\label{app:crp-classification}
	This appendix provides the details behind the classification of CRPs in \secref{sec:crp-characterization} and uses the notation introduced there: the reciprocal lattices $\Lambda_\ell(p)$ and HSPs $\vP_\ell(p)$ of the two layers in the lab frame, the set of matched momenta $V$ [\equref{eq:def-V}], which is non-trivial exactly at a CRP $p^*$, and the coincident reciprocal lattice $I = \Lambda_1(p^*)\cap\Lambda_2(p^*)$. Close to a CRP, the two layers hybridize through the momentum transfers $\vdb_v = \mathcal{D}\vv$, $\vv \in V$, whose amplitudes [\equref{eq:tunneling-amplitude}] decay rapidly with $|\vv|$. The relevant physics of the reconstruction is therefore determined by a small subset of $V$ including only momenta close to the origin. As we will argue in the following, many of its properties are largely determined by $I$.

	At a CRP, $V\neq \emptyset$ holds by definition, and $V$ is a shifted copy of $I$,
	\begin{equation}\label{eq:app-V-shift}
		V = \vv + I \qquad \text{for any } \vv \in V.
	\end{equation}
	To see this, let $\vv, \vv' \in V$, \ie
	\begin{equation}
		\vv = \vP_1 + \vG_1 = \vP_2 + \vG_2, \qquad \vv' = \vP_1 + \vG_1' = \vP_2 + \vG_2',
	\end{equation}
	with $\vG_\ell, \vG_\ell' \in \Lambda_\ell$. In the difference the HSPs cancel and
	\begin{equation}
		\vv' - \vv = \vG_1' - \vG_1 = \vG_2' - \vG_2 \in \Lambda_1\cap\Lambda_2 = I,
	\end{equation}
	such that $V \subseteq \vv + I$. Conversely, any $\vG \in I$ lies in both $\Lambda_1$ and $\Lambda_2$, and thus
	\begin{equation}
		\vv + \vG = \vP_1 + (\vG_1 + \vG) = \vP_2 + (\vG_2 + \vG) \in \left(\vP_1 + \Lambda_1\right)\cap\left(\vP_2 + \Lambda_2\right) = V,
	\end{equation}
	\ie $\vv + I \subseteq V$. Together, this proves \equref{eq:app-V-shift}: the set of matched momenta relevant for the reconstruction is solely a shifted version of the coincident reciprocal lattice $I$. Since $I$ is the intersection of two Bravais lattices, it is a discrete subgroup of $\mathbb{R}^d$ and hence a Bravais lattice as well, possibly of lower rank $r \leq d$. Let $r = \rank\, I$ and let $(\vc_1, \dots, \vc_r)$ be a basis of $I$, such that $I = \{\sum_i n_i \vc_i\, |\, (n_1, \dots, n_r) \in \ints^r\}$. $V$ inherits the discreteness of $I$, however, as it is shifted it does in general not contain the origin and is not a Bravais lattice itself.

	We define the order $m_\ell$ of an HSP $\vP_\ell$ as the smallest integer such that $m_\ell \vP_\ell \in \Lambda_\ell$. Multiplying any representative $\vv = \vP_\ell + \vG_\ell \in V$ by the joint order $m = \operatorname{lcm}(m_1, m_2)$ gives $m\vv = m\vP_\ell + m\vG_\ell \in \Lambda_\ell$ for both layers simultaneously, and hence lands in $I$,
	\begin{equation}\label{eq:v0-expansion-general-r}
		m \vv = \sum_{i=1}^r j_i \vc_i \in I, \qquad j_i \in \ints.
	\end{equation}
	Since $m$ is the smallest integer with this property, $\gcd(m, j_1, \dots, j_r)=1$ must hold. Since all choices of $\vv$ lead to the same $V$, we can replace $j_i\rightarrow j_i \bmod m$ to obtain the canonical representative $\bar{\vv} = \sum_i \alpha_i \vc_i$ with offsets $\alpha_i = j_i/m \in [0,1)$. This convention is handy for explicit constructions as shown below, however, for the physics a second representative is more natural, the shortest element $\vv_0$ of $V$. It lies in the Wigner-Seitz cell of $I$, sets the dominant amplitude $T(\vv_0)$ and is the vector marked by the arrows in \figref{fig:crp-overview}(a). Both describe the same set, $V = \bar{\vv} + I = \vv_0 + I$.

	\begin{figure*}[tb]
		\centering
		\includegraphics[width=\textwidth]{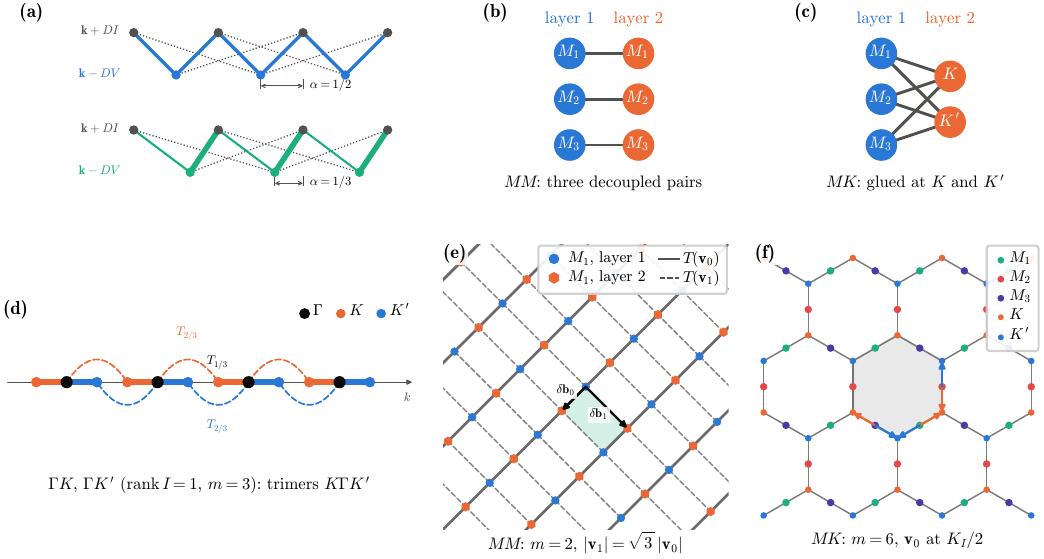}
		\caption{Momentum-space hopping lattices beyond \figref{fig:crp-overview}. (a) Hopping chains for $\rank\, I = 1$ with offset $\alpha = 1/2$ (top, blue) and $\alpha = 1/3$ (bottom, green): layer-1 states at $\vk + \mathcal{D}I$ (gray) and layer-2 states at $\vk - \mathcal{D}V$; the layers are displaced vertically for clarity. The line width indicates the (schematic) amplitude $T(\vv)$ of each bond, solid lines are the two shortest channels per site, dotted gray lines the next ones. For $\alpha = 1/2$ each site couples with equal strength to both neighbors (for \ctz or time-reversal symmetric layers), for $\alpha = 1/3$ the bonds alternate between $T_{1/3}$ and $T_{2/3}$. (b), (c) Pocket graphs of the $MM$ and the $MK$ reconstruction of two triangular lattices: two pockets are connected by an edge when they have a non-trivial intersection set $V$. For $MM$ each $M_i$ couples only to its own image and the three pairs stay decoupled, for $MK$ every $M_i$ couples to both $K$ and $K'$, which glues all pairs together. (d) The $\rank\, I = 1$ reconstruction $\Gamma K$ together with its $C_{2z}$ partner $\Gamma K'$ ($m = 3$, \eg a square and a triangular lattice): the leading channels $T_{1/3}$ (thick) only form trimers $K\Gamma K'$, the first subleading channels $T_{2/3}$ (dashed) join them into a chain. (e) A single $M_1 M_1$ pair of two triangular lattices at $\theta^* = 0$, $\eta^* = 1$ with the leading channels $\pm\vv_0$ (solid) and the first subleading shell $|\vv_1| = \sqrt{3}\,|\vv_0|$ (dashed). The leading channels only form decoupled parallel chains, the subleading ones connect them into a rectangular lattice; the shaded parallelogram is its smallest ring. (f) Leading-order momentum-space lattice of the $MK$ reconstruction, drawn as in \figref{fig:crp-overview}(c) and (d): $K$ and $K'$ form a honeycomb lattice whose bonds are decorated by the $M_i$ sites, \ie a honeycomb Lieb lattice.}
		\label{fig:crp-appendix}
	\end{figure*}

	\sect{Hopping model in momentum space}
	Close to a CRP, $\epsilon \ll 1$, the momentum transfers $\vdb_v = \mathcal{D}\vv$, $\vv \in V$, turn the coupled pockets into a tight-binding model in momentum space. A state at momentum $\vk$ in layer 1 couples to a layer-2 state at $\vk' = \vk - \mathcal{D}\vv \in \vk - \mathcal{D}V$, which couples to states in layer 1 at $\vk'' = \vk' + \mathcal{D}\vv' = \vk + \mathcal{D}(\vv'-\vv) \in \vk + \mathcal{D}I$, where we have used that $\vv, \vv' \in V$ and thus $\vv'-\vv\in I$ by \equref{eq:app-V-shift}. The sites of the resulting lattice are therefore the layer-1 states at $\vk + \mathcal{D}I$ and the layer-2 states at $\vk - \mathcal{D}V$, the bonds are the inter-layer hoppings $\vdb_v = \mathcal{D}\vv \in \mathcal{D}V$ with amplitudes $T(\vv)$ [\equref{eq:tunneling-amplitude}], and realistically we are only interested in a very small subset of leading $\vdb_v$ transfers. The detuning $\epsilon$ only sets the absolute directions and scales of the momentum transfers, whereas the relative geometry of the hoppings and the ordering of the relevant bonds is fully determined by the CRP.

	The symmetries of the hoppings are reflected in the values of the offsets $\alpha_i\in[0,1)$. If $2\alpha_i \in \ints$ for all $i$, we have $2\bar{\vv} \in I$ and thus $V=-V$, which means that each bond has a partner with opposite $\vdb_v$. If the layers are \ctz or time-reversal symmetric, the two amplitudes $T(\pm\vv)$ are related by symmetry and equal in magnitude. If instead $2\alpha_i \notin \ints$ for some $i$, $V \neq -V$ and the leading bonds are not inversion symmetric; for $\rank\, I = 1$ the strongest bond $T(\vv_0)$ is then unique and points in one direction only. Both cases are illustrated in \figref{fig:crp-appendix}(a) and discussed in detail below.

	\sect{General 2D interfaces}
	When regarding 2D lattices, both, the rank of $I$ as well as the orders of the pockets $m_\ell$ are very restricted. The only possible ranks are $r=2$ for fully commensurate lattices, and $r=1$ for partially commensurate lattices (\eg square and triangular lattice). Of course $r=0$ is also an option, however this is the fully incommensurate case where only the origins of the reciprocal lattices coincide.

	The orders of HSPs are restricted to $m_\ell \in \{1,2,3\}$ where the $K$ point in a hexagonal Brillouin zone is the only point of order $3$. All possible joint orders are therefore in $m\in \{1, 2, 3, 6\}$. The offsets $(\alpha_1, \dots, \alpha_r)$ fully describe the nature of the reconstruction, and they are heavily restricted, such that there are only a handful of possibilities that can be discussed individually.

	\sect{Square + triangular lattice}
	Here, we will discuss the nature of 1D reconstructions by the example of a twisted square and triangular lattice at a partially commensurate twist angle and scale, which complements the $\rank\, I = 1$ entries of \tableref{tab:crp-lattices} in the main text. The two lattices can never be fully commensurate, since lengths in the triangular lattice carry an irrational factor $\sqrt{3}$ relative to the square lattice, and the only shared symmetry is \ctz. The coincident reciprocal lattice vectors therefore lie on a line, $I = \vc\, \ints$, with the shortest common lattice vector $\vc$. The matched momenta are characterized by a single offset $\alpha = j/m$ and the elements of $V$ and their lengths are
	\begin{equation}\label{eq:V-1D}
		\vv_n = \bar{\vv} + n\vc = \left(n + \alpha\right) \vc, \qquad |\vv_n| = |\vc|\; \left|n + \alpha\right|,
	\end{equation}
	respectively. The coprime condition $\gcd(m, j) = 1$ leaves only $\alpha = 0$ for $m = 1$, $\alpha = 1/2$ for $m = 2$, and the two offsets $\alpha = 1/m$ and $\alpha = 1 - 1/m$ for $m = 3$ and $m = 6$. All pocket combinations of a square and a triangular lattice are collected in \tableref{tab:crp-1D}.

	In momentum space, layer 1 states sit on a chain along $\mathcal{D}\vc$, \ie at $\vk + n\mathcal{D}\vc$, $n \in \ints$. The layer 2 sites are at $\vk - \mathcal{D}\vv_n = \vk - (n + \alpha)\mathcal{D}\vc$, and hence the two sets are displaced against each other by the fraction $\alpha$ of the chain period [\figref{fig:crp-appendix}(a)]. By \equref{eq:V-1D}, a layer-1 site couples to the layer-2 site at distance $|n + \alpha|$ (in units of $|\mathcal{D}\vc|$) with amplitude $T_{|n+\alpha|}$, where $T_x \equiv T(x\,|\vc|)$. Since $\alpha \in [0,1)$, the two shortest channels are $T_\alpha$ and $T_{1-\alpha}$.

	For $\alpha = 0$ ($m = 1$, $\Gamma_\square\Gamma_\triangle$), the sites of both layers coincide and couple on site via $T_0$. An extended chain only arises from the subleading channel $T_1$, which connects each site to both of its neighbors. This is precisely the model of \secref{sec:topological-flat-bands}, where $T_0$ and $T_\pm$ are the on site and the two $T_1$ channels, respectively. For $\alpha = 1/2$ ($m = 2$), the layer 2 sites sit halfway between the layer-1 sites and $V = -V$. Each site couples equally to both of its neighbors via $T_{1/2}$ and the chain is uniform [\figref{fig:crp-appendix}(a), top]. For $\alpha = 1/3$ and $1/6$ ($m = 3$ and $6$), the leading channel $T_{1/m}$ points in one direction only, while the bond to the other neighbor is the weaker $T_{1-1/m}$, such that the chain is dimerized [\figref{fig:crp-appendix}(a), bottom] and only connected through the subleading channel $T_{1-1/m}$.

	Let us consider a reconstruction between the $\Gamma$ and $K$ points with $\alpha=1/3$. \trs or \ctz symmetry map $K\rightarrow K'$, $V\rightarrow-V$ and thus $\alpha\rightarrow 1-\alpha = 2/3$. If the layers are \ctz or time-reversal symmetric, the related pocket carries the same low-energy states and both reconstructions appear simultaneously. The two pairs share the shortest channel length $|\vv_0| = |\vc|/m$, with $\vv_0 = \pm\vc/m$, respectively, such that the stronger bond of the $\Gamma K'$ pair points in the opposite direction. Since both pairs share the $\Gamma$ pocket, the two reconstructions are glued together at the $\Gamma$ sites as can be seen in \figref{fig:crp-appendix}(d). The leading channels $T_{1/3}$ only form trimers $K\Gamma K'$, and an extended chain with alternating strong and weak bonds requires the subleading channel $T_{2/3}$. The same holds for $m = 6$, where the trimers are $KMK'$ or $KXK'$. In all cases the 1D reconstruction is fixed by the orders of the pockets alone, and the leading-order lattices of \tableref{tab:crp-1D} are those listed for $\rank\, I = 1$ in \tableref{tab:crp-lattices}.

	\begin{table}[hbt]
		\centering
		\caption{One-dimensional reconstructions ($\rank\, I = 1$) of a square ($\square$) and a triangular ($\triangle$) lattice with the two leading channels $T_x \equiv T(x\,|\vc|)$ per site. For $\alpha = \frac12$ both, for $\alpha = 0$ the second, appear twice, for $\vv$ and $-\vv$. For $m = 3$ and $6$ the two offsets belong to symmetry related pocket pairs, \eg $\Gamma K$ and $\Gamma K'$. The pairs $(m_1, m_2)$ are unordered.}
		\label{tab:crp-1D}
		\begin{tabular}{cccccl}
			\hline\hline
			$m_1$ & $m_2$ & $m$ & $\alpha$             & leading channels             & pocket combinations                                                                      \\
			\hline
			1     & 1     & 1   & $0$                  & $T_0$, $T_1$                 & $\Gamma_\square\Gamma_\triangle$                                                         \\
			1     & 2     & 2   & $\frac12$            & $T_{\frac12}$, $T_{\frac32}$ & $\Gamma_\square M_\triangle$, $M_\square \Gamma_\triangle$, $X_\square \Gamma_\triangle$ \\
			2     & 2     & 2   & $\frac12$            & $T_{\frac12}$, $T_{\frac32}$ & $M_\square M_\triangle$, $X_\square M_\triangle$                                         \\
			1     & 3     & 3   & $\frac13$, $\frac23$ & $T_{\frac13}$, $T_{\frac23}$ & $\Gamma_\square K_\triangle$                                                             \\
			2     & 3     & 6   & $\frac16$, $\frac56$ & $T_{\frac16}$, $T_{\frac56}$ & $M_\square K_\triangle$, $X_\square K_\triangle$                                         \\
			\hline\hline
		\end{tabular}
	\end{table}

	\sect{Triangular + triangular lattice}
	In a bilayer of two square or two triangular lattices at commensurate scaling and twist $p$, the intersection of the reciprocal lattices inherits the rotational symmetry shared by both lattices and is thus of the same type. Here, we need two vectors to span $I$ and thus two offsets $(\alpha_1, \alpha_2) = \left(\frac{j_1}{m}, \frac{j_2}{m}\right)$ to characterize the nature of the commensurate momenta $V$. The coprime conditions restrict the number of possible offset pairs to 1, 3, 8 and 24 for $m=1$, 2, 3 and 6, respectively. In the hexagonal case, we list the symmetry reduced pairs in \tableref{tab:crp-2D}.
	Many of these are equivalent: a symmetry of $I$ maps $V$ onto another, congruent shifted copy of $I$, \ie $\bar{\vv} + I\rightarrow G\bar{\vv} + I$, where $G$ is the respective (representation of the) symmetry element. In practice this describes the same reconstruction, \ie the coupling of another symmetry image of the pockets (\eg $\Gamma M_2$ instead of $\Gamma M_1$). Again, without explicitly broken symmetries, low-energy states are expected in all symmetry related pockets and all reconstructions appear simultaneously. \figref{fig:crp-overview}(b) shows the offsets realized by two triangular lattices, folded back into the Wigner-Seitz cell of $I$. Additionally we highlight the irreducible wedge which accounts for all non-symmetry related reconstructions which are tabulated in \tableref{tab:crp-2D}. Inside the wedge $\bar{\vv} = \vv_0$.

	\begin{table}[hbt]
		\centering
		\caption{Reconstruction classification of two triangular lattices within the irreducible wedge of the Wigner-Seitz cell of a hexagonal $I$ with basis vectors $\vc_{1,2}$ of length $|\vc|$ at an angle of $60^\circ$. The last column gives the number $n_0$ of leading channels, \ie those of length $|\vv_0|$.}
		\label{tab:crp-2D}
		\begin{tabular}{cccccc}
			\hline\hline
			Pockets          & $m$ & $\alpha_1$ & $\alpha_2$ & $|\vv_0| / |\vc|$     & $n_0$ \\
			\hline
			$\Gamma \Gamma$  & 1   & 0          & 0          & 0                     & 1     \\
			$\Gamma M$, $MM$ & 2   & 1/2        & 0          & $\frac12$             & 2     \\
			$\Gamma K$, $KK$ & 3   & 1/3        & 1/3        & $\frac{1}{\sqrt{3}}$  & 3     \\
			$MK$             & 6   & 1/6        & 1/6        & $\frac{1}{2\sqrt{3}}$ & 1     \\
			\hline\hline
		\end{tabular}
	\end{table}

	The position of $\vv_0$ in the WS cell of $I$ also fixes the number $n_0$ of leading channels, \ie those of length $|\vv_0|$ (last column of \tableref{tab:crp-2D}), and with it the leading-order lattice of a single pocket pair: keeping only these channels, an $\ell=1$ state at $\vk$ couples to the $n_0$ $\ell=2$ states at $\vk - \mathcal{D}\vv$, $|\vv| = |\vv_0|$. For $n_0 = 1$ ($\Gamma\Gamma$, $MK$) the pair only forms an isolated dimer (an on-site coupling for $\Gamma\Gamma$), for $n_0 = 2$ ($\Gamma M$, $MM$) the two opposite channels $\pm\vv_0$ form a chain, and for $n_0 = 3$ ($\Gamma K$, $KK$) the three channels at $120^\circ$ form a honeycomb lattice, as in the Bistritzer-MacDonald model.

	Whether the symmetry related pocket pairs raise the dimensionality is read off the pocket graph illustrated in \figref{fig:crp-appendix}(b) and (c). We list all symmetry related pockets in each layer and connect the ones which combine to a non-empty $V = (\vP_1 + \Lambda_1) \cap(\vP_2 + \Lambda_2)$. In the $MM$ example, $M_i$ only couples to one $M_i$ in the other layer and the resulting pocket graph [\figref{fig:crp-appendix}(b)] features 3 independent reconstructions, and thus a conserved valley index. As discussed extensively above and in the main text, a single $M_iM_i$ pocket pair has order $m=2$ and leads to a \ctz symmetric 1D chain to leading order. In \figref{fig:crp-appendix}(e) we show how the true 2D nature of the reconstruction is recovered when including the first subleading bonds $\mathcal{D} \vv_1$, with $|\vv_1| = \sqrt{3}|\vv_0|$.

	The second example we shall consider here, is the $MK$ reconstruction, which leads to the most complex interplay between reconstructions of related pocket pairs. Since $K$ and $K'$ are related by \trs or \ctz symmetry, which leave $M_i$ invariant, the $M_i K$ and $M_i K'$ reconstructions are glued together by their shared modes at $M_i$. Up to here, this is equivalent to the $\Gamma K$ reconstruction, with the significant difference, that the $M_i$ are not $C_3$ invariant, while $K$ and $K'$ are. Consequently, the $K$ and $K'$ points reconstruct with all $M_i$ simultaneously and the resulting pocket graph [\figref{fig:crp-appendix}(c)] has edges between all nodes. Each pair alone is only a dimer ($m=6$), the \ctz invariance of $M_i$ glues them into $K'M_iK$ trimers and the $C_3$ invariance of $K$ and $K'$ adds 3 rotated copies around each $K$ and $K'$, respectively. As a result, the $K$ and $K'$ sites form a honeycomb lattice whose bonds are decorated by the $M_i$ sites, depending on the orientation, \ie a honeycomb Lieb lattice [\figref{fig:crp-appendix}(f)]. The leading-order lattices of all pocket combinations of square and triangular lattices are collected in \tableref{tab:crp-lattices} of the main text.

	\section{Details on comparison of lattice model and continuum model for two square lattices}\label{TwoSquareDetails}

	In the main text, we present results on a comparison between a continuum model and a tight-binding calculation, where one lattice has the low-energy states in proximity to the $\Gamma$ HSP and the second lattice of the interface around the $M$ point. We choose this situation as it can be realized in a simple tight-binding model with nearest neighbor hopping only in both layers; upon properly choosing the chemical potential, the desired pockets are readily realized in the individual layers. \\
	\subsection{Continuum model and CRPs}
	To understand the later choices for the tight-binding model, our motivation starts with the continuum model description of the interface between two square lattices of different size. The characterization of this lattice combination can be performed in complete analogy to a previous work \cite{PhysRevB.110.125143}.

	\begin{figure}[H]
		\centering
		\includegraphics[width=\linewidth]{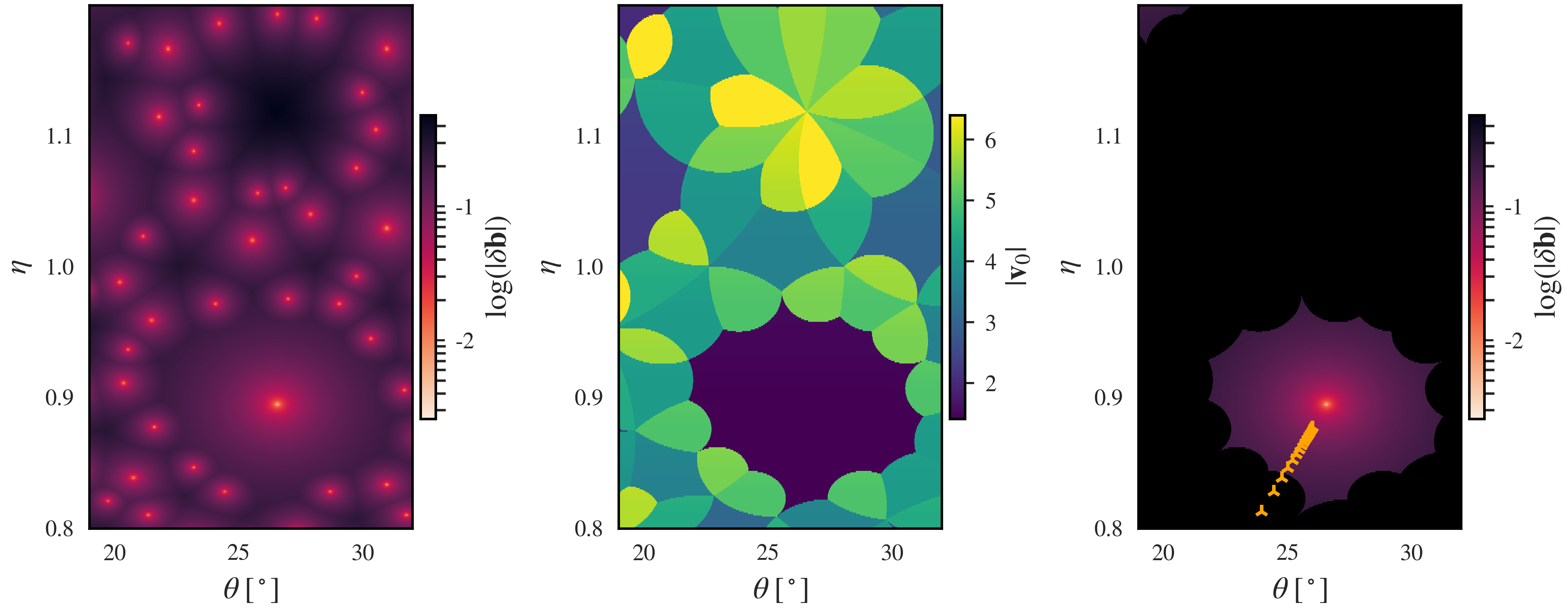}
		\caption{A parameter region of the $\textbf{P}_1= \Gamma , \textbf{P}_2=M$ case is scanned for five shells in either lattice, where the leftmost plot shows the smallest $|\vdb|$ value recorded at any parameter combination $(\theta, \eta)$ in the phase diagram. The middle plot shows $ \min_{\textbf{P}_\ell, \textbf{G}_\ell}|\textbf{P}_\ell + \textbf{G}_\ell| \approx |\textbf{v}_0|$ for the pair of reciprocal lattice vectors, for which the minimal $\db$ in the first subplot is found. The last plot identifies the leading order CRP by masking the minimal $\db$ with the approximated $|\textbf{v}_0|$ value. This indicates the reconstruction for which the largest contribution to the interlayer tunneling is expected and that is hence used for the k-space lattice construction. The crosses indicate those values for which the lattice model is constructed using \equref{imsol}.}
		\label{fig:GammaM CRP}
	\end{figure}

	\begin{table}[H]
		\centering
		\caption{A partial version of the classification for two twisted square lattices. The first two columns define the HSPs, around which the pockets are located at the Fermi energy in the respective material. The third and fourth columns give the parameter space coordinates of the leading order CRPs in the parameter region. The associated value of $|\vv_0|$ is shown in the fifth column. In the last column, the properties of the moiré band structure are listed. The table also shows that multiple electronic degrees of freedom might undergo simultaneous moiré reconstruction.}
		\label{squares characterisation}
		\resizebox{\textwidth}{!}{%
			\begin{tabular}{cccccc}
				\arrayrulecolor{black}\specialrule{0.5pt}{0pt}{0pt}
				\arrayrulecolor{white}\specialrule{1.5pt}{0pt}{0pt}
				\arrayrulecolor{black}\specialrule{0.5pt}{0pt}{0pt}
				\multicolumn{2}{c}{high-symmetry point} & \multicolumn{2}{c}{CRP} &                & Properties                                                                                                                             \\
				\arrayrulecolor{black}\cmidrule(lr){1-2} \cmidrule(lr){3-4} \cmidrule(lr){5-6}
				Square                                  & scaled Square           & $\theta^*$     & $\eta_\mathrm{rec}^* = b_\mathrm{ss}/b_\mathrm{s}$ & $|\vv_0|/b_s$ & Band structure                                                    \\
				\specialrule{0.75pt}{0pt}{0pt}
				$\Gamma$                                & $X$                     & $\arctan(1/2)$ & $2/\sqrt{5}$                                       & $1$           & \multirow{5}{*}{%
					                                                                                                                                                          \parbox[c]{10.5cm}{\centering
						                                                                                                                                                          $\Gamma X_1$ and $\Gamma X_2$: 1D reconstruction with $C_{2z}$.\\
						                                                                                                                                                          2D reconstruction created in second order over $X_1-\Gamma-X_2$.\\
						                                                                                                                                                          $\Gamma X_1 \overset{C_{4z}}{\longleftrightarrow} \Gamma X_2$
					                                                                                                                                                          }%
				                                                                                                                                                          } \\ \\
				                                        &                         & $\arctan(1/3)$ & $2\sqrt{2/5}$                                      & $\sqrt{2}$    &                                                                   \\
				                                        &                         & $\arctan(1/2)$ & $4/\sqrt{5}$                                       & $2$           &                                                                   \\
				                                        &                         & $\arctan(2/3)$ & $4/\sqrt{13}$                                      & $2$           &                                                                   \\
				\hline
				$\Gamma$                                & $M$                     & $\arctan(1/2)$ & $2/\sqrt{5}$                                       & $\sqrt{2}$    & \multirow{3}{*}{%
					                                                                                                                                                          \parbox[c]{10.5cm}{\centering
						                                                                                                                                                          $\Gamma M$: 2D reconstruction with $C_{4z}$ at leading order.

					                                                                                                                                                          }%
				                                                                                                                                                          } \\
				                                        &                         & $\arctan(1/3)$ & $2\sqrt{2/5}$                                      & $2$           &                                                                   \\
				                                        &                         & $45^\circ$     & $\sqrt{2}$                                         & $1$           &                                                                   \\
				\arrayrulecolor{black}\specialrule{0.5pt}{0pt}{0pt}
				\arrayrulecolor{white}\specialrule{1.5pt}{0pt}{0pt}
				\arrayrulecolor{black}\specialrule{0.5pt}{0pt}{0pt}
			\end{tabular}
		}%
	\end{table}

	The relevant parameters of the CRP in this situation can be taken from \tableref{squares characterisation}, while the corresponding momentum transfer in close proximity to the CRP is given in \tableref{tab:squares_db}. One thing that stands out is, that close to the CRP, one finds two pairs of reciprocal lattice vectors, that simultaneously reconstruct. The two implied $\vdb$ vectors hence span a 2D mBZ, where both reconstructions are connected via a $C_{4z}$ rotation.
	In the continuum model description, commensurability of the moiré interface is assumed to hold for each twist angle. In proximity to the CRP coordinates $(\theta, \eta) \approx (\theta^*, \eta^*) = (26.56^\circ, 0.894)$ the continuum model description of the interface yields valid results. To show that the band structures are comparable to other well established methods, we need to find a lattice model that is commensurate for $(\theta, \eta)$ and compare the band structures yielded by the two distinct methods. The crosses in \figref{fig:GammaM CRP} are the coordinates for such a family of lattices, that approach the CRP coordinates and are commensurate in real space.\\

	\begin{table}[H]
		\centering
		\caption{CRP momentum transfers $\vdb$ for relevant square-square HSP pairs. A derivation of the analytic expressions is feasible by investigating exactly what pairs of reciprocal lattice vectors attain the sufficiently small $\vdb$ and then calculating $\vdb = \textbf{P}_1 + \textbf{G}_1 - R(\theta)[\textbf{P}_2 + \textbf{G}_2]$. The $\pm$ in the lines indicates that for each $\vdb$ created by a pair $(\textbf{G}_1, \textbf{G}_2)$ there exists a second pair $(\textbf{G}_3, \textbf{G}_4)$ which creates the vector $-\vdb$. The second line for each pair of HSPs shows the pair of $\vdb$ vectors that are $C_{4z}$ symmetric to the first pair.}
		\label{tab:squares_db}
		\begin{tabular}{cc cc c}
			\arrayrulecolor{black}\specialrule{0.5pt}{0pt}{0pt}
			\arrayrulecolor{white}\specialrule{1.5pt}{0pt}{0pt}
			\arrayrulecolor{black}\specialrule{0.5pt}{0pt}{0pt}
			\multicolumn{2}{c}{high-symmetry point}     & \multicolumn{2}{c}{reciprocal vector}           & \multicolumn{1}{c}{Momentum Transfer}                                                                                                              \\
			\cmidrule(lr){1-2} \cmidrule(lr){3-4} \cmidrule(lr){5-5}
			Square                                      & scaled Square                                   & Square                                     & scaled Square                                  & $\vdb$ (trivial at $(\theta^*,\eta^*)$) \\
			\specialrule{0.75pt}{0pt}{0pt}

			\multirow{2}{*}{$\Gamma$}                   & \multirow{2}{*}{$X$}                          &
			$2\pi\begin{pmatrix} 0 \\ 1 \end{pmatrix}$  & $2\pi\begin{pmatrix} 0 \\ \eta \end{pmatrix}$   &
			$\pm2\pi\begin{pmatrix} \frac{1}{2} \cos(\theta)\eta - \sin(\theta)\eta \\ \frac{1}{2} \sin(\theta)\eta + \cos(\theta)\eta -1 \end{pmatrix}$                                                                                                       \\

			                                            &                                                 & $2\pi\begin{pmatrix} 1 \\ 0 \end{pmatrix}$ & $2\pi\begin{pmatrix} -\eta \\ 0 \end{pmatrix}$ &
			$\pm2\pi\begin{pmatrix} - \cos(\theta)\eta - \frac{1}{2} \sin(\theta)\eta +1 \\ -\sin(\theta)\eta + \frac{1}{2} \cos(\theta)\eta \end{pmatrix}$                                                                                                    \\

			\multirow{2}{*}{$\Gamma$}                   & \multirow{2}{*}{$M$}                          &
			$2\pi\begin{pmatrix} 1 \\ -1 \end{pmatrix}$ & $2\pi\begin{pmatrix} 0 \\ -2\eta \end{pmatrix}$ &
			$\pm2\pi\begin{pmatrix} \frac{1}{2} \cos(\theta)\eta + \frac{3}{2} \sin(\theta)\eta -1 \\ \frac{1}{2} \sin(\theta)\eta - \frac{3}{2} \cos(\theta)\eta +1 \end{pmatrix}$                                                                            \\

			                                            &                                                 & $2\pi\begin{pmatrix} 1 \\ 1 \end{pmatrix}$ & $2\pi\begin{pmatrix} \eta \\ 0 \end{pmatrix}$  &
			$\pm2\pi\begin{pmatrix} \frac{3}{2} \cos(\theta)\eta - \frac{1}{2} \sin(\theta)\eta -1 \\ \frac{3}{2} \sin(\theta)\eta + \frac{1}{2} \cos(\theta)\eta -1 \end{pmatrix}$                                                                            \\

			\arrayrulecolor{black}\specialrule{0.5pt}{0pt}{0pt}
			\arrayrulecolor{white}\specialrule{1.5pt}{0pt}{0pt}
			\arrayrulecolor{black}\specialrule{0.5pt}{0pt}{0pt}
		\end{tabular}
	\end{table}
	\subsection{Tight-binding model}
	Assume the initial setup with two square lattices with real-space lattice constants $a^{(1)} = 1$ and $a^{(2)} = \eta_\mathrm{real}$. We immediately point out, that the real-space lattice ratio and the reciprocal space lattice ratio are connected by $\eta_\mathrm{real} = 1/\eta_\mathrm{rec}$.
	As an ansatz, calculate the parameters necessary to rotate the lattice point $[2c\eta_\mathrm{real}, 0]^T$ onto the lattice point $[c,d] \in \mathbb{Z}^2$ of the unit lattice. The solutions of
	\begin{equation}
		\begin{pmatrix}
			c \\d
		\end{pmatrix} = R(\theta)\eta_\mathrm{real}\begin{pmatrix}
			2c \\0
		\end{pmatrix}
	\end{equation}
	are given by $\theta = \arctan(d/c)$ and $\eta_\mathrm{real} = 1/[2\cos(\theta)]$. Using the identity $\pi/2 - \arctan(1/x) = \arctan(x)$ we find
	\begin{equation}
		\begin{split}
			\theta =             & \arctan\bigg(\frac{c}{d}\bigg) \\\
			\eta_\mathrm{real} = & 1/[2\sin(\theta)]
		\end{split}\label{imsol}
	\end{equation}
	as solutions to the above problem as well. This solution yields exactly the parameters $\theta^* = 26.56^\circ, \eta_\mathrm{real} = 1 / 0.894$ for $c/d = 1/2$. At all the solutions, at which $c/d \approx 1/2$, we find real space commensurability with the lattice ratio $\eta_\mathrm{real}$, which are reasonably close but not identical to the CRP. Hence the continuum model can be constructed with the required $0<|\vdb|\ll1$, and for the same parameters a tight-binding model calculation can be performed. As a note it is worth mentioning, that the mBZ area of the two methods is closely connected (and identical upon folding of the continuum model mBZ). This can be seen in the following.\\
	The mBZ area of the lattice model can be calculated by setting the ratio $c/d = n / (2n+1) \approx 1/2$ and let $n$ increase.
	The area of the real space moiré unit cell is then given by $A = c^2+d^2 = n^2+(2n+1)^2 = 5n^2 + 4n + 1$, which diverges for $n\to \infty$ which is the case for the ratio approaching $1/2$. This is identical to looking at the limit $\db \to 0$ in the continuum model. The mBZ implied by the lattice model is $|\mathrm{mBZ}| = 4\pi^2/A$.

	Now \tableref{tab:squares_db} holds analytical expressions for the momentum transfers $\vdb$ of the continuum model
	\begin{equation}
		\vdb(\Gamma M) = 2\pi\begin{pmatrix} \frac{1}{2} \cos(\theta)\eta_\mathrm{rec} + \frac{3}{2}\sin(\theta)\eta_\mathrm{rec} -1\\ \frac{1}{2} \sin(\theta)\eta_\mathrm{rec} -\frac{3}{2} \cos(\theta)\eta_\mathrm{rec} + 1 \end{pmatrix}\,.
	\end{equation}

	Now defining $\eta_\mathrm{rec} = 1/\eta_\mathrm{real} = 2\sin(\theta)$ the mBZ area using the continuum model becomes $|\mathrm{mBZ}| = |\vdb|^2 = 2\cdot (2\pi)^2(\cos(\theta) - 2\sin(\theta))^2$.
	Inserting $\theta = \arctan(n / (2n+1))$ and using the identity $\{\cos,\sin\}(\arctan(x)) = \{1, x\} / \sqrt{1+x^2}$ we find that the mBZ area is
	$|\mathrm{mBZ}| = 8\pi^2/ [5n^2+4n+1]$. This is exactly twice the mBZ area implied by the lattice model. Folding the mBZ of the continuum model will result in the same mBZ area as that of the lattice model. This connection is even more clear in the $\Gamma X$ reconstruction. Here the lattice model mBZ and the continuum model mBZ are identical without any folding being needed.\\

	The tight-binding Hamiltonian is split into two parts. First, the intralayer Hamiltonians are
	\begin{equation}
		\hat{H} = \sum_\ell \sum_{\textbf{R}^{(\ell)}\in \textbf{BL}_{\theta_\ell}} \bigg[\mu_\ell \hat{c}^\dagger_{\textbf{R}^{(\ell)}}\hat{c}_{\textbf{R}^{(\ell)}} - \sum_{\textbf{a}^{(\ell)}=\textbf{a}_1^{(\ell)},\textbf{a}_2^{(\ell)}} \frac{t_0^{(\ell)}}{2}\hat{c}_{\textbf{R}^{(\ell)}}^\dagger \hat{c}_{\textbf{R}^{(\ell)}\pm\textbf{a}^{(\ell)}} + \text{h.c.} \bigg]\,,
	\end{equation}
	with $\mu_\ell$ being the chemical potential of layer $\ell$ and $\textbf{R}^{(\ell)}$ the lattice sites of lattice $\ell$ with twist angle $\theta_\ell$ in the unrotated reference frame. \\
	The interlayer Hamiltonian coupling both layers is given by
	\begin{equation}
		\hat{H}_\mathrm{inter} = \sum_{\textbf{R}\in \textbf{BL}_{\theta_1}}\sum_{\mathbf{\tilde{R}}\in \textbf{BL}_{\theta_2}} t_\mathrm{inter}(\mathbf{\tilde{R}}, \mathbf{R})\hat{c}^\dagger_{\textbf{R}}\hat{c}_{\mathbf{\tilde{R}}} + \text{h.c.}\,.
	\end{equation}
	The interlayer interaction is assumed to decay exponentially with decay length $\xi$ as
	\begin{equation}
		t_\mathrm{inter}(\mathbf{\tilde{R}}- \mathbf{R}) = \begin{cases}
			\quad -t_\mathrm{inter}\exp(-|\mathbf{\tilde{R}}- \mathbf{R}|/\xi)\quad \mathbf{\tilde{R}}\in \textbf{BL}_{\theta_2},\,\mathbf{R}\in \textbf{BL}_{\theta_1} \\
			\quad 0 \qquad \mathrm{for}\qquad  |\mathbf{\tilde{R}}- \mathbf{R}|>\textbf{R}_\mathrm{max}\,.
		\end{cases}
	\end{equation}
	In our explicit case we assume nearest-neighbor hopping in layer 1 with a lattice constant of $a^{(1)} = 1$, a hopping amplitude of $t_0^{(1)} = 1$ and a chemical potential of $\mu = 3.8$. As a result, the single-layer tight-binding dispersion hosts electron states in a pocket around the $\Gamma$ point. The second layer is twisted by $\theta = \arctan(n/(2n+1))$ and we assume the lattice ratio $\eta_\mathrm{real} = 1/[2\sin(\theta)]$, such that the moiré structure is commensurate. We also choose $t_0^{(2)} = -1$ and a chemical potential of $\mu = 3.8$, in order to host pockets around the $M$ point with positive effective mass. The parameters chosen for the interlayer tight-binding Hamiltonian are $t_\mathrm{inter} = 1.0$, $\textbf{R}_\mathrm{max}=2.8$ with $\xi = 0.2\eta_\mathrm{real}$. We set the distance between the two layers to $h = 1$. \\
	In the continuum model only the low-energy degrees of freedom impact the band structure. Hence we Taylor expand the dispersion relations of the two tight-binding layers
	\begin{equation}
		\begin{split}
			 & \varepsilon_{1,2}(\vk) = \mu_{1,2}-2t_0^{(1,2)}[\cos(a^{(1,2)}k_x) + \cos(a^{(1,2)}k_y)]                                         \\\
			 & \varepsilon_1(\vk)\bigg|_{\vk\approx \Gamma}\approx -0.2 + k_x^2 + k_y^2 = -0.2 + \vk^2                            \\\
			 & \varepsilon_2(\vk)\bigg|_{\vk\approx M}\approx - 0.2 + (a^{(2)}k_x)^2 + (a^{(2)}k_y)^2 = - 0.2 + (a^{(2)}\vk)^2\,.
		\end{split}
	\end{equation}

	The Hamiltonian of the continuum model is then
	\begin{equation}
		\begin{split}
			H(\vk) = & \sum_{n,m} \Phi_{(n,m)} \begin{pmatrix}
				                                          \varepsilon_1(\vk+n\vdb_1 + m\vdb_2) & t_0                                                                                              \\
				                                          t_0                                                                   & \varepsilon_2(R(\theta)\cdot [\vk+n\vdb_1 + m\vdb_2])
			                                          \end{pmatrix}\Phi_{(n,m)}^\dagger \\\
			                & + \bigg[\sum_{(n,m)} \sum_{\chi \in \{(\pm1,0),(0,\pm1)\}} \Phi_{(m,n) + \chi} \begin{pmatrix}
					                    0                 & t_\mathrm{+}^\chi \\
					                    t_\mathrm{-}^\chi & 0
				                    \end{pmatrix} \Phi_{(n,m)}^\dagger + h.c.\bigg]
		\end{split}
	\end{equation}
	with $\Phi_{(n,m)}^\dagger = (c_{1,(n,m)}^\dagger,c_{2,(n,m)}^\dagger)^T$ being the Nambu spinors of creation operators of the two layers for given multiple translations of $\vdb$ away from the $\vk$ point of interest and $t_\mathrm{cont}^{\chi} \in \mathbb{R}$.
	This is then essentially a nearly free electron gas with sublattices of different dispersions.
	The only thing impacting the continuum model is hence the HSPs around which the low-energy degrees of freedom are present (since they impact $\vdb$), the dispersion relation around those HSPs and the reconstructions that happen. All these things are encoded into the CRP. Our continuum model is of first order which can be seen by the fact, that interaction is only present between momenta displaced by $1\cdot \vdb$ in momentum space resulting in $\chi \in \{(\pm1,0),(0,\pm1)\}$. A higher order continuum model would then include additional interactions between momenta displaced by linear combinations of the momentum transfer $a\vdb_1 + b \vdb_2$, where the order of the continuum model is $\max_{(a,b):t^\chi \neq 0}[a+b]$. This could be used to fit the band structures of the continuum model to the tight-binding model even better. Additionally one could also include not just the leading order reconstruction described by the CRP, but subleading orders in the calculation. \\
	The continuum model uses $t_0 = 0$ (as same-momentum tunneling is only present for $\Gamma \Gamma$ reconstructions), the fitted value $t_\mathrm{cont}^\chi = 0.04$, and otherwise identical parameters. The qualitative similarity between the tight-binding model and the continuum model for this set of parameters is present for different twist angles (combinations of $c,d$ from \equref{imsol}) and is not limited to the concrete twist angle chosen in \figref{fig:SQ RELAXATION}.\\

	\subsection{Lattice relaxation}

	Exactly for the parameters of the CRP in both the square-square lattice combination as well as the triangular-triangular lattice combinations, we find a finite and small moiré unit cell. So reasonably close to the CRP, in the limit of the GMA lattice relaxations may impose restrictions on the band flattening \cite{Li2024, PhysRevB.96.075311}. To study lattice relaxation with a phenomenological in-plane relaxation of atoms in our tight-binding calculation. This allows us to analyze, whether the band flattening close to the GMA is stable against a simple geometric relaxation resulting from optimizing an intra and interlayer energy. We would like to mention that for a specific material combination DFT calculations are expected to yield better results as they consider further variables not accessible to our very general tight-binding calculation. For this material-specific parameters should be used, that are not given for the toy models at hand.

	The atoms located at the lattice site $\textbf{r}_{\ell i}^0 = (x_{\ell i}^0, y_{\ell i}^0, h_\ell)$ may move to a position $\mathbf{r}_{\ell i}=\mathbf{r}_{\ell i}^{(0)}+\mathbf{u}_{\ell i} = (x_{\ell i}^0 + u_{\ell, i}^{x}, y_{\ell i}^0 + u_{\ell, i}^{y}, h_\ell)$ in order to minimize the total energy \cite{PhysRevB.98.224102, RevModPhys.85.529}
	\begin{equation}
		E_{\mathrm{tot}} = \sum_\ell \left[E_{\mathrm{NN}}^{(\ell)} +E_{\mathrm{diag}}^{(\ell)}\right] + E_{\mathrm{inter}}.
	\end{equation}
	In the following, we will discuss each term in the energy expression above in more detail.
	\begin{equation}
		E_{\mathrm{NN}}^{(\ell)}=\frac{K_{\ell}}{2}\sum_{\langle i,j \rangle \in\mathrm{BL}_{\ell}}\left[ \left|\mathbf{r}_{\ell j}-\mathbf{r}_{\ell i}\right| - a_\ell\right]^2,
	\end{equation}
	with $a_\ell = 1,\eta_\mathrm{real}$ being the intralayer lattice constants and $K_\ell$ being a phenomenological bond stiffness describing the stiffness of the Bravais lattice BL$_\ell$. The larger $K_\ell$, the less relaxation is to be expected. To additionally penalize shear-like distortions in the relaxation, we also include a diagonal bond stiffness and a connected diagonal elastic energy
	\begin{equation}
		E_{\mathrm{diag}}^{(\ell)} = \frac{K_{\ell}^{\mathrm{diag}}}{2}    \sum_{\langle \langle i,j \rangle \rangle \in\mathrm{BL}_{\ell}}\left[ \left|\mathbf{r}_{\ell j}-\mathbf{r}_{\ell i}\right| - \sqrt{2}a_\ell\right]^2\,.
	\end{equation}
	The total interaction energy of the two layers is modeled by a pairwise Morse potential between atoms of the two layers \cite{10.1021/acs.nanolett.6b04360, PhysRevB.38.9902}
	\begin{equation}
		E_{\mathrm{inter}} = \sum_{(i,j)\in\mathcal{P}_{12}} S(\textbf{r}_{1i}, \textbf{r}_{2j})\, F \left[ \left( 1-e^{-\alpha(|\textbf{r}_{1i}-\textbf{r}_{2j}| - r_0)} \right)^2 -1 \right]\,.
	\end{equation}
	Here, $F$ determines the strength of the interlayer interaction,
	$\alpha$ its spatial decay, and $r_0$ is the equilibrium distance of
	the Morse potential. The function
	$S(\mathbf r_{1i},\mathbf r_{2j})$ smoothly switches the interaction
	to zero over a width $w$ as the in-plane distance approaches the cutoff
	$d_{\mathrm c}$. All interatomic distance vectors are evaluated using
	the periodic minimum-image convention.

	\begin{equation}
		S(\mathbf r_{1i},\mathbf r_{2j})
		=
		\begin{cases}
			1,                                                                                                                                                       & \left| \left(\mathbf r_{2j}-\mathbf r_{1i}\right)_{\parallel}    \right| \leq d_{\mathrm c}-w,        \\
			\dfrac{1}{2}\left[1+ \cos\left( \pi \frac{ \left| \left(\mathbf r_{2j}-\mathbf r_{1i}\right)_{\parallel} \right| -d_{\mathrm c}+w}{w}    \right)\right], & d_{\mathrm c}-w < \left| \left(\mathbf r_{2j}-\mathbf r_{1i}\right)_{\parallel}\right|<d_{\mathrm c}, \\
			0,                                                                                                                                                       & \left|\left(\mathbf r_{2j}-\mathbf r_{1i}\right)_{\parallel}
			\right|\geq d_{\mathrm c}.
		\end{cases}
	\end{equation}

	The relaxed atom positions also lead to a change of the nearest neighbor intralayer hopping amplitudes \cite{PhysRevB.80.045401, Ribeiro_2009}
	\begin{equation}
		t_0^{(\ell)} = t_{ij}^{(\ell)}\to t_0^{(\ell)} \exp\left(-\beta_\ell \frac{|\textbf{r}_{i,\ell} - \textbf{r}_{j,\ell}| - a_\ell}{a_\ell}\right)\,.
	\end{equation}

	In the code we choose as before the lattice constants $a_{1,2} = 1, \eta_\mathrm{real}(\theta)$, the spring constants $K_{1,2}=5$, $K_\mathrm{diag}=5$, $h = 1$, $F = 1.8$,
	$\beta_{1,2} = 1$, $\alpha = 3$, $d_c = 2.8$, $w=0.4$ as well as $r_0 = 1$. We would like to mention here, that the choice of the distance between the layers $h=1$ and the choice of $r_0=1$ in the Morse potential results in a pair of atoms favoring stacking on top of each other in z-direction. This is because their Morse potential energy is minimized for the atoms having a distance $r_0 = 1$ to each other, which is already satisfied by their z-component difference $h$. Since however the total energy of many atoms with respect to each other has to be minimized, this is of course only true to a certain extent, as atoms stacking vertically may change the bond lengths to the neighbors resulting in an energy penalty.\\
	For the performed relaxation of the family of lattices as shown in \figref{fig:SQ RELAXATION}, four quantities were calculated. The largest normalized displacement amplitudes
	\begin{equation}
		\frac{u_{\ell,\max}}{a_\ell}\,,
	\end{equation}
	where $u_{\ell,\max}=\max_i\lVert\mathbf{u}_{\ell i}\rVert$ range between $4\,\%$ at $27.7^\circ$ and $25\,\%$ at $26.4^\circ$ in layer one and $4\,\%$ at $25.6^\circ$ and $20\,\%$ at $26.7^\circ$ in layer two. The corresponding root-mean-square displacement amplitudes defined through
	\begin{equation}
		u_{\ell,\mathrm{RMS}}=\sqrt{N_\ell^{-1}\sum_i\lVert\mathbf{u}_{\ell i}\rVert^2} / a_\ell
	\end{equation}
	vary between 1--$15\%$ in layer 1 and 1--$12\%$ in layer 2. Generally the displacement amplitudes tend to increase upon approaching the GMA, while the moiré unit cell increases in size as well.\\

	Furthermore bond strains were calculated. The nearest-neighbor bond strain is defined by the relative change of the bond length upon relaxation. For a nearest-neighbor bond between atoms $i$ and $j$ in layer $\ell$, this results in
	\begin{equation}
		\varepsilon_{\ell,ij} = \frac{r^{\mathrm{rel}}_{\ell,ij}-a_\ell}{a_\ell},
	\end{equation}
	where $r^{\mathrm{rel}}_{\ell,ij}$ is the relaxed bond length, $a_1=1$, and $a_2=\eta_{\mathrm{real}}$. A positive value denotes tensile strain, whereas a negative value denotes compressive strain.\\
	The maximum absolute nearest-neighbor bond strain, $\max_{ij}\lvert\varepsilon_{\ell,ij}\rvert$ ranges from 4--$7\%$ in layer 1 and 2--$4.5\%$ in layer 2. This corresponds to an extremely strong relaxation, that was chosen on purpose to demonstrate the stability of the band flattening against this process. The maximum strains also increase upon approaching the GMA. The corresponding root-mean-square bond strains,
	\begin{equation}
		\varepsilon_{\ell,\mathrm{RMS}} = \sqrt{\frac{1}{N_{\mathrm{bonds},\ell}}         \sum_{ij}\varepsilon_{\ell,ij}^{2}
		}
	\end{equation}
	are 2--$3\%$ in layer 1 and around $1\%$ in layer 2. These values indicate that the largest strains are localized, while the typical bond deformation is considerably smaller. Strains of a few percent are physically plausible for compliant 2D systems and phenomenological moiré relaxation models. Nevertheless, the local maxima of approximately $7\%$ are sufficiently large that the harmonic-spring approximation should be regarded as a phenomenological description rather than a quantitatively accurate material-specific elastic model. This implies, that the performed relaxation is unrealistically large. We have however chosen the parameters in such a way to demonstrate, that the seen effect of the band flattening towards the GMA is stable against some phenomenological lattice distortions. Changing the spring constants and the Morse potential values in a way, such that the relaxation yields more realistic values also does not change the visibility of the band flattening for $\theta   \to \theta^*$.\\

	In summary it is clear that for modest hybridization strength between the materials the tight-binding model and a continuum model description of the interface yields qualitatively and also quantitatively very similar results. Furthermore a very similar phenomenological relaxation including shear spring constants also does not destroy the flat bands expected at twist angles close to the GMA.

	A list of other CRPs for the square-square lattice combination can be taken from \tableref{tab:square-square-crps}.
	\begin{table}[H]
		\centering
		\caption{CRPs for two twisted and scaled square lattices in the region $0^\circ\leq\theta^*\leq45^\circ$, $1/2\leq\eta_{\mathrm{rec}}^*\leq5/2$, and $\lvert\mathbf v_{0/1}\rvert/b_{\mathrm{sq}}\leq2$. Here $\eta_{\mathrm{rec}}^*=b_{\mathrm{ssq}}/b_{\mathrm{sq}}$. Symmetry-equivalent solutions are identified, and only the shortest common momentum is retained when the same CRP occurs more than once. For $\Gamma\Gamma$, $\mathbf v_1$ is listed because $\mathbf v_0=0$ is trivial. The scanned region consists of $0\leq \theta\leq45^\circ$ and $0.5\leq \eta\leq2.5$.}
		\label{tab:square-square-crps}
		\begingroup
		\small
		\setlength{\tabcolsep}{3pt}
		\renewcommand{\arraystretch}{0.95}
		\resizebox{\textwidth}{!}{%
			\begin{tabular}{cccccc}
				\arrayrulecolor{black}\specialrule{0.5pt}{0pt}{0pt}
				\arrayrulecolor{white}\specialrule{1.5pt}{0pt}{0pt}
				\arrayrulecolor{black}\specialrule{0.5pt}{0pt}{0pt}
				\multicolumn{2}{c}{high-symmetry point} & \multicolumn{2}{c}{CRP}  &                 & Properties                                                                                                                           \\
				\cmidrule(lr){1-2}\cmidrule(lr){3-4}\cmidrule(lr){5-6}
				Square                                  & scaled Square            & $\theta^*$      & $\eta_\mathrm{rec}^* = b_\mathrm{ssq}/b_\mathrm{sq}$ & $|\textbf{v}_0|/b_\mathrm{sq}$ & Band structure and relevant momentum vectors \\
				\midrule

				$\Gamma$\rule{0pt}{0.60cm}              & $\Gamma$                 & $0^\circ$       & $1$                                                  & $1$                            &
				\multirow{6}{*}{\parbox[c]{7.6cm}{%
						\begin{minipage}[c]{0.50\linewidth}\raggedright
							2D reconstruction with $C_{4z}$ and $C_{2z}$; the nonzero transfers form $C_{4z}$-related square stars. Here $(m_1,m_2)=(1,1)$ and $m=1$.
						\end{minipage}\hfill
						\begin{minipage}[c]{0.46\linewidth}\centering
							\includegraphics[width=\linewidth,height=2.4cm,keepaspectratio]{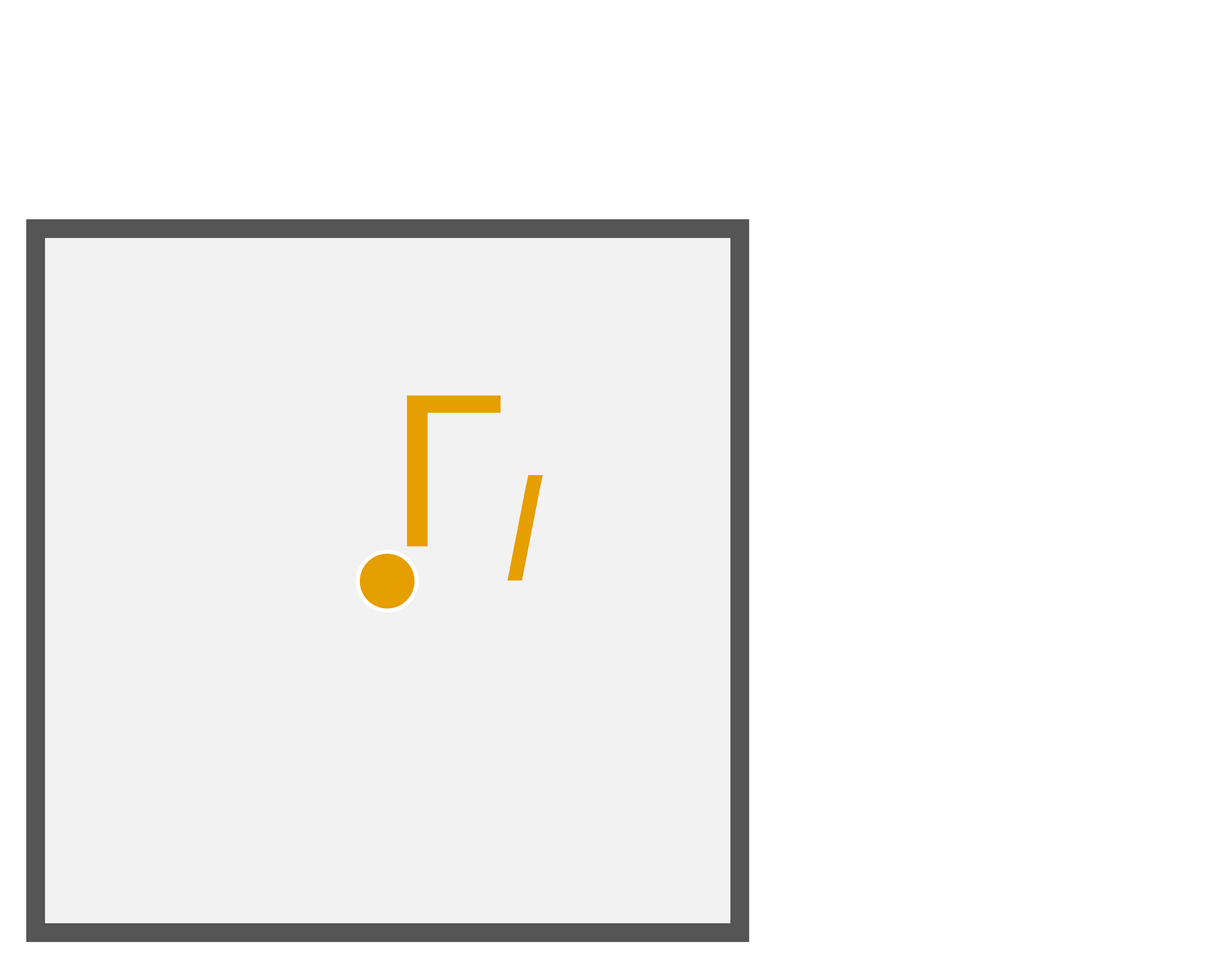}
						\end{minipage}}}                                                                                 \\
				                                        &                          & $45^\circ$      & $1/\sqrt{2}$                                         & $1$                            &                                              \\
				                                        &                          & $45^\circ$      & $\sqrt{2}$                                           & $\sqrt{2}$                     &                                              \\
				                                        &                          & $\arctan(1/3)$  & $\sqrt{2/5}$                                         & $\sqrt{2}$                     &                                              \\
				                                        &                          & $0^\circ$       & $2$                                                  & $2$                            &                                              \\
				                                        & \rule[-0.30cm]{0pt}{0pt} & $\arctan(1/2)$  & $2/\sqrt{5}$                                         & $2$                            &                                              \\
				\midrule

				$\Gamma$                                & $X$                      & $0^\circ$       & $2$                                                  & $1$                            &
				\multirow{10}{*}{\parbox[c]{7.6cm}{%
						\begin{minipage}[c]{0.50\linewidth}\raggedright
							Fixed $\Gamma X_i$ channel is 1D with $C_{2z}$. 2D reconstruction in second order using $|\textbf{v}_0|$ over $X_1 \to \Gamma \to X_2$. $(m_1,m_2)=(1,2)$ and $m=2$.
						\end{minipage}\hfill
						\begin{minipage}[c]{0.46\linewidth}\centering
							\includegraphics[width=\linewidth,height=2.4cm,keepaspectratio]{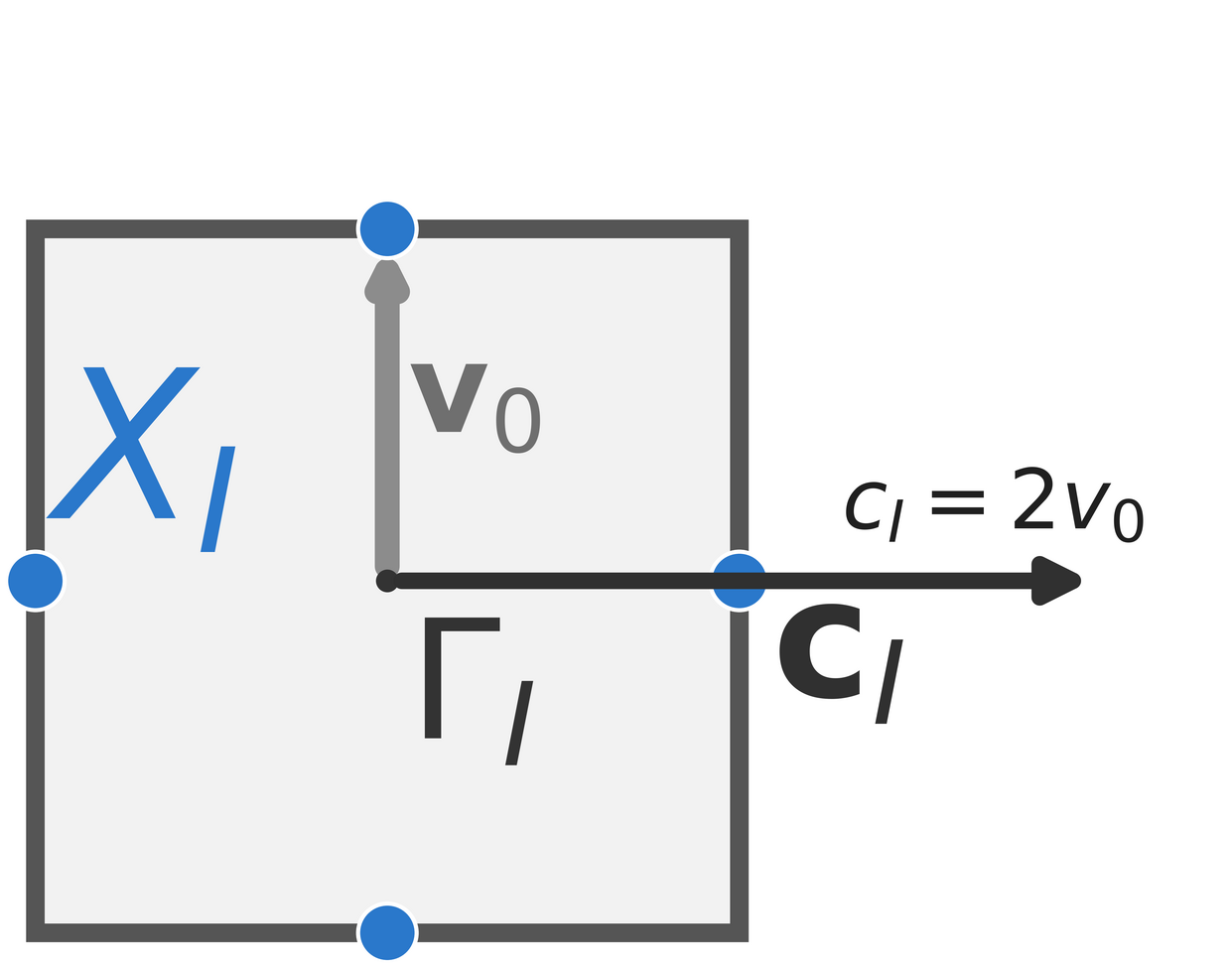}
						\end{minipage}}}                                                      \\
				                                        &                          & $\arctan(1/2)$  & $2/\sqrt{5}$                                         & $1$                            &                                              \\
				                                        &                          & $0^\circ$       & $2/3$                                                & $1$                            &                                              \\
				                                        &                          & $\arctan(2/3)$  & $2/\sqrt{13}$                                        & $1$                            &                                              \\
				                                        &                          & $\arctan(1/3)$  & $2\sqrt{2/5}$                                        & $\sqrt{2}$                     &                                              \\
				                                        &                          & $45^\circ$      & $2\sqrt{2}/3$                                        & $\sqrt{2}$                     &                                              \\
				                                        &                          & $\arctan(1/5)$  & $2\sqrt{2/13}$                                       & $\sqrt{2}$                     &                                              \\
				                                        &                          & $\arctan(1/2)$  & $4/\sqrt{5}$                                         & $2$                            &                                              \\
				                                        &                          & $0^\circ$       & $4/3$                                                & $2$                            &                                              \\
				                                        &                          & $\arctan(2/3)$  & $4/\sqrt{13}$                                        & $2$                            &                                              \\
				\midrule

				$\Gamma$                                & $M$                      & $45^\circ$      & $\sqrt{2}$                                           & $1$                            &
				\multirow{9}{*}{\parbox[c]{7.6cm}{%
						\begin{minipage}[c]{0.50\linewidth}\raggedright
							$\Gamma M_i$ 2D with $C_{4z}$. $(m_1,m_2)=(1,2)$ and $m=2$.
						\end{minipage}\hfill
						\begin{minipage}[c]{0.46\linewidth}\centering
							\includegraphics[width=\linewidth,height=2.4cm,keepaspectratio]{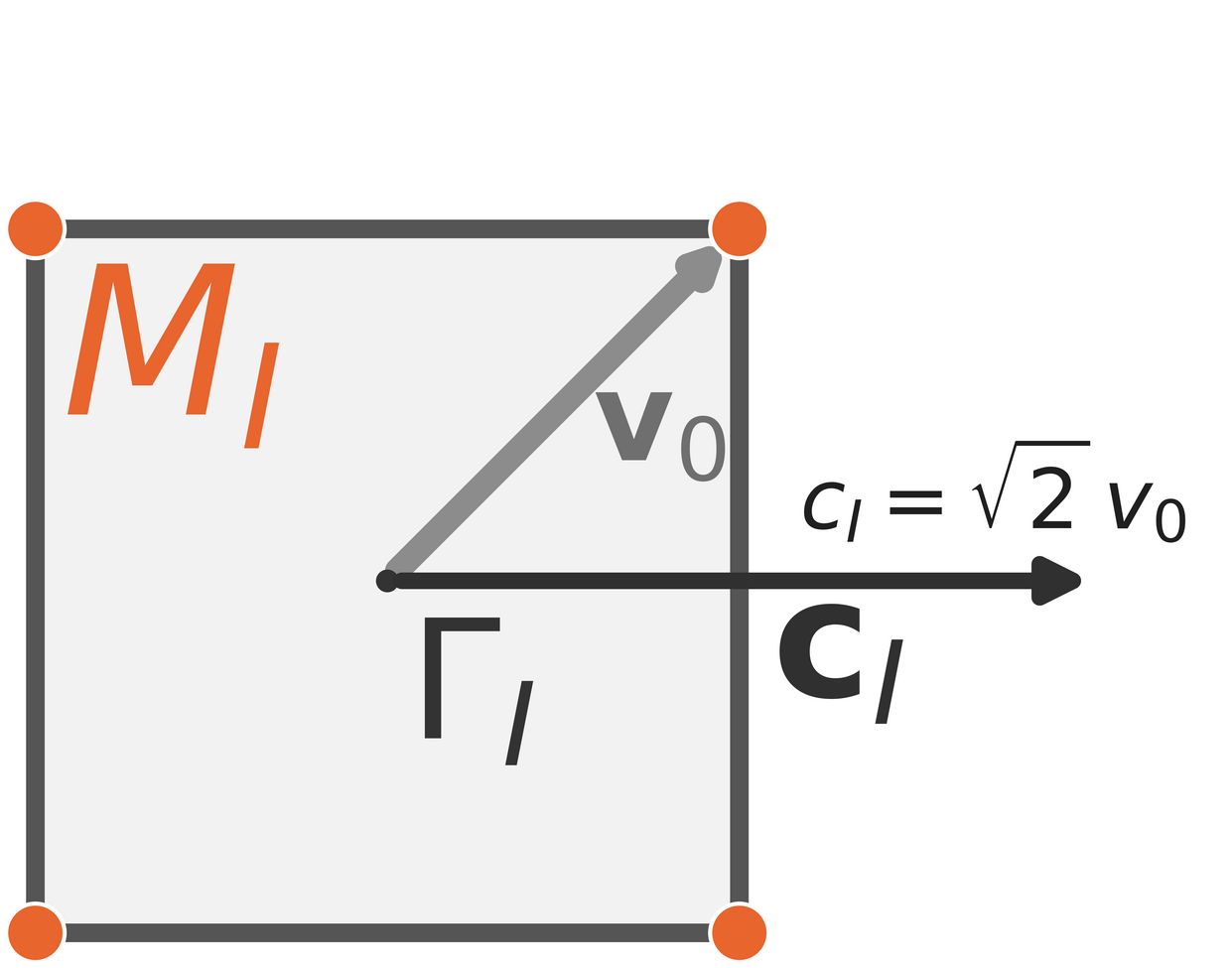}
						\end{minipage}}}                                                                                                                                  \\
				                                        &                          & $\arctan(1/3)$  & $\sqrt{2/5}$                                         & $1$                            &                                              \\
				                                        &                          & $0^\circ$       & $2$                                                  & $\sqrt{2}$                     &                                              \\
				                                        &                          & $\arctan(1/2)$  & $2/\sqrt{5}$                                         & $\sqrt{2}$                     &                                              \\
				                                        &                          & $0^\circ$       & $2/3$                                                & $\sqrt{2}$                     &                                              \\
				                                        &                          & $\arctan(2/3)$  & $2/\sqrt{13}$                                        & $\sqrt{2}$                     &                                              \\
				                                        &                          & $\arctan(1/3)$  & $2\sqrt{2/5}$                                        & $2$                            &                                              \\
				                                        &                          & $45^\circ$      & $2\sqrt{2}/3$                                        & $2$                            &                                              \\
				                                        &                          & $\arctan(1/5)$  & $2\sqrt{2/13}$                                       & $2$                            &                                              \\
				\midrule

				$X$                                     & $M$                      & $45^\circ$      & $1/\sqrt{2}$                                         & $1/2$                          &
				\multirow{11}{*}{\parbox[c]{7.6cm}{%
						\begin{minipage}[c]{0.50\linewidth}\raggedright
							$X_iM$ 1D with $C_{2z}$. In second order 2D reconstruction via $X_i \to M \to X_j$ for $i\neq j$. Here $(m_1,m_2)=(2,2)$ and $m=2$.
						\end{minipage}\hfill
						\begin{minipage}[c]{0.46\linewidth}\centering
							\includegraphics[width=\linewidth,height=2.4cm,keepaspectratio]{figures/square_BZ_X.png}
						\end{minipage}}}                                                                                       \\
				                                        &                          & $\arctan(1/3)$  & $\sqrt{5/2}$                                         & $\sqrt{5/2}/2$                 &                                              \\
				                                        &                          & $\arctan(1/7)$  & $1/\sqrt{2}$                                         & $\sqrt{5}/2$                   &                                              \\
				                                        &                          & $\arctan(1/3)$  & $\sqrt{5}/3$                                         & $\sqrt{5}/2$                   &                                              \\
				                                        &                          & $45^\circ$      & $3/\sqrt{2}$                                         & $3/2$                          &                                              \\
				                                        &                          & $\arctan(1/3)$  & $3/\sqrt{10}$                                        & $3/2$                          &                                              \\
				                                        &                          & $\arctan(1/5)$  & $3/\sqrt{26}$                                        & $3/2$                          &                                              \\
				                                        &                          & $\arctan(3/11)$ & $\sqrt{13/10}$                                       & $\sqrt{13}/2$                  &                                              \\
				                                        &                          & $\arctan(7/9)$  & $\sqrt{13/10}$                                       & $\sqrt{13}/2$                  &                                              \\
				                                        &                          & $\arctan(1/5)$  & $\sqrt{13/18}$                                       & $\sqrt{13}/2$                  &                                              \\
				                                        &                          & $\arctan(7/17)$ & $1/\sqrt{2}$                                         & $\sqrt{13}/2$                  &                                              \\

				\arrayrulecolor{black}\specialrule{0.5pt}{0pt}{0pt}
				\arrayrulecolor{white}\specialrule{1.5pt}{0pt}{0pt}
				\arrayrulecolor{black}\specialrule{0.5pt}{0pt}{0pt}
			\end{tabular}%
		}%
		\endgroup
	\end{table}

	\section{Projected two-band Hamiltonian}\label{app:projected-ham}\label{sec:methods-topological-flat-bands}
	Here we provide the details of the model of \equref{Ham} introduced in \secref{sec:topological-flat-bands}, and present the analytical argument for the rise of the Chern numbers $C_\pm=\pm1$. We then explicitly construct the degenerate subspaces at the two $\ctz\Theta$ protected nodes $P\in\{\Gamma,\zb\}$ and the projected Hamiltonians $h^P_\vq$, and derive the velocities and masses quoted in \equref{eq:projected-params}. Throughout we stay on the $k_y=0$ line.

	\subsection{Model and band structure}\label{app:tfb-model}
	We choose coordinates such that $\vdb$ points along the $x$ direction and rescale $k_x\rightarrow k_x/\db$, such that $(k_x, k_y) \in \mbz=[-\frac12, \frac12) \times \mathbb{R}$. Since the shortest matched momentum vanishes, $\vv_0 = 0$, the sites of both layers lie at the same momenta $\vk + \mathcal{Q}$, where $\mathcal{Q} = \mathcal{D}I = \{n\vdb\}$ is a chain, each unit cell of which hosts one site per layer. The tunneling matrix $T_0$ accounts for the on-site channel $\vv_0 = 0$ and $T_\pm$ for the subleading channels $\vv\in\{\vc, -\vc\}$, while channels with $|\vv| \geq 2|\vc|$ are neglected. In contrast to the scalar amplitudes $T(\vv)$ in \equref{eq:schematic-ham}, the tunneling matrices act on the pseudospin of the Dirac surface states.
	To preserve \trs ($\Theta = \sy\mathcal{K}$, where $\mathcal{K}$ denotes complex conjugation) and \ctz symmetry ($\ctz = \sz$), the tunneling matrices in \equref{Ham} are constrained to the form \cite{PhysRevB.110.125143}
	\begin{align}
		T_0 = & a_0 \sigma_0 + i a_z \sz, & T_\pm = & b_0 \sigma_0 \pm b_x \sx \pm b_y \sy + i b_z \sz,\label{eq:tunneling-matrices}
	\end{align}
	where $a_i$ and $b_j$ are real parameters.

	In the uncoupled model, the parent cones sit at the energies $E_\ell$ at the $\Gamma$ point of the mBZ and are folded back into the first $\mbz$ along the $k_x$ direction, leading to a tower of linearly intersecting bands, while along $k_y$ the bands keep dispersing linearly up to $\pm \infty$. The tunneling terms are off-diagonal in layer space and gap out all crossings between states with different layer polarization: $T_0$ gaps out crossings between states in the same shell, while $T_\pm$ gap out the crossings one rung up / down the energy ladder. This effectively leads to two sets of bands which are separated from the rest of the spectrum by a gap of the order of $T_0$ and $T_\pm$ [see \figref{fig:minimal-chern-model}(a)]. The remaining crossings are located at $\Gamma = (0,0)$ and the zone boundary $\zb = (\frac12, 0)$, originate from the parent Dirac cones, and are protected by $\ctz\Theta$ symmetry. They can only be gapped out by a \trs breaking term, such as the Zeeman term $B\sz$. [For a more detailed discussion of the resulting band structure we refer to Sec. IV. B of \refcite{PhysRevB.110.125143}.] In the following we focus on the two bands at the Fermi level, which are highlighted in \figref{fig:minimal-chern-model}(a).

	\subsection{Rise of Chern numbers}\label{app:tfb-chern}
	Since the two remaining nodes at $\Gamma$ and $\zb$ are pinned to the $\ctz$ invariant points and protected by $\ctz\Theta$ symmetry, we expect (and numerically find) the Berry curvature to be localized around those nodes, over a finite range of small $\ctz\Theta$ breaking terms $B \sz$.
	This observation significantly reduces the complexity of the problem, as we only need to consider the two $\ctz\Theta$ protected nodes.
	Locally, both crossings can be projected onto a two-band Dirac Hamiltonian
	\begin{equation}\label{eq:projected-dirac}
		h^P_\vq = v_x^P q_x \eta_z - v_y^P q_y \eta_y + m^P \eta_x,
	\end{equation}
	whose integrated Berry curvature gives a half-integer contribution to the total Chern number, such that the relative sign of the contributions from the two nodes determines whether the system is topologically trivial or non-trivial. Here $\vq$ is the small momentum deviation from the crossing at $P\in\{\Gamma,\zb\}$, and $\eta_j$ are the Pauli matrices in the degenerate subspace at $P$.

	In Appendices~\ref{app:tfb-subspaces} and \ref{app:tfb-projection} we explicitly construct the degenerate subspaces within the $M_y$-symmetric parameter subspace [$a_z=b_x=b_z=0$ in \equref{eq:tunneling-matrices}], where $M_y$ is a mirror symmetry of the Hamiltonian along $k_y = 0$, and find that the matrix elements at the two nodes are
	\begin{align}
		v_x^P = & v_F \db, & v_y^P = & v_F M^P, & m^P = & B M^P,\label{eq:projected-params}
	\end{align}
	where $M^P\in \mathbb{R}$ is a dressing factor determined by the overlap of the involved basis states, see \appref{app:tfb-projection}. Comparing this to the bare single layer Hamiltonians, the moir\'e reconstruction rescales the dispersions, however, since the chirality [$\chi^P = \sign(v_x^P v_y^P)$] and the projected mass are rescaled by the same factor, the half-integer contribution to the Chern number $\delta C_\pm^P = \pm \frac{1}{2}\chi^P\sign(m^P) = \pm \frac12 \sign(B)$ remains independent of $M^P$. For the cone at $P=\Gamma$, this is expected, since it directly originates from the bare Dirac cone of layer $\ell=1$, which is smoothly deformed by the moir\'e reconstruction. For the cone at the zone boundary $P=\zb$, one needs to look a bit closer to identify the bare parent Dirac cone: it originates from the bare Dirac cone of layer $\ell=2$ at $E\approx E_2$, one branch of which crosses the shifted copy of its partner branch, folded by one momentum shell, precisely at the zone boundary. The dashed lines in \figref{fig:minimal-chern-model}(a) trace these two branches and indicate how the $\zb$ cone arises from them [see \appref{app:tfb-projection} for a detailed derivation].

	Therefore, the two relevant Dirac cones inherit their topological properties from the respective bare parent cones in the individual layers, and, since they have equal chiralities, the half Chern contributions add up and we find topological bands with $C_\pm  = \pm1$ upon opening a gap via $B>0$.

	\subsection{Degenerate subspaces}\label{app:tfb-subspaces}
	To determine the states spanning the degenerate subspaces, we introduce the $k_y$ mirror operator $M_y = \one_n \otimes \tau_0 \otimes \sy$ where $\one_n$ is the identity operator in the shell space, $\tau_0$ is the identity in the layer space and $\sy$ is the Pauli matrix in the pseudospin space.

	The tunneling matrices in \equref{Ham} are constrained by \trs and \ctz symmetry to the form of \equref{eq:tunneling-matrices}, with real parameters $a_i$ and $b_j$. The combination $\ctz\Theta$ acts as $\sx \mathcal{K}$ in pseudospin space, leaves the shell index invariant, and is preserved for all real $a_i$, $b_j$.

	It is easy to see that $M_y$ commutes with the Hamiltonian along $k_y=0$, as long as $a_z = b_x = b_z = 0$ and $B = 0$.
	This subspace is the anchor point for the analysis.
	Since we are investigating topological properties, it is expected that all results that are based on $M_y$ are robust against small perturbations which break the symmetry.

	Depending on the eigenvalue $\sy=\pm 1$, each eigenstate factorizes as
	\begin{equation}\label{eq:my-state-factorization}
		\ket{u_\pm} = \ket{\phi_\pm}\otimes\ket{\sy=\pm},
	\end{equation}
	where $\ket{\phi_\pm}$ describes the orbital degrees of freedom (shell and layer space) and $\ket{\sy=\pm}$ are the $\sy$ eigenstates (pseudospin space).
	Within each $\sy=\pm1$ sector, momentum only enters as a constant shift $\pm v_F \db k_x \, \one_n\otimes\tau_0$.
	This holds for the full Hamiltonian including the interlayer tunneling, since for $a_z=b_x=b_z=0$ all tunneling matrices commute with $\sy$ [dashed lines in \figref{fig:minimal-chern-model}(a)].
	The orbital states $\ket{\phi_{\pm,\alpha}}$ are therefore independent of $k_x$, and every band is the straight line
	\begin{equation}\label{eq:linear-bands}
		E_{\pm, \alpha}(k_x, k_y=0) = \varepsilon_\alpha \pm v_F \db k_x,
	\end{equation}
	where $\varepsilon_\alpha$ are the eigenvalues at $k_x=0$. Since the two sectors are related by shell reflection $n\rightarrow -n$, one set of eigenvalues $\{\varepsilon_\alpha\}$ suffices, \ie no $\pm$ label is needed: at $\vk=0$, \ctz acts as shell reflection combined with $\sz$, which anticommutes with $\sy$ and therefore maps the two sectors onto each other.
	Furthermore, the spectrum $\varepsilon_\alpha$ carries a ladder structure which can be seen by introducing the shell translation operator $V$, which shifts the shell index by one, \ie $$(Vu)_n = u_{n+1}.$$ Since $H_{nm}(k_x+1) = H_{n+1,m+1}(k_x)$, the Hamiltonian satisfies $$H(k_x+1) = V H(k_x) V^\dagger,$$ such that $V\ket{u}$ is an eigenstate of $H(k_x+1)$ whenever $\ket{u}$ is an eigenstate of $H(k_x)$. Combining this with \equref{eq:linear-bands} and using that $V$ acts trivially on pseudospin, we identify $V\ket{u_{\pm, \alpha}}$ as an eigenstate of $H(0,0)$ in the same sector,
	\begin{equation}\label{eq:spec-ladder}
		H(0,0)V\ket{u_{\pm,\alpha}} = \left(\varepsilon_\alpha \mp v_F \db\right) V\ket{u_{\pm,\alpha}}.
	\end{equation}
	Applying $V$ therefore shifts a state by one level of spacing $v_F \db$ along the spectrum, downwards in the $\sy=+1$ and upwards in the $\sy=-1$ sector.

	Since all bands within a sector are straight lines with equal slopes, the only possible crossings are between bands of different sectors. They occur when $E_{+,\alpha}=E_{-,\beta}$ in \equref{eq:linear-bands}, \ie at
	\begin{equation}\label{eq:crossing}
		k_x^\ast = \frac{\varepsilon_\beta - \varepsilon_\alpha}{2\, v_F \db}.
	\end{equation}
	This condition selects the degenerate subspace spanned by $\ket{u_{+,\alpha}}$ and $\ket{u_{-,\beta}}$ at each node.

	At $\Gamma$, \equref{eq:crossing} requires $\varepsilon_\beta = \varepsilon_\alpha$, so the two states are the ``same level'' in the two sectors. We denote them $\ket{u_\pm^1}$ [the crossing at $E\approx 0$ marked $\Gamma$ in \figref{fig:minimal-chern-model}(a)].
	The second set of states we want to highlight crosses near $E\approx E_2=-0.7$ and will be denoted by $\ket{u_\pm^2}$. As we will see later, this folds onto the $\zb$ cone marked in \figref{fig:minimal-chern-model}(a).

	In the uncoupled band structure, those two crossings correspond to the two original, unfolded Dirac cones in the individual layers. At this point it is important to note that the superscripts $1/2$ are inspired by the layer indices $\ell=1/2$ of the uncoupled model. In \figref{fig:minimal-chern-model}(a), where the color encodes the layer polarization (blue for layer $\ell=1$, red for layer $\ell=2$), it is clear that the states around $k_x=0$ are indeed dominated by the $\ell=1/2$ layer, respectively. However, the layers still hybridize and the states $\ket{u_\pm^{1/2}}$ are not fully layer polarized.

	\subsection{Projected Hamiltonians}\label{app:tfb-projection}
	We first want to focus on the node around $k_x=0$, for which the projected Hamiltonian is straightforward to construct. As mentioned above the states in the individual sectors share the same $\alpha$ and the degenerate subspace is simply spanned by $\ket{u_\pm^1}$. We denote by $\eta_j$ the Pauli matrices acting in this basis, such that $\eta_z=+1$ ($-1$) picks out $\ket{u_+^1}$ ($\ket{u_-^1}$). The projected Hamiltonian is then $h^\Gamma_\vq = \mathcal{P}\,H(\vq)\,\mathcal{P}$ with $\mathcal{P}=\ket{u_+^1}\bra{u_+^1}+\ket{u_-^1}\bra{u_-^1}$, and we expand to linear order in the momentum $\vq=(q_x,q_y)$ measured from the node and in the $\ctz\Theta$ breaking field $B$.

	Before we start, it is important to fix the gauge. The orbital parts $\ket{\phi_\pm^1}$ are each only defined up to a $U(1)$ phase, $\ket{\phi_\pm^1}\to e^{i\alpha_\pm}\ket{\phi_\pm^1}$, which is nothing but the gauge freedom of the two bands. Under such a rephasing the orbital overlap picks up a phase,
	\begin{equation}
		M^\Gamma\equiv\bra{\phi_+^1}\phi_-^1\rangle \;\longrightarrow\; e^{i(\alpha_--\alpha_+)}\,M^\Gamma,
	\end{equation}
	so that the choice $\alpha_--\alpha_+=-\arg M^\Gamma$ makes $M^\Gamma$ real. We note that both the transverse velocity $v_y^\Gamma$ and the mass $m^\Gamma$ below are set by the same matrix element $M^\Gamma$, and this one gauge choice therefore fixes them at once. The physically meaningful combination, the chirality times the mass, does, of course, not depend on the gauge.

	We now need the matrix elements of the perturbations in the pseudospin space. Since only the Dirac part $v_F\db(k_x+n)\sy - v_F k_y\sx$ of $h^{(n)}_\ell(\vk)$ [\equref{eq:single-layer-ham}] carries $\vk$ dependence, the momentum derivatives are simply
	\begin{equation}
		\partial_{k_x}H = v_F\db\,\one_n\otimes\tau_0\otimes\sy,\qquad
		\partial_{k_y}H = -v_F\,\one_n\otimes\tau_0\otimes\sx,
	\end{equation}
	and the \trs breaking term reads $B\,\one_n\otimes\tau_0\otimes\sz$. Choosing $\ket{\sy=\pm}=\tfrac{1}{\sqrt2}(1,\pm i)^T$, the pseudospin matrix elements we need are
	\begin{align}
		\bra{\pm}\sy\ket{\pm} & =\pm1, & \bra{\pm}\sy\ket{\mp} & =0, \nn  \\
		\bra{+}\sx\ket{-}     & =-i,   & \bra{-}\sx\ket{+}     & =+i,     \\
		\bra{+}\sz\ket{-}     & =+1,   & \bra{-}\sz\ket{+}     & =+1, \nn
	\end{align}
	whereas $\bra{\pm}\sx\ket{\pm}=\bra{\pm}\sz\ket{\pm}=0$.

	With this at hand the projection is straightforward. As $\sy$ is diagonal in our basis and $\braket{\phi_\pm^1|\phi_\pm^1}=1$, the $k_x$ term stays diagonal, $\bra{u_\pm^1}\partial_{k_x}H\ket{u_\pm^1}=\pm v_F\db$, and does not mix the two states. Both $\sx$ and $\sz$, on the other hand, connect opposite pseudospins, so that the $k_y$ term and the mass term are purely off-diagonal,
	\begin{align}
		\bra{u_+^1}\partial_{k_y}H\ket{u_-^1} & = -v_F\,M^\Gamma\,\bra{+}\sx\ket{-} = i\,v_F M^\Gamma, \\
		\bra{u_+^1}B\,\sz\ket{u_-^1}          & = B\,M^\Gamma\,\bra{+}\sz\ket{-} = B\,M^\Gamma.
	\end{align}
	Using that $M^\Gamma$ is real by our gauge choice, we can collect everything into
	\begin{equation}
		h^\Gamma_\vq = \begin{pmatrix}
			v_F\db\,q_x                        & B\,M^\Gamma + i\,v_F M^\Gamma\,q_y \\[2pt]
			B\,M^\Gamma - i\,v_F M^\Gamma\,q_y & -v_F\db\,q_x
		\end{pmatrix}
		= v_F\db\,q_x\,\eta_z - v_F M^\Gamma\,q_y\,\eta_y + B\,M^\Gamma\,\eta_x,
	\end{equation}
	where we dropped the constant energy offset $\varepsilon^1\,\eta_0$ of the node. Comparing with the general form of \equref{eq:projected-dirac}, we can simply read off the velocities and the mass,
	\begin{align}
		v_x^\Gamma & = v_F \db,                            \\
		v_y^\Gamma & = v_F\,\bra{\phi_+^1}\phi_-^1\rangle, \\
		m^\Gamma   & = B\,\bra{\phi_+^1}\phi_-^1\rangle,
	\end{align}
	which, with $M^\Gamma = \bra{\phi_+^1}\phi_-^1\rangle$, are exactly the expressions quoted in \equref{eq:projected-params}.

	The half-Chern contribution is essentially fixed by the sign of the product of those quantities. Since the orbital overlap appears twice it cancels and the contribution to the Chern number simply reads $$\delta C_\pm^\Gamma= \pm \frac{1}{2}\sign(B),$$
	where the $\pm$ subscript denotes the band $B_\pm$ above and below the gap, respectively.

	The same strategy applies when analyzing the zone boundary cone at $P=\zb$. Intuitively, one might already expect that the zone boundary cone is a folded version of the $\ell=2$ center cone. To show this more formally, and to extend the argument deep into the layer-hybridized regime, we apply \equref{eq:crossing} at $k_x^\ast = 1/2$, which requires $\varepsilon_\beta - \varepsilon_\alpha = v_F\db$.

	The $\sy=-1$ partner is therefore not the same level as at $\Gamma$, but one rung up the ladder. By \equref{eq:spec-ladder} that state is exactly $V\ket{u_{-,\alpha}}$, so the basis for the projected Hamiltonian is given by $\ket{u_+^2}$ and $V\ket{u_-^2}$. Note that this fixes the shell translation by the energies alone, with no assumption about where the states sit in shell space.

	With the basis $\{\ket{u_+^2}, V\ket{u_-^2}\}$ at hand, the projection is completely analogous to the $\Gamma$ cone. The only difference is that the two states now live in neighboring shells [$V$ is unitary up to the truncation of the shell space, so $V\ket{u_-^2}$ is normalized, and it commutes with $\sx$, $\sy$ and $\sz$]. The diagonal $q_x$ term is unchanged, $\bra{u_+^2}\partial_{k_x}H\ket{u_+^2} = v_F\db$ and $\bra{u_-^2}V^\dagger\,\partial_{k_x}H\, V\ket{u_-^2} = -v_F\db$, and in the off-diagonal elements one only has to replace the bare overlap by $\bra{\phi_+^2}V\ket{\phi_-^2}$, where the same gauge argument lets us take it real. The velocities and masses now include the shell translation operator $V$ and are given by
	\begin{align}
		v_x^\zb & = v_F \db,   \\
		v_y^\zb & = v_F M^\zb, \\
		m^\zb   & = B M^\zb,
	\end{align}
	with $M^\zb = \bra{\phi_+^2}V\ket{\phi_-^2}$, as quoted in \equref{eq:projected-params}.
	In complete analogy to above, the orbital matrix element can be chosen real and drops out of the expression for the half-integer contribution to the Chern number, $$\delta C^\zb_\pm = \pm\frac12 \sign(B).$$ It is thus equal to that of the center cone. Since the lower (upper) central band is the lower (upper) band of both nodes, the two contributions add up and we find a pair of Chern bands with $C_\pm = \pm\sign(B)$ for the upper and lower band, respectively [cf.\@ \figref{fig:minimal-chern-model}(b,c) at $\db\simeq 1$].

	This argument is exact as long as $M_y$ is preserved [$a_z=b_x=b_z=0$] and \equref{eq:my-state-factorization} holds. Nevertheless, it is robust against perturbations, and we can use it to characterize the topological properties of the bands in a finite parameter space around it.

	\newpage
	\begin{center}
		\large{\bf Supplemental Material on \\ Twisted superlattices beyond homobilayers: \\ Classification, energetic and geometric band flattening, and candidate materials}\\ \vspace{1em}
		\normalsize Henrie L.~Küppers$^{1,2,*}$, Bernhard Putzer$^{1,*}$, and Mathias S.~Scheurer$^{1}$ \\
		{\it $^{1}$Institute for Theoretical Physics III, University of Stuttgart, 70550 Stuttgart, Germany} \\
		{\it $^{2}$Max Planck Institute for Solid State Research, Heisenbergstrasse 1, Stuttgart 70569, Germany}
		\\
		{\it $^{*}$These two authors contributed equally.}
	\end{center}

	\setcounter{section}{0}
	\renewcommand{\appendixname}{Supplementary Note}
	\renewcommand{\thesection}{\arabic{section}}   
	\renewcommand{\thesubsection}{\Alph{subsection}}   
	\counterwithout*{equation}{section}   
	\setcounter{equation}{0}
	\renewcommand{\theequation}{S\arabic{equation}}
	\renewcommand{\theHequation}{S\arabic{equation}}
	\setcounter{figure}{0}
	\renewcommand{\thefigure}{S\arabic{figure}}
	\renewcommand{\theHfigure}{S\arabic{figure}}
	\setcounter{table}{0}
	\renewcommand{\thetable}{S\Roman{table}}
	\renewcommand{\theHtable}{S\Roman{table}}

	\section{Two triangular lattices}

	\subsection{Classification of two twisted triangular lattices}\label{app:TrTrLattices}

	\begin{figure}[H]
		\centering
		\includegraphics[width=\textwidth]{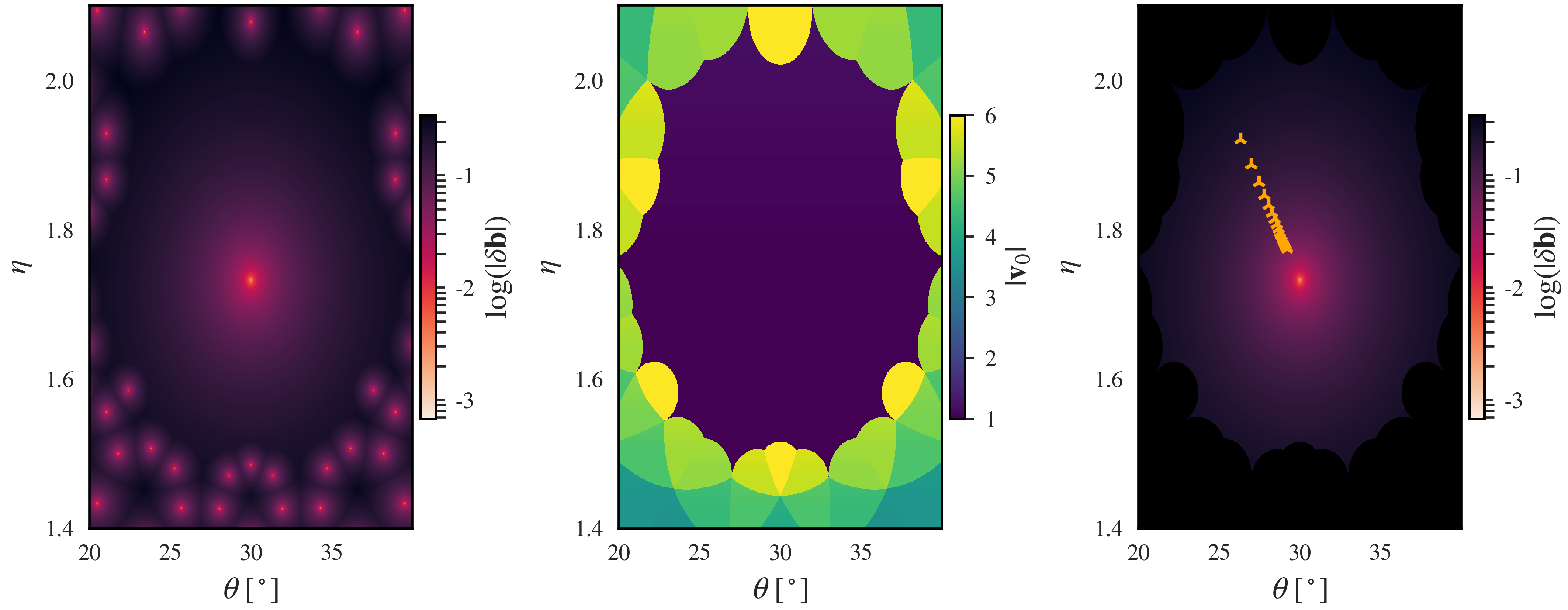}
		\caption{A parameter region of the $\textbf{P}_1 = \Gamma,  \textbf{P}_2= K$ case is scanned for a fixed number of shells, where the leftmost plot shows the smallest $|\vdb|$ value recorded at any parameter combination $(\theta, \eta)$ in the phase diagram. The middle plot shows $ \min_{\textbf{P}_\ell, \textbf{G}_\ell}|\textbf{P}_\ell + \textbf{G}_\ell| \approx |\textbf{v}_0|$ for the pair of reciprocal lattice vectors, for which the minimal $\db$ in the first subplot is found. The last plot identifies the leading order CRP by masking the minimal $\db$ with the approximated $|\textbf{v}_0|$ value. This indicates the reconstruction for which the largest contribution to the interlayer tunneling is expected and that is hence used for the k-space lattice construction. The crosses indicate those values for which the lattice model is constructed using \equref{Tr Commensurability}.}
		\label{fig:TrTr CRP scan}
	\end{figure}

	In \secref{continuum model}, the starting point for the construction of the continuum model is the lattice intersection between the two reciprocal lattices centered around the HSP of interest exactly at the CRP coordinates $(\eta^*,\theta^*)$ [see \equref{eq:def-V}], and the subsequent creation of the momentum transfers $\vdb$ by the rotation of the smallest elements in $V$ as in \equref{eq:def-db} to first order in $\varepsilon_{\eta,\theta}$. Meanwhile, this supplemental note offers an alternative way of thinking about the construction of the momentum transfers, by calculating them immediately from the rotated generally non-intersecting reciprocal lattices.

\begin{figure}[H]
		\centering
		\includegraphics[width=\linewidth]{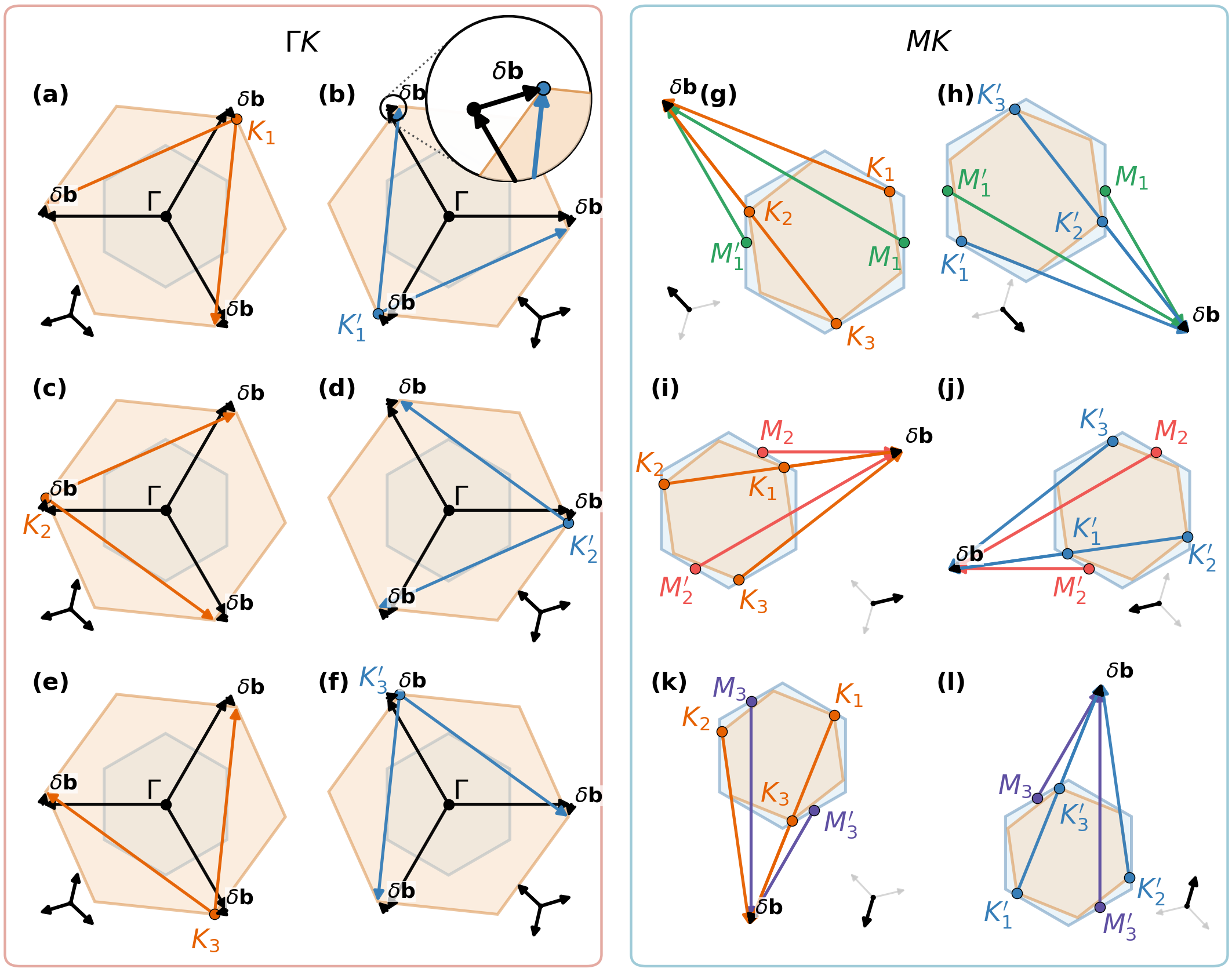}
		\caption{Visualization of the creation of the momentum transfers by twisting two triangular lattices with pockets around $\Gamma$ and $K/K'$ close to $(\theta, \eta) = (30^\circ, \sqrt{3})$ (left) and $M$ and $K/K'$ close to $(\theta, \eta) = (8.2^\circ, 0.86)$ respectively (right). Each case shows below the subfigure for one combination (e.g. $\Gamma K_2$ in (c)) of HSPs the reciprocal lattice vectors, which create all momentum transfers $\vdb$ with the same value of $|\vv_0|$ (scaled by factor of $8.5$). In (g-l) the light gray momentum transfers are those created by one of the $M_{1,2,3}K$ reconstruction but not for the designated $M$ of the subfigure. Generally it is clear, that both the $\Gamma K$ and the $MK$ reconstruction yield six distinct non-collinear momentum transfers $\vdb$ that are connected by $C_{2z}$ and $C_{3z}$ symmetry respectively. The reason why the k-space lattices of the two distinct reconstructions differ is that the momentum transfers of the two cases describe tunneling between different pairwise low-energy degrees of freedom.}
		\label{fig:Pedagogicaldb}
	\end{figure}

	Assume two triangular reciprocal lattices $\Lambda_{\ell}(p)$ with the lattice ratio $\eta = |\textbf{b}_2|/ |\textbf{b}_1|$ at twist angle $\theta$. Assuming pockets around the $\Gamma$ point in lattice 1 and around the $K$ (and, with TRS present, $K'$) points, there might be pairs of reciprocal lattice vectors $(\textbf{G}_{1}, \textbf{G}_2)\in (\Lambda_{1}(p), \Lambda_{2}(p))$ with only a few shells under consideration in both lattices, such that
	\begin{equation}
		\vdb = (\Gamma_1 + \textbf{G}_1) - R(\theta)(K_2 + \textbf{G}_2) = \mathcal{D}\textbf{v} + \mathcal{O}(\varepsilon_\eta^n, \varepsilon_\theta^n),\qquad n\geq 2
	\end{equation}
	is sufficiently small. This is the case in the left column of \figref{fig:Pedagogicaldb} close to $p = (30^\circ, \sqrt{3})$ for three pairs of reciprocal lattice vectors per $K$ and $K'$ points. The insets of each figure show the resulting scaled momentum transfers $\vdb_{1,2,3}$, which inherit the common symmetry of the HSPs creating them. Here this results in three $C_{3z}$ symmetric momentum transfers upon tunneling between the two triangular lattices for each of the $\Gamma K$ and $\Gamma K'$ reconstructions. These two sets of three vectors are pairwise $C_{2z}$ symmetric.

	A proxy for the minimal $|\vv_0|$ needed to find the largest moiré tunneling amplitude under the assumption that $T(\vq)$ decays with increasing $|\vq|$ is then
	\begin{equation}
		\min_{\textbf{P}_\ell, \textbf{G}_\ell}|\textbf{P}_\ell + \textbf{G}_\ell| \approx |\textbf{v}_0|\,,
	\end{equation}
	so approximately the k-space distance of the offset of the momentum transfer from the origin.

	This search for CRPs $p$ is performed for different combinations of HSPs of the interface lattices. In \tableref{triangular lattices characterisation} we characterize them for the combination of two triangular lattices. The table shows, that the reconstructions happening at the moiré interface between two triangular lattices hosting pockets around the $\Gamma M$ or the $MK$ combination do not yield a 2D reconstruction immediately. However, it does hold that in the $\Gamma M$ case all distinct $M_{1,2,3}$ pockets hybridize with the single $\Gamma$ HSP and thus in second order also hybridize with each other. For a more detailed explanation we refer to the discussion connected to \figref{fig:crp-appendix}. The resulting momentum-space lattices of the $\Gamma M$ and $\Gamma K$ reconstructions as well as the $MM$ and $MK$ reconstructions are shown in \figref{fig:crp-overview}(c+d) and \figref{fig:crp-appendix}(e+f), respectively. The complexity of the k-space lattice of the $MK$ case in particular stems from the fact, that e.g. the $M_1$ and $M_2$ points are physically distinct and hence their resulting momentum transfers $\vdb(M_{1/2}, K/K')$ shown in \figref{fig:Pedagogicaldb}(g-j) only connect those very distinct low-energy degrees of freedom during the k-space lattice construction.

\begin{figure}[H]
		\centering
		\includegraphics[width=0.6\textwidth]{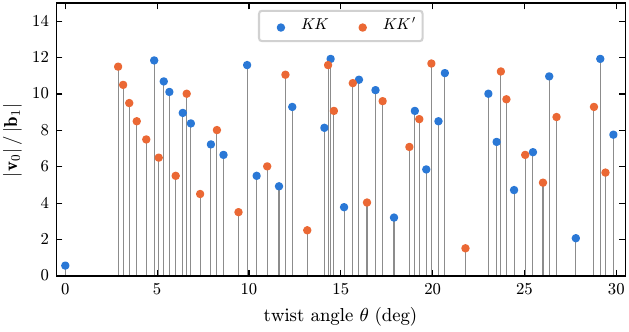}
		\caption{Length $|\vv_0|$ of the shortest coincident momentum, in units of the reciprocal lattice constant $|\textbf{b}_1|$, for all $KK$ (blue) and $KK'$ (orange) CRPs of twisted bilayer graphene ($\eta = 1$) with $|\vv_0|\leq 12\,|\textbf{b}_1|$. Since a $KK$ CRP at $\theta$ is a $KK'$ CRP at $60^\circ-\theta$, the range $0^\circ\leq\theta\leq30^\circ$ is exhaustive. }
		\label{fig:tbg-crp-order}
	\end{figure}

	The same search can be restricted to a single line in parameter space. \figref{fig:tbg-crp-order} shows all $KK$ and $KK'$ CRPs of twisted bilayer graphene ($\eta=1$) with $|\vv_0|\leq 12\,|\textbf{b}_1|$ as a function of the twist angle. The Bistritzer-MacDonald point at $\theta^*=0^\circ$ has by far the shortest $\vv_0$ and hence the largest tunneling amplitude $T(\vv_0)$. All further CRPs sit at the commensurate angles of the bilayer and are of higher order, the next one being the $KK'$ CRP at $\theta^*\approx 21.8^\circ$.

	\begin{table}[tb]
		\centering
		\caption{The characterization of two triangular lattices of different size that are twisted against each other. The first two columns show the HSPs of the two triangular lattices, around which the low-energy states should be located. Columns three and four show the parameters $p = (\theta^*, \eta^*)$ of the CRP, in whose proximity the interface of such a moiré structure can be approximated as crystalline and Bloch's theorem is supposed to hold. The fifth column shows the approximated $|\textbf{v}_0|$-value. The last column gives some properties of the moiré reconstructions, such as their rank ($\Gamma\Gamma$ considers $|\textbf{v}_1|$ as well), the symmetries between the momentum transfers, and the $m$ values as discussed in the main part. It also includes a figure indicating the relevant $\textbf{v}$'s in the Wigner-Seitz cell of $I$. A characterization like this can also be performed with low-energy states away from the HSPs, while in such a case $I$ may be an empty set. This is because $I$ is only guaranteed to be non-empty when multiples of the points $\textbf{P}_\ell$ used for $V$ are themselves reciprocal lattice points. This only holds for $\textbf{P}_\ell$ being an HSP of each reciprocal lattice respectively.}
		\label{triangular lattices characterisation}

		\resizebox{\textwidth}{!}{%
			\begin{tabular}{cccccc}
				\arrayrulecolor{black}
				\specialrule{0.5pt}{0pt}{0pt}
				\arrayrulecolor{white}
				\specialrule{1.5pt}{0pt}{0pt}
				\arrayrulecolor{black}
				\specialrule{0.5pt}{0pt}{0pt}

				\multicolumn{2}{c}{high-symmetry point} & \multicolumn{2}{c}{CRP} &                           & Properties                                                                                                                                         \\

				\arrayrulecolor{black}
				\cmidrule(lr){1-2}
				\cmidrule(lr){3-4}
				\cmidrule(lr){5-6}

				Triangular                              & scaled Triangular       & $\theta^*$                & $\eta_\mathrm{rec}^* = b_\mathrm{str}/b_\mathrm{tr}$ & $|\textbf{v}_{0/1}|/b_\mathrm{tr}$ & Band structure and relevant momentum vectors           \\

				\specialrule{0.75pt}{0pt}{0pt}

				\noalign{\vskip 0.47cm}
				$\Gamma$                                & $\Gamma$                & $0^\circ$                 & $1$                                                  & $1$                                &
				\multirow{4}{*}[0.46cm]{\parbox[c]{8cm}{%
						\begin{minipage}[c]{0.50\linewidth}
							2D rec.\ with $C_{3z}$, $\pm\vdb$, $(m_1,m_2)=(1,1)$; $m=1$.
						\end{minipage}\hfill
						\begin{minipage}[c]{0.45\linewidth}
							\centering
							\includegraphics[width=\linewidth,height=2.6cm,keepaspectratio]{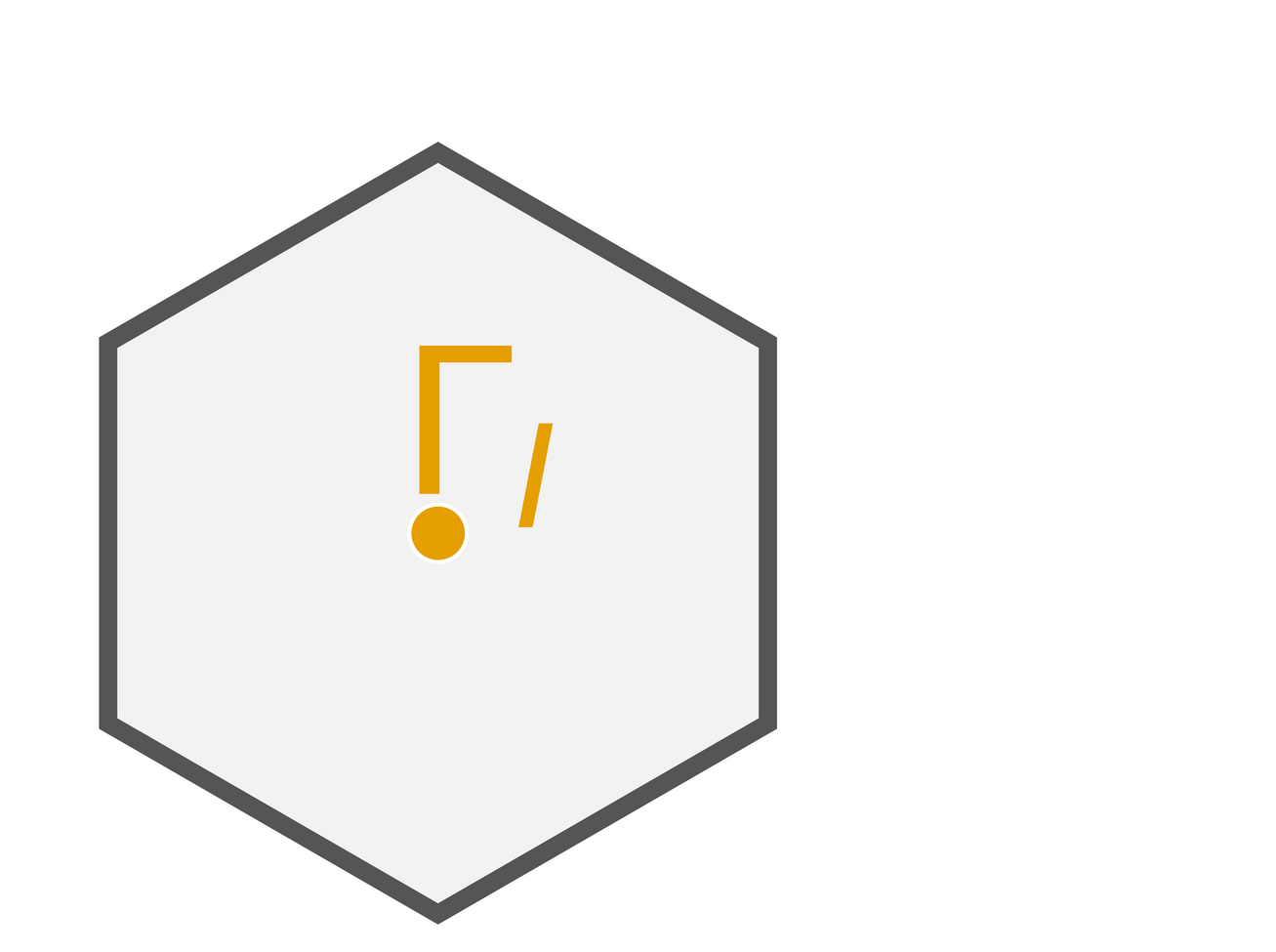}
						\end{minipage}}}                                                                                                                                                     \\
				                                        &                         & $30^\circ$                & $\sqrt{3}/2$                                         & $\sqrt{3}$                         &                                                        \\
				                                        &                         & $30^\circ$                & $2/\sqrt{3}$                                         & $2$                                &                                                        \\
				                                        &                         & $30^\circ$                & $\sqrt{3}$                                           & $\sqrt{3}$                         &                                                        \\[0.47cm]

				\hline

				$\Gamma$                                & $K$                     & $30^\circ$                & $\sqrt{3}$                                           & $1$                                &
				\multirow{7}{*}{\parbox[c]{8cm}{%
						\begin{minipage}[c]{0.50\linewidth}
							2D rec.\ with $C_{3z}$ but without $C_{2z}$. $\Gamma K \overset{C_{2z}}{\leftrightarrow} \Gamma K'$, $(m_1,m_2)=(1,3)$; $m=3$. See also \figref{fig:Pedagogicaldb} (a-f) and \figref{fig:crp-overview}(d).
						\end{minipage}\hfill
						\begin{minipage}[c]{0.45\linewidth}
							\centering
							\includegraphics[width=\linewidth,height=2.6cm,keepaspectratio]{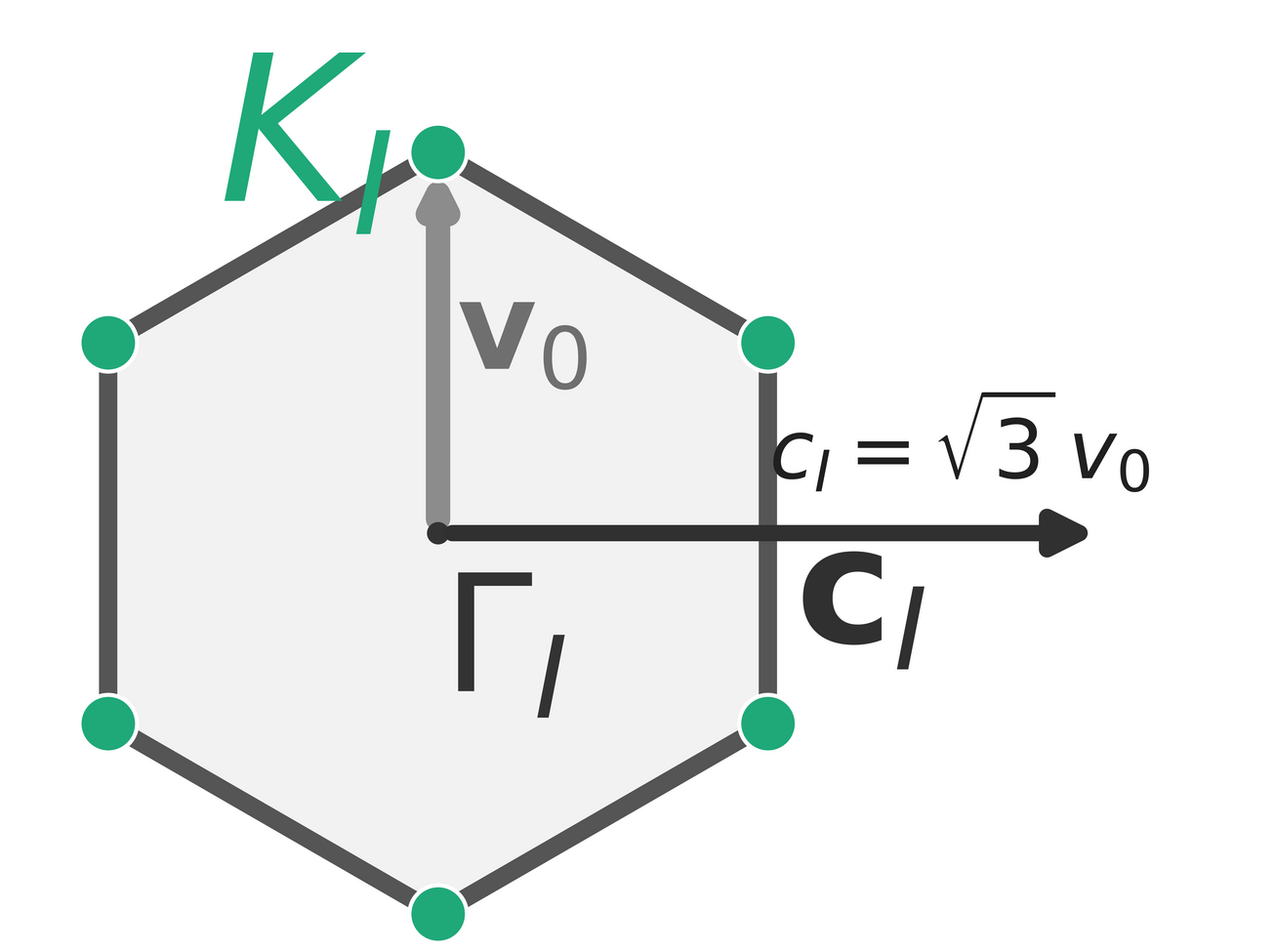}
						\end{minipage}}}                                       \\
				                                        &                         & $30^\circ$                & $\sqrt{3}/2$                                         & $1$                                &                                                        \\
				                                        &                         & $0^\circ$                 & $3/2$                                                & $\sqrt{3}$                         &                                                        \\
				                                        &                         & $\arctan(1/(3\sqrt{3}))$  & $2\sqrt{3/7}$                                        & $2$                                &                                                        \\
				                                        &                         & $\arctan(\sqrt{3}/5)$     & $3/\sqrt{7}$                                         & $\sqrt{3}$                         &                                                        \\
				                                        &                         & $\arctan(1/(2\sqrt{3}))$  & $2\sqrt{3/13}$                                       & $2$                                &                                                        \\
				                                        &                         & $\arctan(\sqrt{3}/7)$     & $3/\sqrt{13}$                                        & $\sqrt{3}$                         &                                                        \\

				\hline

				$\Gamma$                                & $M$                     & $0^\circ$                 & $2$                                                  & $1$                                &
				\multirow{10}{*}{\parbox[c]{8cm}{%
						\begin{minipage}[c]{0.50\linewidth}
							$\Gamma M_i$ 1D rec.\ with $C_{2z}$. $\Gamma M_i \overset{C_{3z}}{\leftrightarrow} \Gamma M_j$ for $i\neq j$, $(m_1,m_2)=(1,2)$; $m=2$. See also \figref{fig:crp-overview}(c).
						\end{minipage}\hfill
						\begin{minipage}[c]{0.45\linewidth}
							\centering
							\includegraphics[width=\linewidth,height=2.6cm,keepaspectratio]{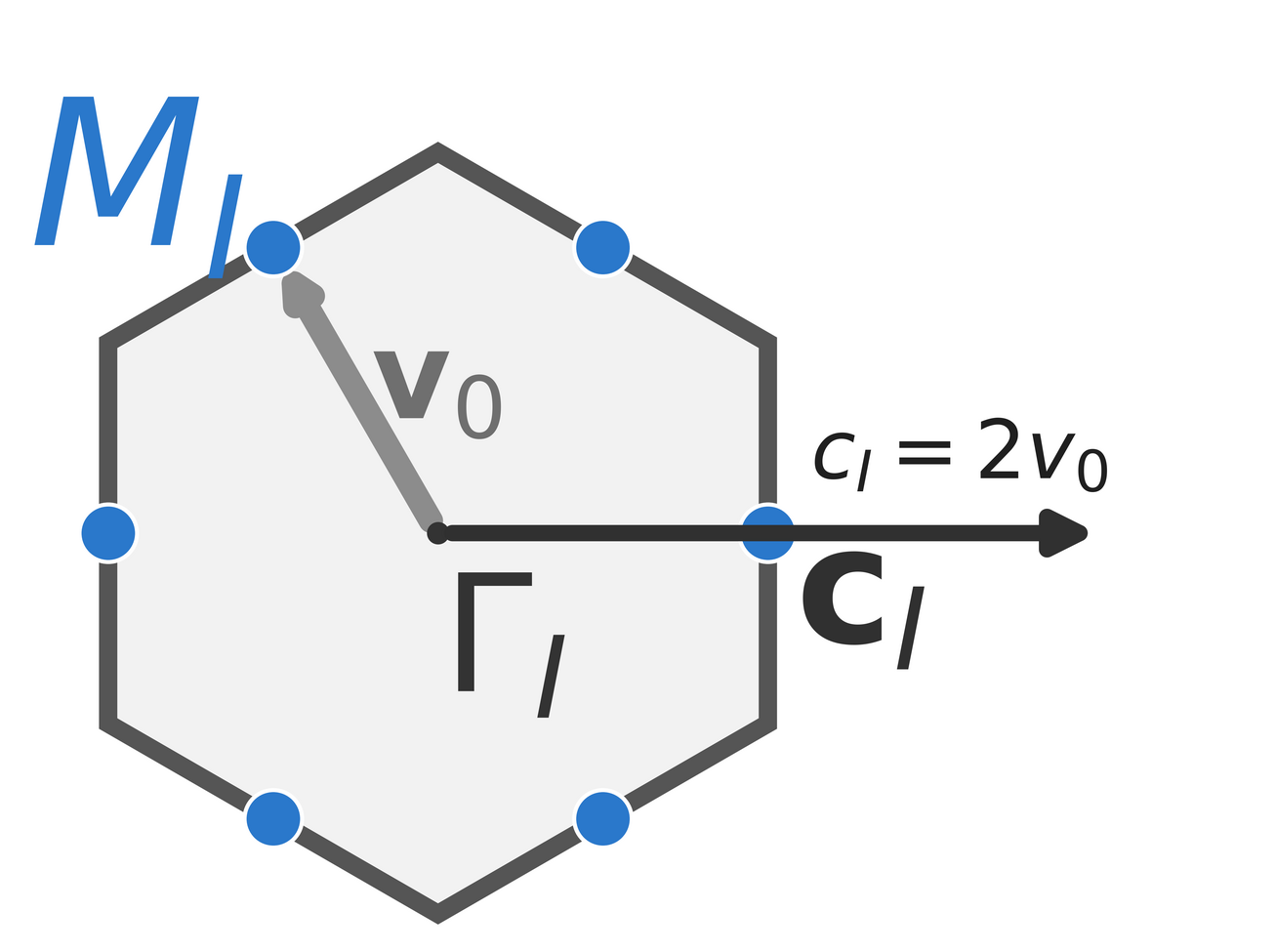}
						\end{minipage}}}                                                                   \\
				                                        &                         & $0^\circ$                 & $4/3$                                                & $2$                                &                                                        \\
				                                        &                         & $\arctan(1/(3\sqrt{3}))$  & $4/\sqrt{21}$                                        & $2$                                &                                                        \\
				                                        &                         & $\arctan(1/(2\sqrt{3}))$  & $2\sqrt{3/13}$                                       & $\sqrt{3}$                         &                                                        \\
				                                        &                         & $\arctan(\sqrt{3}/7)$     & $4/\sqrt{13}$                                        & $2$                                &                                                        \\
				                                        &                         & $\arctan(1/(3\sqrt{3}))$  & $2\sqrt{3/7}$                                        & $\sqrt{3}$                         &                                                        \\
				                                        &                         & $\arctan(\sqrt{3}/5)$     & $4/\sqrt{7}$                                         & $2$                                &                                                        \\
				                                        &                         & $\arctan(\sqrt{3}/4)$     & $4/\sqrt{19}$                                        & $2$                                &                                                        \\
				                                        &                         & $30^\circ$                & $2/\sqrt{3}$                                         & $1$                                &                                                        \\
				                                        &                         & $30^\circ$                & $4/\sqrt{3}$                                         & $2$                                &                                                        \\

				\hline

				$M$                                     & $K$                     & $\arctan(1/(15\sqrt{3}))$ & $\sqrt{3}/2$                                         & $\sqrt{13}/2$                      &
				\multirow{11}{*}{\parbox[c]{8cm}{%
						\begin{minipage}[c]{0.50\linewidth}
							1D rec.\ without $C_{2z}$. $M_iK \overset{C_{2z}}{\leftrightarrow} M_iK'$ and $M_iK \overset{C_{3z}}{\leftrightarrow} M_jK$ for $i\neq j$, $(m_1,m_2)=(2,3)$; $m=6$. See also \figref{fig:crp-appendix}(f) and \figref{fig:Pedagogicaldb} (g-l).
						\end{minipage}\hfill
						\begin{minipage}[c]{0.45\linewidth}
							\centering
							\includegraphics[width=\linewidth,height=2.6cm,keepaspectratio]{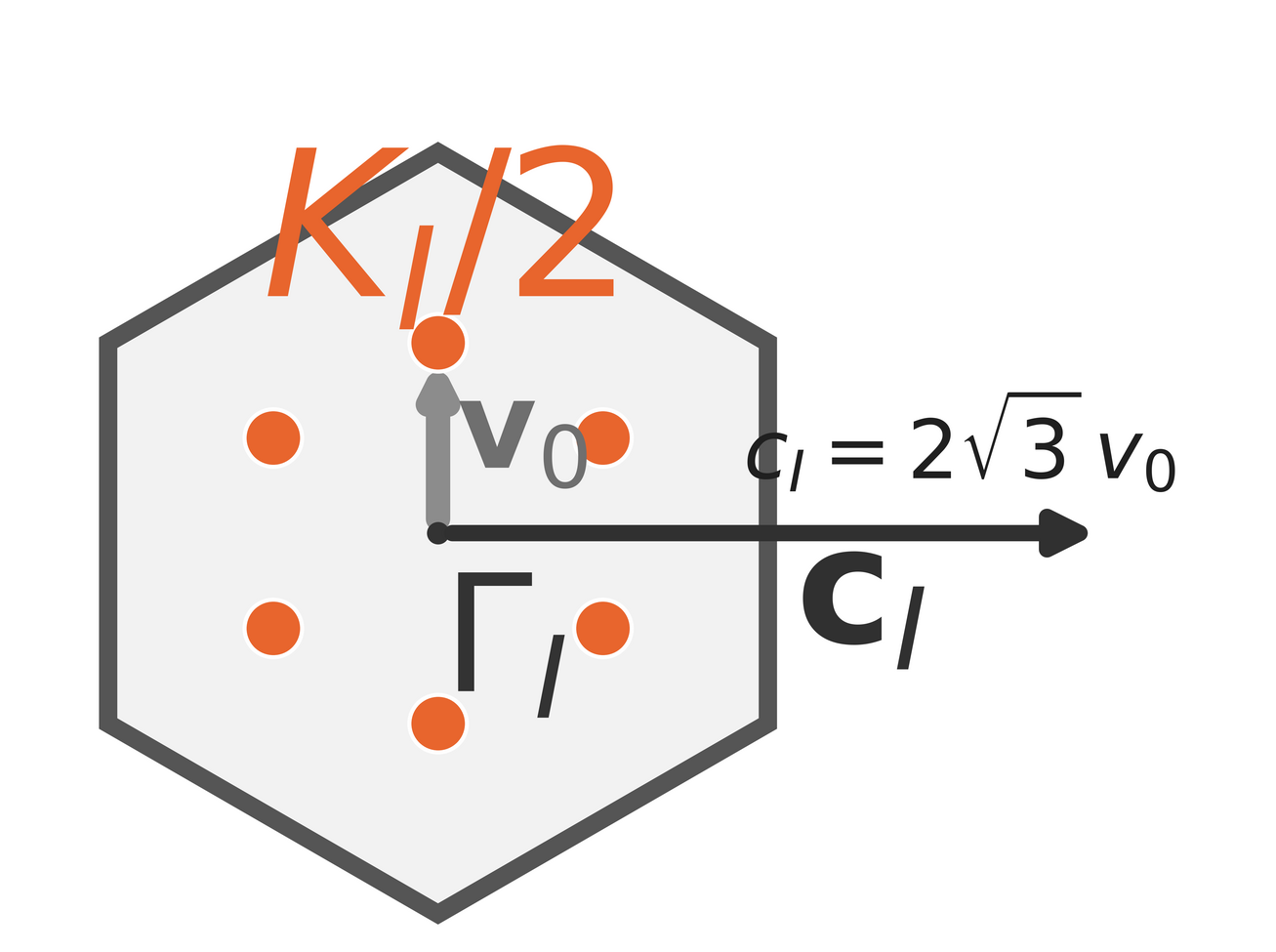}
						\end{minipage}}} \\
				                                        &                         & $\arctan(\sqrt{3}/12)$    & $\sqrt{3}/2$                                         & $\sqrt{7}/2$                       &                                                        \\
				                                        &                         & $\arctan(1/(3\sqrt{3}))$  & $\sqrt{21}/4$                                        & $\sqrt{7}/2$                       &                                                        \\
				                                        &                         & $\arctan(1/(3\sqrt{3}))$  & $\frac{3}{2}\sqrt{3/7}$                              & $3/2$                              &                                                        \\
				                                        &                         & $30^\circ$                & $\sqrt{3}/2$                                         & $1/2$                              &                                                        \\
				                                        &                         & $30^\circ$                & $3\sqrt{3}/4$                                        & $3/2$                              &                                                        \\
				                                        &                         & $\arctan(4/(5\sqrt{3}))$  & $\sqrt{39/28}$                                       & $\sqrt{13}/2$                      &                                                        \\
				                                        &                         & $\arctan(1/(11\sqrt{3}))$ & $\sqrt{39/28}$                                       & $\sqrt{13}/2$                      &                                                        \\
				                                        &                         & $0^\circ$                 & $3/2$                                                & $\sqrt{3}/2$                       &                                                        \\
				                                        &                         & $\arctan(1/(2\sqrt{3}))$  & $\sqrt{39}/4$                                        & $\sqrt{13}/2$                      &                                                        \\
				                                        &                         & $\arctan(1/(3\sqrt{3}))$  & $\sqrt{21}/2$                                        & $\sqrt{7}/2$                       &                                                        \\

				\arrayrulecolor{black}
				\specialrule{0.5pt}{0pt}{0pt}
				\arrayrulecolor{white}
				\specialrule{1.5pt}{0pt}{0pt}
				\arrayrulecolor{black}
				\specialrule{0.5pt}{0pt}{0pt}
			\end{tabular}%
		}%
	\end{table}

	\subsection{A comparable tight-binding model and details on its relaxation}
	To perform a benchmark of the continuum model and the obtained results in the main part we perform a comparison to a tight-binding model and a tight-binding model with relaxation. We find qualitatively good agreement. The two lattices in real space have the lattice constants $|\textbf{a}_1| = 1, |\textbf{a}_2| = \eta_\mathrm{real}$ and the reciprocal lattice constants $|\textbf{b}_i| = 2\pi / |\textbf{a}_i|$.\\

	The continuum model of the twisted triangular lattices with low-energy degrees of freedom around the $\Gamma$ point in lattice 1 and pockets around the $K$ and $K'$ points in lattice 2 hosts three $C_{3z}$ symmetric momentum transfers for each of the $\Gamma K$ and the $\Gamma K'$ reconstructions close to $\theta = 30^\circ$ and $\eta_\mathrm{rec} = \sqrt{3}$. To compare this continuum model to a tight-binding model, we construct two lattices with the lattice constants $1$ and
	\begin{equation}
		\eta_\mathrm{real} = \frac{\sqrt{m^2+nm+n^2}}{3m}\overset{n/m\to 1}{\to} \frac{1}{\sqrt{3}} \label{Tr Commensurability}
	\end{equation}
	at twist angle
	\begin{equation}
		\theta = \arctan \left(\frac{\sqrt{3}n}{2m+n}\right) \overset{n/m\to 1}{\to} 30^\circ\,.
	\end{equation}

	This family of lattices differs in the angle of commensuration and slightly in the lattice constant depending on the choice of $n,m$. Since however this family of real-space lattices also describes for $n/m \to 1$ a set of reciprocal lattices, whose parameters fall close to the CRP for the $\Gamma K$ reconstruction (visualized in \figref{fig:TrTr CRP scan}), we can use it to study how well the continuum model band structures and the tight-binding model band structures agree.

	The tight-binding Hamiltonian consists of an intralayer part
	\begin{equation*}
		\hat{H} =
		\sum_\ell
		\sum_{\textbf{R}^{(\ell)} \in \textbf{BL}_{\theta_\ell}}
		\bigg[
			\mu_\ell
			\hat{c}^\dagger_{\textbf{R}^{(\ell)}}
			\hat{c}_{\textbf{R}^{(\ell)}}
			-
			\sum_{\textbf{a}^{(\ell)} \in
				\{\textbf{a}_1^{(\ell)}, \textbf{a}_2^{(\ell)}\}}
			\frac{t_0^{(\ell)}}{2}
			\hat{c}^\dagger_{\textbf{R}^{(\ell)}}
			\hat{c}_{\textbf{R}^{(\ell)} \pm \textbf{a}^{(\ell)}}
			+ \text{h.c.}
			\bigg]
	\end{equation*}
	with $\mu_\ell$ being the chemical potential of layer $\ell$ and $\textbf{R}^{(\ell)}$ the lattice sites of lattice $\ell$ with twist angle $\theta_\ell$ in the unrotated reference frame. \\
	The interlayer coupling is given by
	\begin{equation*}
		\hat{H}_\mathrm{inter} = \sum_{\textbf{R}\in \textbf{BL}_{\theta_1}}\sum_{\mathbf{\tilde{R}}\in \textbf{BL}_{\theta_2}} t_\mathrm{inter}(\mathbf{\tilde{R}}, \mathbf{R})\hat{c}^\dagger_{\textbf{R}}\hat{c}_{\mathbf{\tilde{R}}} + \text{h.c.}\,.
	\end{equation*}
	The interlayer interaction is assumed to decay exponentially with decay length $\xi$ as
	\begin{equation*}
		\resizebox{0.5\textwidth}{!}{$
				t_\mathrm{inter}(\mathbf{\tilde{R}}- \mathbf{R}) = \begin{cases}
					\quad t_\mathrm{inter}\exp(-|\mathbf{\tilde{R}}- \mathbf{R}|/\xi)\quad \mathbf{\tilde{R}}\in \textbf{BL}_{\theta_2},\,\mathbf{R}\in \textbf{BL}_{\theta_1} \\
					\quad 0 \qquad \mathrm{for}\qquad  |\mathbf{\tilde{R}}- \mathbf{R}|>\textbf{R}_\mathrm{max}\,.
				\end{cases}
			$}
	\end{equation*}
	We choose the parameters $t_1 = 1, t_2 = -1$ with $\mu_1 = 5.9$ and $\mu_2 = 2.9$. This creates pockets around $\Gamma$ in layer 1 and pockets around $K,K'$ in layer 2 both with positive effective mass. We further choose $t_\mathrm{inter} = 0.4$, $\xi = 0.4$ and $\textbf{R}_\mathrm{max}=2\eta_\mathrm{real}\approx 1$.
	The choice of the mBZ is not uniquely defined by the k-space lattice of \figref{fig:crp-overview}(d). In order to get qualitatively good agreement between tight-binding and continuum model, the mBZ is chosen in a way, that the low-energy degrees of freedom all fold back to the $\Gamma$ point of the mBZ. Doing this in \figref{fig:crp-overview}(d) results in the lattice model and the continuum model having the same mBZ area, which in the lattice model is directly defined by the real space commensurability and in the continuum model $|\mathrm{mBZ}|\propto |\vdb|^2$. This choice is further motivated by the non-interacting version of the tight-binding model below, where the two low-energy dispersions fold onto the $\Gamma$ point of the lattice mBZ automatically. We perform a continuum approximation of the dispersion relation around the low-energy degrees of freedom by Taylor expanding the dispersion relation of a nearest-neighbor triangular-lattice tight-binding model to third order (to lift an otherwise present degeneracy of bands)
	\begin{equation*}
		\begin{split}
			\varepsilon_1(\vk)      &
			=
			\mu_1
			-2t_1
			\left[
				\cos\left(a^{(1)}k_x\right)
				+2\cos\left(\frac{a^{(1)}k_x}{2}\right)
				\cos\left(\frac{\sqrt{3}a^{(1)}k_y}{2}\right)
				\right]
			\\
			\varepsilon_2(\vk)      &
			=
			-\mu_2
			+2t_2
			\left[
				\cos\left(a^{(2)}k_x\right)
				+2\cos\left(\frac{a^{(2)}k_x}{2}\right)
				\cos\left(\frac{\sqrt{3}a^{(2)}k_y}{2}\right)
				\right]
			\\
			\varepsilon_1(\vk)      &
			\bigg|_{\vk\approx\Gamma}
			\approx
			\mu_1-6t_1
			+\frac{3}{2}t_1\left(a^{(1)}\right)^2
			\left(k_x^2+k_y^2\right)
			\\
			\varepsilon_{2, K}(\vk) &
			\bigg|_{\vk\approx K}
			\approx
			-\mu_2-3t_2
			+\frac{3}{4}t_2\left(a^{(2)}\right)^2
			\left(k_x^2+k_y^2\right)
			-\frac{\sqrt{3}}{8}t_2\left(a^{(2)}\right)^3
			\left(k_x^3-3k_xk_y^2\right)
			\\
			\varepsilon_{2,K'}(\vk) &
			\bigg|_{\vk\approx K'}
			\approx
			-\mu_2-3t_2
			+\frac{3}{4}t_2\left(a^{(2)}\right)^2
			\left(k_x^2+k_y^2\right)
			+\frac{\sqrt{3}}{8}t_2\left(a^{(2)}\right)^3
			\left(k_x^3-3k_xk_y^2\right).
		\end{split}
	\end{equation*}
	In the following $(n,m) + \chi = (n,m) + (i,j)$ describes the $k$-space translation
	\begin{equation*}
		\vk + n \vdb_1 + m \vdb_2 \to \vk + (n+i) \vdb_1 + (m+j) \vdb_2
	\end{equation*}
	\begin{equation}
		\begin{split}
			H(\vk) = & \sum_{n,m} \Phi_{(n,m)} \begin{pmatrix}
				                                          \varepsilon_1(\vk+n\vdb_1 + m\vdb_2) & t_{0,\Gamma K}                                                                                       & t_{0,\Gamma K'}                                                                                       \\
				                                          t_{0,\Gamma K}                                                        & \varepsilon_{2,K}(R(\theta)\cdot [\vk+n\vdb_1 + m\vdb_2]) & 0                                                                                                     \\
				                                          t_{0,\Gamma K'}                                                       & 0                                                                                                    & \varepsilon_{2,K'}(R(\theta)\cdot [\vk+n\vdb_1 + m\vdb_2])
			                                          \end{pmatrix}\Phi_{(n,m)}^\dagger \\\
			                & + \bigg[\sum_{(n,m)} \sum_{\chi \in \{(1,0),(0,1), (1,1)\}} \Phi_{(m,n) + \chi} \begin{pmatrix}
					                    0              & t_{+,\Gamma K} & 0 \\
					                    t_{-,\Gamma K} & 0              & 0 \\
					                    0              & 0              & 0
				                    \end{pmatrix} \Phi_{(n,m)}^\dagger + h.c.\bigg]                                                                                                                                                                                                               \\
			                & + \bigg[\sum_{(n,m)} \sum_{\chi \in \{(1,0),(0,1), (1,1)\}} \Phi_{(m,n) - \chi} \begin{pmatrix}
					                    0               & 0 & t_{+,\Gamma K'} \\
					                    0               & 0 & 0               \\
					                    t_{-,\Gamma K'} & 0 & 0
				                    \end{pmatrix} \Phi_{(n,m)}^\dagger + h.c.\bigg]
		\end{split}
	\end{equation}

	\begin{figure}[hbt]
		\centering
		\includegraphics{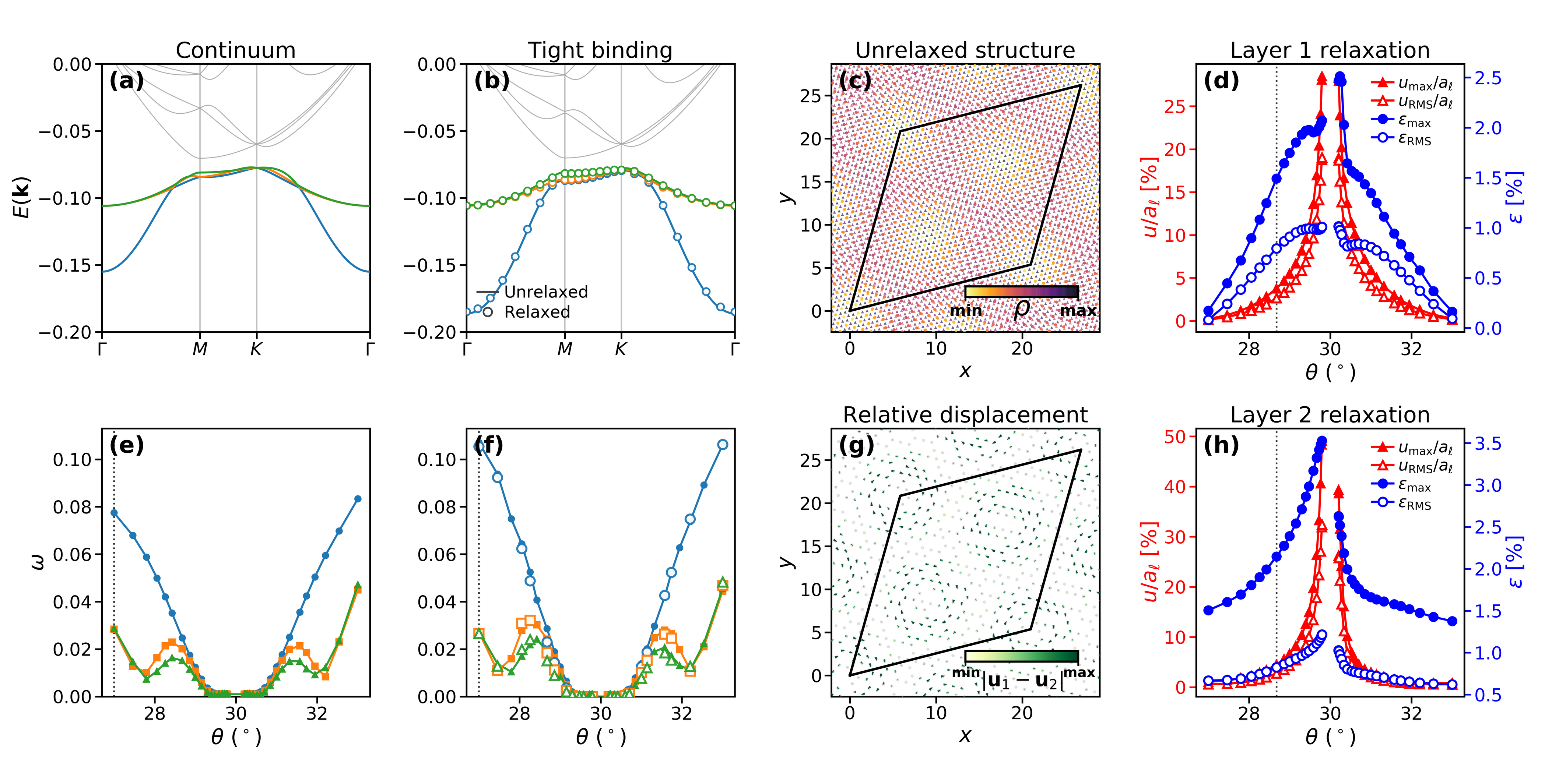}
		\caption{(a + b) Band structure and (e + f) band width $\omega$ versus twist angle of a moiré interface of two triangular lattices of different size hosting pockets around the $\Gamma$ point in one layer and the $K/K'$ point in the other layer at twist angle $\theta = 27^\circ$ and lattice ratio $\eta_\mathrm{real} = \sqrt{91}/18$. (a + e) show the continuum model while (b + f) show the corresponding tight-binding model with nearest-neighbor hopping. The large circles display the implemented relaxation with relaxation parameters and visualization in (d + h) for the twist angle $\theta \approx  28.641^\circ$ and the lattice ratio $\eta_\mathrm{real} = \sqrt{469}/39$. The vanishing bandwidth of the three highlighted bands as the interface parameters approach the CRP $(\theta, \eta_\mathrm{rec})\approx (30^\circ, \sqrt{3})$ is shown at commensurate twist angles of the lattice model. All models qualitatively show the effect and band flattening occurs in reasonable proximity to the GMA. The dots and triangles in subplot (c) show the distance from each lattice site in layer one (dots) to the nearest lattice site in layer two (triangles) without relaxation. (g) Relative displacement $\textbf{u}_1 - \textbf{u}_2$ of lattice sites in layer 1 (dots) towards the nearest atom in layer 2. Arrows indicate the direction and the color indicates the magnitude of the displacement. The relaxation parameters, showing the maximum and root-mean-square (RMS) displacement of atoms in the layers in percent of the lattice constant of said layer, as well as the maximum and RMS bond strain in layer 1 (d) and layer 2 (h).}
		\label{fig:GMA_tb_cm_tr}
	\end{figure}

	Constructing a lattice model exactly for the parameters of the CRP $(\theta, \eta) = (30^\circ, \sqrt{3})$ yields a finite and small $\sqrt{3}\times\sqrt{3}R30^\circ$ moiré unit cell. So reasonably close to the CRP, in the limit of the GMA lattice relaxations may impose restrictions on the band flattening \cite{Li2024, PhysRevB.96.075311}. To study geometrical relaxation we include a phenomenological in-plane relaxation of atoms in our tight-binding calculation. This allows us to analyze, whether the effects discussed in the main part are stable against distortions through lattice relaxations due to energy minimization. We mention here, that for a complete energetic treatment of the issue DFT calculations should be performed, allowing for a definitive statement, whether smaller unit cells are energetically favorable. For this material-specific parameters should be used, that are not given for the toy models at hand.
	The atoms located at the lattice site $\textbf{r}_{\ell i}^0 = (x_{\ell i}^0, y_{\ell i}^0, h_\ell)$ may move to a position $\mathbf{r}_{\ell i}=\mathbf{r}_{\ell i}^{(0)}+\mathbf{u}_{\ell i} = (x_{\ell i}^0 + u_{\ell, i}^{x}, y_{\ell i}^0 + u_{\ell, i}^{y}, h_\ell)$ in order to minimize the total energy \cite{PhysRevB.98.224102, RevModPhys.85.529}
	\begin{equation*}
		E_{\mathrm{tot}} = \sum_\ell [E_{\mathrm{NN}}^{(\ell)}] + E_{\mathrm{inter}}.
	\end{equation*}
	In the following, we will discuss each term in the energy expression above in more detail.
	\begin{equation*}
		E_{\mathrm{NN}}^{(\ell)}=\frac{K_{\ell}}{2}\sum_{\langle i,j\rangle\in\mathrm{BL}_{\ell}}\left[ \left|\mathbf{r}_{\ell j}-\mathbf{r}_{\ell i}\right| - a_\ell\right]^2,
	\end{equation*}
	with $a_\ell = 1,\eta_\mathrm{real}$ being the intralayer lattice constants and $K_\ell$ being a phenomenological bond stiffness. Larger $K_\ell$s yield a larger energy penalty upon movement of atoms due to relaxation.\\
	The total interaction energy of the two layers is modeled by a pairwise Morse potential between atoms of the two layers \cite{10.1021/acs.nanolett.6b04360, PhysRevB.38.9902}
	\begin{equation*}
		E_{\mathrm{inter}} = \sum_{(i,j)\in(\mathrm{BL}_{1}, \mathrm{BL}_{2,\theta})} S(\textbf{r}_{1i}, \textbf{r}_{2j})\, F \left[ \left( 1-e^{-\alpha(|\textbf{r}_{1i}-\textbf{r}_{2j}| - r_0)} \right)^2 -1 \right]\,.
	\end{equation*}
	Here, $F$ determines the strength of the interlayer interaction,
	$\alpha$ its spatial decay, and $r_0$ is the equilibrium distance of
	the Morse potential at which two atoms have the lowest energy. The function
	$S(\mathbf r_{1i},\mathbf r_{2j})$ smoothly switches the interaction
	to zero over a width $w$ as the in-plane distance approaches the cutoff
	$d_{\mathrm c}$.
	\begin{equation*}
		S(\mathbf r_{1i},\mathbf r_{2j})
		=
		\begin{cases}
			1,                                                                                                                                                       & \left| \left(\mathbf r_{2j}-\mathbf r_{1i}\right)_{\parallel}    \right| \leq d_{\mathrm c}-w,        \\
			\dfrac{1}{2}\left[1+ \cos\left( \pi \frac{ \left| \left(\mathbf r_{2j}-\mathbf r_{1i}\right)_{\parallel} \right| -d_{\mathrm c}+w}{w}    \right)\right], & d_{\mathrm c}-w < \left| \left(\mathbf r_{2j}-\mathbf r_{1i}\right)_{\parallel}\right|<d_{\mathrm c}, \\
			0,                                                                                                                                                       & \left|\left(\mathbf r_{2j}-\mathbf r_{1i}\right)_{\parallel}
			\right|\geq d_{\mathrm c}.
		\end{cases}
	\end{equation*}

	The relaxed atom positions also lead to a change of the nearest neighbor intralayer hopping amplitudes \cite{PhysRevB.80.045401, Ribeiro_2009}
	\begin{equation}
		t_0^{(\ell)} = t_{ij}^{(\ell)}\to t_0^{(\ell)} \exp\left(-\beta_\ell \frac{|\textbf{r}_{i,\ell} - \textbf{r}_{j,\ell}| - a_\ell}{a_\ell}\right)\,.
	\end{equation}

	We choose the lattice constants $a_{1,2} = 1, \eta_\mathrm{real}(\theta)$, the spring constants $K_{1,2}=8$, $h = 1$, $F = 0.4$, $\beta_{1,2}=1$, $\alpha = 3$, $d_c = 2.8$, $w=0.4$ as well as $r_0 = 1$. We would like to mention here, that the choice of the distance between the layers $h=1$ and the choice of $r_0=1$ in the Morse potential implies, that for two atoms alone, the relaxation would favor them stacking above each other in z-direction. This is as their Morse potential energy is minimized for the atoms having a distance $r_0 = 1$ to each other, already satisfied by their fixed z-component difference $h$. Since however the total energy of many atoms with respect to each other has to be minimized, this is of course only true to a certain extent, as forcing overlapping of two atoms in z-direction may change intralayer bond lengths leading to a drastic increase of the intralayer energy.\\
	We enforce the condition, that all relaxations add up to zero to remove lattice translations
	\begin{equation}
		\sum_i\mathbf u_{\ell i}=0,\qquad \ell=1,2\,.
	\end{equation}

	In the performed relaxation visualized in \figref{fig:GMA_tb_cm_tr}(g), the largest normalized displacement amplitudes
	\begin{equation}
		\frac{u_{\ell,\max}}{a_\ell}
	\end{equation}
	are $\frac{u_{1,\max}}{1}= 3.77\%$ and $\frac{u_{2,\max}}{\eta_\mathrm{real}}= 4.52\%$, where $u_{\ell,\max}=\max_i\lVert\mathbf{u}_{\ell i}\rVert$. The corresponding root-mean-square displacement amplitudes defined through
	\begin{equation}
		\frac{u_\mathrm{RMS}}{\eta_\ell}=\sqrt{N_\ell^{-1}\sum_i\lVert\mathbf{u}_{\ell i}\rVert^2} / a_\ell
	\end{equation}
	are $2.65\%$ in layer 1 and $2.73\%$ in layer 2. Bond strains were also calculated in the relaxation.

	The nearest-neighbor bond strain is calculated from the relative change of the bond length upon relaxation. For a nearest-neighbor bond between atoms $i$ and $j$ in layer $\ell$, it is defined as
	\begin{equation}
		\epsilon_{\ell,ij} = \frac{r^{\mathrm{rel}}_{\ell,ij}-a_\ell}{a_\ell},
	\end{equation}
	where $r^{\mathrm{rel}}_{\ell,ij}$ is the relaxed bond length, $a_1=1$, and $a_2=\eta_{\mathrm{real}}$. Thus, the strain is the change in nearest-neighbor distance relative to the corresponding unrelaxed lattice constant, rather than the absolute change in bond length. A positive value denotes tensile strain, whereas a negative value denotes compressive strain.\\
	In the investigated structure, the maximum absolute nearest-neighbor bond strain, $\max_{ij}\lvert\varepsilon_{\ell,ij}\rvert$, is $1.49\%$ in layer 1 and $2.15\%$ in layer 2. The corresponding root-mean-square bond strains,
	\begin{equation}
		\epsilon_{\ell,\mathrm{RMS}} = \sqrt{\frac{1}{N_{\mathrm{bonds},\ell}}         \sum_{ij}\varepsilon_{\ell,ij}^{2}
		}
	\end{equation}
	are $0.79\%$ and $0.83\%$ in layer 1 and layer 2 respectively. These values indicate, that the largest strains are localized, while the typical bond deformation is smaller.

	\section{Survival of geometry and topology in another model}

	In the main text we demonstrate, that non-trivial topology may survive in the limit $|\vdb| \to 0$ suggesting topological flat bands. In this Supplementary Note we investigate this property further under the presence of exotic TRS breaking through the moiré interaction.

	In contrast to the $\Gamma\Gamma$ pocket pair of the main text, we here consider two twisted materials whose Dirac cones form a pocket pair of joint order $m=2$ in the classification of \secref{sec:crp-characterization}, \ie at least one of the two cones is located away from the $\Gamma$ point. For these pairs the shortest coincident momentum is non-zero, $\vv_0\neq 0$, such that there is no same-momentum tunneling between the layers, $T_0 = 0$, and the leading channels directly generate an extended reconstruction with momentum transfers $\vdb = \mathcal{D}\vv_0$ [cf.\ \tableref{tab:crp-lattices}].

	We consider this Hamiltonian once for a quasi 1D moiré reconstruction and a single $\vdb$, ($\rank\, I = 1$, \eg $\Gamma M$ or $\Gamma X$ pockets of a square lattice on a triangular lattice), and once for a 2D reconstruction with orthogonal $\vdb$ of identical length ($\rank\, I = 2$, \eg $\Gamma M$ or $MM$ pockets). The latter situation occurs naturally in the used framework for the reconstruction at an interface of two square lattices. The Hamiltonian splits into a direct sum of two Hamiltonians $H_{1,2}$, one hosting a Dirac cone of layer 1 around $k+n\vdb_1 + m \vdb_2$ with $(n+m)\in 2\mathbb{Z}$ and layer 2 Dirac cones around $k+n\vdb_1 + m \vdb_2$ with $(n+m)\in 2\mathbb{Z} + 1$. The Hamiltonian $H_2$ has exactly the inverse properties. $H_1$ and $H_2$ are non-interacting, thus we may focus on only one of the Hamiltonians. The general shape is
	\begin{equation}
		\begin{split}
			H_{1, nm}(\vk) = & [h_D^{(1)}(\vk + n\vdb_1 +m \vdb_2) +  \mu^{(1)} \sigma_0 + B\sigma_z]\delta_{(n+m) = 0 \mod 2}                                                   \\
			                 & + [h_D^{(2)}(R(\theta)[\vk + n\vdb_1 +m \vdb_2])+ \mu^{(2)} \sigma_0 + B\sigma_z] \delta_{(n+m) = 1 \mod 2}                             \\
			                 & +T_+[(\delta_{n+1,m}+\delta_{n,m+1})\delta_{(n+m) = 0\mod2}] + T_-[(\delta_{n-1,m}+\delta_{n,m-1})\delta_{(n+m) = 0 \mod2}] + h.c.\label{rot_Ham}
		\end{split}
	\end{equation}
	describing a k-space square lattice with alternating occupation of type 1 or type 2 Dirac cones and $T_+$ connecting the nearest neighbors where hopping from type 1 to type 2 increases the total momentum, while $T_-$ connects those where hopping from type 1 to type 2 decreases the total momentum. The rotation of the layer two Dirac cones stems from the twisted layer character of the moiré interface.\\
	A unitary base transformation can be applied to the Hamiltonian to remove the rotation matrix and recover the first term of \equref{Ham}. This transformation will subsequently include further hopping terms in the Hamiltonian as well, hence yielding a more complex hopping structure than present in \equref{Ham}.\\
	Applying the unitary transformation
	\begin{equation*}
		\hat{U}(\theta) = \one_2 \otimes \exp(-i\sigma_z \theta/2)\delta_{n,m}
	\end{equation*}
	to the quasi 1D Hamiltonian (even if a $T_0$ term were present) schematically we find
	\begin{equation*}
		\begin{split}
			\hat{U}(\theta)^\dagger H_{nm}(\vk) \hat{U}(\theta)= & \begin{pmatrix}
				                                                       h_D^{(1)}(\vk + n\vdb) +  \mu^{(1)} \sigma_0 + B\sigma_z & T_0\exp(-i\sigma_z \theta/2)                                   \\
				                                                       \exp(i\sigma_z \theta/2)T_0^\dagger                      & h_D  ^{(2)}([\vk + (n+1)\vdb])+ \mu^{(2)} \sigma_0 + B\sigma_z
			                                                       \end{pmatrix} \delta_{n,m} \\
			                                                     & + T_+\exp(-i\sigma_z \theta/2)\delta_{n+1,m} + \exp(i\sigma_z \theta/2)T_-^\dagger\delta_{n-1,m}\,.
		\end{split}
	\end{equation*}
	Associating $ [\overline{T}_{0}, \overline{T}_{+}] = T_{0,+}\exp(- i\sigma_z \theta/2)$ we recover the Hamiltonian of \equref{Ham}, that does not host an explicit rotation.\\

	In the most general case, the hopping amplitudes of the 2D reconstruction $T^{(\vdb_i)}_\pm$ connected to the momentum transfer $\vdb_1$ and $\vdb_2$ may differ and have the general shape
	\begin{equation}\label{TRS preserving}
		T^{(\vdb_i)}_\pm = b_0^{(\vdb_i)}\sigma_0 \pm b_x^{(\vdb_i)} \sigma_x \pm b_y^{(\vdb_i)} \sigma_y + ib_z^{(\vdb_i)} \sigma_z
	\end{equation}
	in order to preserve TRS.\\

	Ideal Chern bands are characterized by the Berry curvature $\Omega(\vk)$ not changing sign in the mBZ, as well as the quantum metric trace and the Berry curvature fulfilling
	\begin{equation}\label{ideal}
		|\Omega(\vk)| = \mathrm{Tr}[g(\vk)]\,.
	\end{equation}
	One goal is to study the idealness of the topologically non-trivial bands in the 2D system. For this we introduce the real quantity
	\begin{equation}
		d_p(\vk) = 100 \cdot \frac{|\mathrm{Tr}[g(\vk)] - |\Omega(\vk)||}{\mathrm{Tr}[g(\vk)]}
	\end{equation}
	as the pointwise percentage difference between the Berry curvature and the quantum metric trace. We further introduce
	\begin{equation}
		D_p = \int_\mathrm{mBZ}d_p(\vk)\mathrm{d}\vk
	\end{equation}
	as the mBZ average of the difference between Berry curvature and quantum metric trace and hence as a trivial one number indicator of the idealness of the Chern band. Similar quantities have also been investigated for a system consisting of twisted bilayer graphene and Sb$_2$Te$_3$ in \cite{Chen2025}.\\

\begin{figure*}[hbt]
		\centering
		\includegraphics[width = \textwidth]{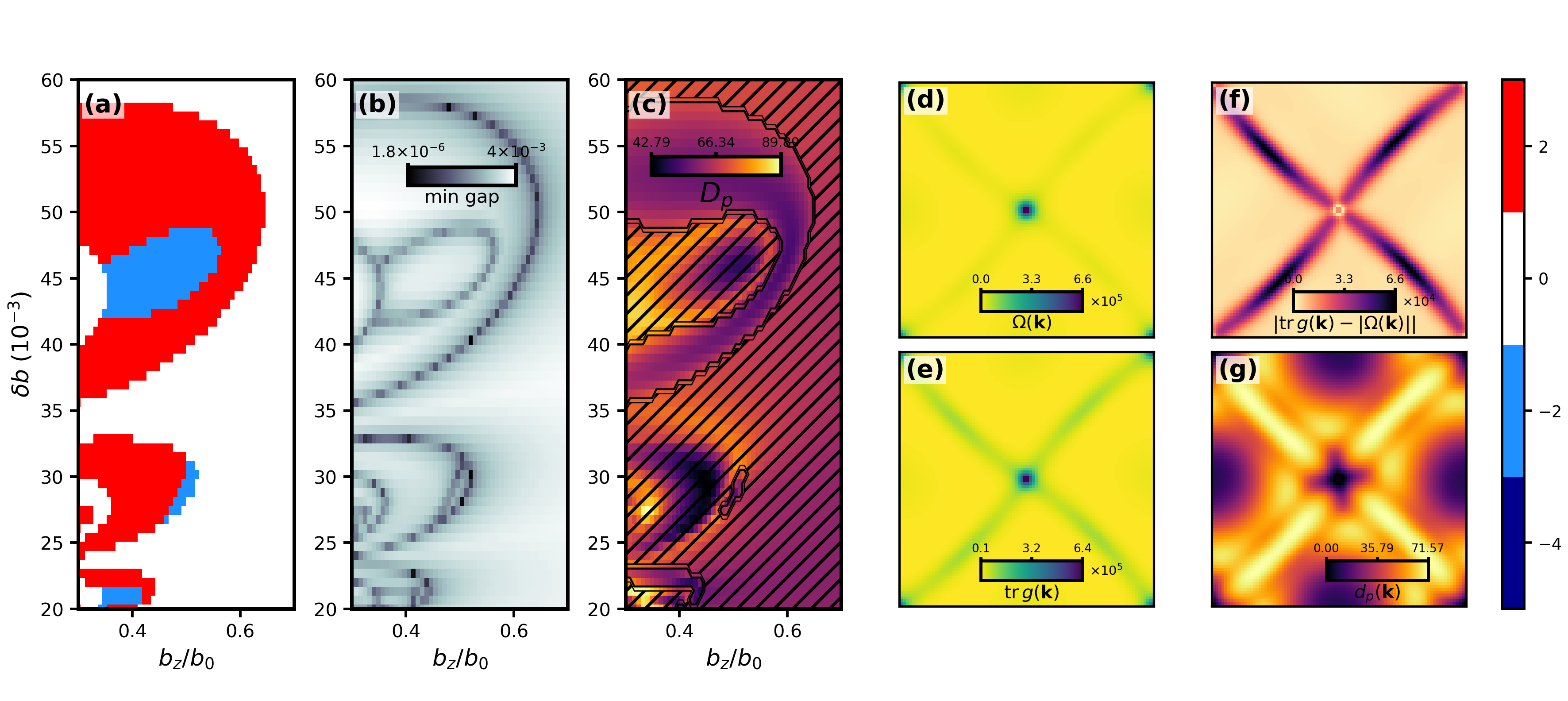}
		\caption{(a) Shows the Chern number phase diagram of a highlighted band in the 2D moiré reconstruction at the interface of two square lattices with (b) indicating the minimal band gap to the neighboring bands. (c) The average percentage difference $D_p$, where the Berry curvature changes sign in the hatched regions. (d-g) show the Berry curvature and the quantum metric trace as well as their absolute and percentage difference for the smallest value of $D_p$ in the phase diagram (a). We use $\mu^{1,2} = 0, B = 0.01, b_0 = 0.02$ and vary $b_z$ and $|\vdb|$. }
		\label{topology and idealness hm0}
	\end{figure*}

	\paragraph{TRS preserving hopping}\leavevmode\\ \figref{topology and idealness hm0} shows the results for the normal TRS preserving hopping $T_\pm$ as in \equref{TRS preserving}. Although we do not find nontrivial Chern numbers in the limit $\db\to 0$, there still exist extended regions with nontrivial band Chern numbers [\figref{topology and idealness hm0}(a)] and constant Berry curvature sign shown by the non-hatched region in \figref{topology and idealness hm0}(c). We also find, that the Chern number changes as $\Delta C = \pm 2$ upon band closing. The figure also shows the Berry curvature $\Omega(\vk)$ [\figref{topology and idealness hm0}(d)] and the quantum metric trace $\mathrm{Tr}[g(\vk)]$ [\figref{topology and idealness hm0}(e)] in the 2D mBZ of the continuum model for the minimal value of $D_p$ in the non-hatched region of \figref{topology and idealness hm0}(c). Both functions follow the same general distribution of higher values without the bound of \equref{ideal} being saturated. While generally ideal Chern bands have a uniform distribution of Berry curvature, this is not the case here. \figref{topology and idealness hm0}(f+g) shows the pointwise absolute and percentage difference between Berry curvature and quantum metric trace.

\begin{figure}[tb]
		\centering
		\includegraphics[width=\textwidth]{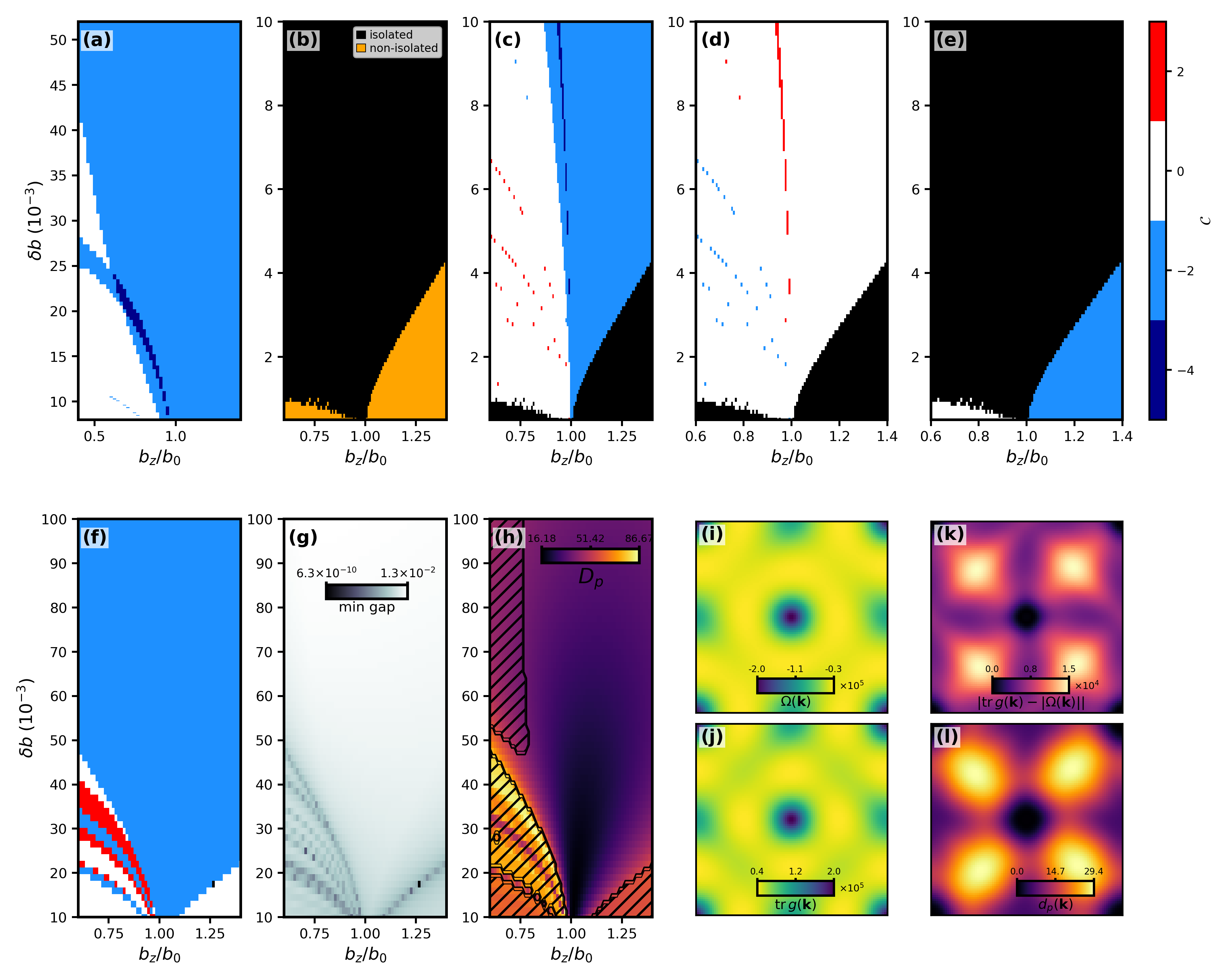}
		\caption{In both the 1D system (first line) and the 2D system (second line) we choose $\mu^{(1,2)} = 0$, and $B = 0.01$, $b_0 = 0.02$, as well as TRS breaking moiré hopping. (a, c-e) show the Chern number phase diagram of the 1D model for approaching the GMA ($\db\to 0$) for different ratios of hopping amplitudes $b_z/b_0$. For small values of $|\vdb|$, one finds regions with non-isolated bands (b) and hence needs to consider the non-Abelian Chern number of these band pairs (e). (c+d) show the Chern number phase diagrams of those bands, that are degenerate in (e). (f) The Chern number phase diagram of the same model with two non-collinear momentum transfers with (g) indicating the minimal band isolation against both neighboring bands. (h) The average pointwise percentage difference between (j) the quantum metric trace $\mathrm{Tr}[g(\vk)]$ and (i) the Berry curvature $\Omega(\vk)$. (k+l) show the pointwise absolute and percentage difference of the figures (i+j).}
		\label{fig:app_exotic_trs}
	\end{figure}

	\paragraph{TRS breaking hopping}\leavevmode \\
	We now assume $T^{(\vdb_1)}_\pm = T^{(\vdb_2)}_\pm = b_0\sigma_0 + b_z\sigma_z$ which explicitly breaks TRS in the 1D system [\figref{fig:app_exotic_trs}(a-e)] and the 2D system [\figref{fig:app_exotic_trs}(f-l)].
	Similar to the main text, we can identify phase diagram regions of the 1D system in \figref{fig:app_exotic_trs}(a) and the 2D system in \figref{fig:app_exotic_trs}(f), where nontrivial Chern numbers survive in the limit $\db\to 0$ for $b_z/b_0 \geq 1$. For $|\vdb|<0.01$ there are regions of the 1D phase diagram where bands are non-isolated and come in pairs [orange region of \figref{fig:app_exotic_trs}(b)] and hence the non-Abelian Chern number calculation is used. However this non-Abelian Chern number does not vanish in the limit $\db\to 0$ either. We find even Chern numbers and transitions of $\Delta C = \pm 2$.\\
	In the 2D system we again study the idealness of the Chern bands. \figref{fig:app_exotic_trs}(h) shows that $D_p(|\vdb|)$ decreases steadily in the limit $\db\to 0$ indicating, that the Chern band becomes more ideal upon approaching the GMA. We identify the parameters, for which $D_p$ is minimal and show the Berry curvature, the quantum metric trace, the absolute difference between the quantities and the pointwise difference in percent in \figref{fig:app_exotic_trs} (i-l). To the best knowledge of the authors a general statement about ideal Chern bands at the GMA is not trivial.

	\section{DFT-fitted tight-binding model of \sbte{} on graphene}
	\label{app:tb}
	In this part of the \SI{} we give details on the density-functional theory (DFT) calculations for a quintuple layer (QL) of \sbte{} on
	graphene and on the DFT-fitted tight-binding model that we derive from them. We first define a minimal model and compare its two
	layers with first-principles band structures (\secref{app:minimal}). We then benchmark its moir\'e bands against DFT for three
	commensurate cells (\secref{app:siesta}) and determine how a perpendicular displacement field shifts the \sbte{} band edge
	relative to the Dirac point (\secref{app:gate}). Finally, we introduce a refined \sbte{} layer and follow both models towards a
	twist angle of $30^\circ$ (\secref{app:refined}). The extension to Bernal bilayer graphene is the subject of
	\SI~\ref{app:bilayer}.

	\subsection{Minimal model and isolated layers}
	\label{app:minimal}

	We describe graphene by a honeycomb lattice with lattice constant $a_G=2.4666\,\Ang$ and the \sbte{} QL by a triangular lattice
	with $a_S=4.2946\,\Ang$ and one site per primitive cell, located at the positions of the Te plane facing graphene. Both lattice
	constants are the PBE-D3 \cite{PBE1996,Grimme2010} values of the relaxed monolayers. Their ratio $a_S/a_G=1.7411$ is close to
	$\sqrt3$, which is why the heterostructure approaches a commensurate $\sqrt3\times\sqrt3$ registry at a twist angle of $30^\circ$.
	A commensurate cell consists of hexagonal supercells $(m_1,n_1)$ of \sbte{} and $(m_2,n_2)$ of graphene with
	$a_S\sqrt{N_1}\simeq a_G\sqrt{N_2}$, where $N_i=m_i^2-m_in_i+n_i^2$ (\refscite{Shallcross2010,lopesdossantosContinuumModelTwisted2012}) and the integers
	refer to the lattice vectors $\vec{a}_1=a(1,0)$, $\vec{a}_2=a(-1/2,\sqrt3/2)$. We strain both layers to the common cell
	constant $a_c=\tfrac12(a_S\sqrt{N_1}+a_G\sqrt{N_2})$, which amounts to opposite strains $\varepsilon=a_c/(a\sqrt N)-1$ with
	$|\varepsilon|\le0.26\,\%$ for all cells used here. The twist angle is $\theta=\varphi(m_2,n_2)-\varphi(m_1,n_1)$ with
	$\varphi(m,n)=\arctan[n\sqrt3/(2m-n)]$. Throughout, we use the family $(m,0)/(2m,m-1)$, which approaches $30^\circ$ for
	$m\to\infty$. Its members with $m=4$, 5, 6 have $\theta=21.79^\circ$, $23.41^\circ$, $24.50^\circ$, $a_c=17.22$, 21.49,
	$25.76\,\Ang$ and 178, 277, 398 atoms, and are small enough for DFT. Graphene lies at $z=0$ and the lower Te plane of the QL at
	the DFT interlayer distance $d_0=3.58\,\Ang$.

	The minimal model contains one spinless orbital per site,
	\begin{align}
		H & = \varepsilon_C\sum_{i\in G}c_i^\dagger c_i + h_{\rm gr}\sum_{\langle ij\rangle\in G}c_i^\dagger c_j
		+ \varepsilon_S\sum_{i\in S}c_i^\dagger c_i \nonumber                                                                 \\
		  & + h_1\sum_{\langle ij\rangle_1\in S}c_i^\dagger c_j + h_2\sum_{\langle ij\rangle_2\in S}c_i^\dagger c_j \nonumber \\
		  & + \sum_{i\in G,\,j\in S} t(d_{ij})\,(c_i^\dagger c_j+\text{h.c.}),
		\label{eq:H}
	\end{align}
	where $\langle ij\rangle$ runs over the nearest neighbors of the graphene lattice $G$ and $\langle ij\rangle_{1,2}$ over the
	first and second neighbors of the \sbte{} lattice $S$. Every graphene site is coupled to every \sbte{} site within a distance
	$d_{ij}\le d_{\max}$ by
	\begin{equation}
		t(d)=t_0\,e^{-(d-d_0)/\lambda}.
		\label{eq:td}
	\end{equation}
	The model contains no spin--orbit coupling and no angular dependence of the hoppings. The isolated graphene layer has Dirac
	cones with $\hbar v_F=\tfrac{\sqrt3}{2}|h_{\rm gr}|a_G$, and the isolated \sbte{} layer has the dispersion
	\begin{equation}
		E^{S}(\vec{k})=\varepsilon_S+6(h_1+h_2)+\frac{\hbar^2k^2}{2m^*}+O(k^6),
		\label{eq:ES}
	\end{equation}
	with $\hbar^2/2m^*=-h_1a_S^2$ for the choice $h_2=-h_1/9$, which cancels the $k^4$ term. In a strained cell the intralayer
	hoppings scale with the bond length $d$ as $h\to h\,(d^{(0)}/d)^{\kappa}$ with $\kappa=2$ (\refcite{Harrison1989}), an effect below
	$0.5\,\%$. The \sbte{} on-site energy is fixed by the band alignment $\Delta$,
	\begin{equation}
		\varepsilon_C\equiv0,\qquad \varepsilon_S=\Delta-6(h_1+h_2),
		\label{eq:Delta}
	\end{equation}
	such that the Dirac point of isolated graphene defines the zero of energy, $E_D=0$, and the band minimum of the isolated \sbte{}
	layer lies $\Delta$ above it. In all band-structure plots the color encodes the \sbte{} weight $w=\sum_{i\in S}|\psi_i|^2$ of the
	eigenstates.

	\tableref{tab:params} lists the parameters. The intralayer hoppings follow from the Fermi velocity and the effective mass of the
	monolayers, $\lambda$ is the decay length of the interlayer hopping between carbon $p_z$ orbitals of \refcite{MoonKoshino2012},
	$t_0$ is calibrated to the DFT anticrossing gap between the Dirac cone and the \sbte{} band in the $26.33^\circ$ cell ($m=9$),
	and $\Delta$ to the DFT band alignment of the $24.50^\circ$ cell (\secref{app:siesta}).

	\begin{table}[tb]
		\caption{Parameters of the minimal model, Eqs.~(\ref{eq:H})--(\ref{eq:Delta}).}
		\label{tab:params}
		\begin{ruledtabular}
			\begin{tabular}{l@{\hspace{4pt}}l@{\hspace{4pt}}l}
				parameter    & value                    & fixed by                       \\
				\hline
				$a_G$, $a_S$ & 2.466576, 4.294612\,\Ang & PBE-D3                         \\
				$h_{\rm gr}$ & $-2.50454$\,eV           & $\hbar v_F=5.35\eV\Ang$        \\
				$h_1$        & $-0.645542$\,eV          & $m^*=0.32\,m_e$                \\
				$h_2$        & $+0.071727$\,eV          & no $k^4$ term, $h_2=-h_1/9$    \\
				$d_0$        & 3.58\,\Ang               & DFT interlayer distance        \\
				$\lambda$    & 0.453\,\Ang              & \refcite{MoonKoshino2012}      \\
				$d_{\max}$   & 6.5\,\Ang                & converged to 0.5\,meV          \\
				$t_0$        & 0.2262\,eV               & DFT gap, $26.33^\circ$ cell    \\
				$\Delta$     & $+0.0481$\,eV            & DFT offset, $24.50^\circ$ cell \\
				$\kappa$     & 2                        & \refcite{Harrison1989}         \\
			\end{tabular}
		\end{ruledtabular}
	\end{table}

	For the monolayers we use three independent sets of PBE band structures with spin--orbit coupling (SOC). (i)~The entries of
	the Computational 2D Materials Database (C2DB) \cite{Haastrup2018Sep,Gjerding2021Jul} for graphene and the \sbte{} QL, computed with
	GPAW \cite{Enkovaara2010}. (ii)~Plane-wave calculations with Quantum ESPRESSO (QE) \cite{Giannozzi2009,Giannozzi2017}, using
	fully relativistic optimized norm-conserving pseudopotentials from the PseudoDojo table \cite{Hamann2013,vanSetten2018},
	wave-function and density cutoffs of 90 and 360\,Ry, a 2D Coulomb cutoff \cite{Sohier2017}, Marzari--Vanderbilt
	smearing \cite{Marzari1999} of 5\,mRy, and $24\times24$ (graphene) and $12\times12$ (\sbte{}) $k$ meshes. The lattice constants
	are fixed to the values of \tableref{tab:params}, and the internal coordinates of the QL are relaxed with PBE-D3. (iii)~Calculations
	with SIESTA \cite{Soler2002,Garcia2020}, the code that we use for the moir\'e cells, with SOC in the on-site approximation
	\cite{FernandezSeivane2006,Cuadrado2012}, a double-$\zeta$ polarized basis, a real space mesh cutoff of 300\,Ry, an electronic
	temperature of 5\,mRy, and the same pseudopotentials in PSML format \cite{Garcia2018}.

	One setting of the SIESTA calculations requires care. The band offset between the two layers is fixed by the interface dipole
	in the van der Waals gap $d_0=3.58\,\Ang$, which a localized basis only captures if the orbitals extend across the gap. We
	therefore use an energy shift of $0.002\,$Ry in all SIESTA calculations, which extends the carbon $2p$ orbitals to $3.58\,\Ang$.
	Benchmarking the $21.79^\circ$ heterostructure against a plane-wave calculation with QE, we find a remaining offset of $28\pm6\meV$ for
	the lowest \sbte{} conduction state relative to the Dirac point, i.e., SIESTA places the \sbte{} bands slightly too high.
	Quantities that are internal to
	one layer, such as the Fermi velocity, are insensitive to the range of the basis.

	\begin{figure*}[tb]
		\includegraphics[width=\textwidth]{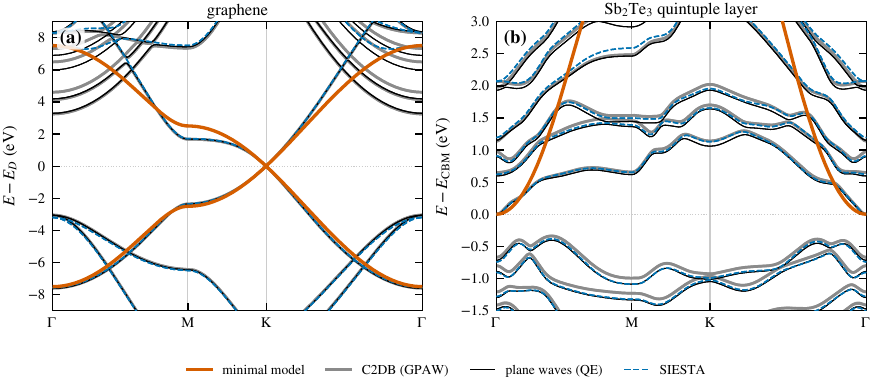}
		\caption{The two isolated layers of the minimal model compared with DFT (PBE+SOC) from C2DB \cite{Haastrup2018Sep,Gjerding2021Jul},
			our QE (plane-wave) calculations and SIESTA. (a)~Graphene, energies relative to the Dirac point. (b)~One QL of \sbte{}, energies
			relative to the conduction-band minimum (CBM). The single band of the model, with $m^*=0.32\,m_e$, represents the conduction-band
			minimum at $\Gamma$ only.}
		\label{fig:mono}
	\end{figure*}

	\figref{fig:mono} compares the two isolated layers of the model with the three DFT data sets, which agree among each other to
	better than $1\,\%$ in the Fermi velocity and to 10--20\,meV in the \sbte{} conduction band within the window relevant for the
	moir\'e problem ($|\vec{k}|\lesssim0.4\,\Ang^{-1}$, $E\lesssim0.6\eV$ above the CBM). For graphene, the model value
	$\hbar v_F=5.35\eV\Ang$ lies between the DFT slopes along K--$\Gamma$ ($5.7\eV\Ang$) and K--M ($5.2\eV\Ang$); away from the cone
	the nearest-neighbor model only misses the particle--hole asymmetry of the $\pi$ bands. For \sbte{}, the DFT conduction band is
	lighter than $0.32\,m_e$ close to its minimum ($0.11$--$0.12\,m_e$ for $k<0.05\,\Ang^{-1}$) and heavier beyond, with a shoulder
	at $k\simeq0.08$--$0.12\,\Ang^{-1}$ that originates from the inverted band pair of the QL \cite{Zhang2009}. The model parabola,
	whose mass represents an average over a larger window (a parabolic fit to the SIESTA band for $k\le0.2\,\Ang^{-1}$ yields
	$0.34\,m_e$), therefore runs up to $80\meV$ below the DFT band at small $k$, crosses it at $k\simeq0.15\,\Ang^{-1}$, and lies above
	it further out. Since the crossings of the Dirac cone with the \sbte{} band in the moir\'e cells fall into this range, this is the
	main systematic error of the minimal model; we reduce it with a refined layer in \secref{app:refined}. The valence bands and
	the second conduction band of the QL are absent by construction, such that the model describes the $\Gamma$ valley of the QL
	within about $0.3\eV$ of its minimum.

	\subsection{Commensurate cells: DFT versus the minimal model}
	\label{app:siesta}

	We compute the $21.79^\circ$, $23.41^\circ$ and $24.50^\circ$ cells with SIESTA using the settings of \secref{app:minimal},
	a slab dipole correction, $18\,\Ang$ of vacuum and a $2\times2$ $k$ mesh. The geometries are those of the model, i.e., rigid
	layers at the distance $d_0$ without relaxation of the heterostructure. We obtain band energies and \sbte{} weights (Mulliken
	projection onto the \sbte{} orbitals) by diagonalizing the converged Hamiltonian with sisl \cite{sisl} along the path
	$\Gamma_c$--$M_c$--$K_c$--$\Gamma_c$ of the mBZ. All energies are measured from the Dirac point $E_D$: in
	SIESTA this is the mean of the four states closest to the Fermi level at $K_c$, in the model it is $\varepsilon_C=0$, from which
	hybridization shifts the Dirac pair by only $-2$ to $-4\meV$ in the three cells. For the $21.79^\circ$ cell we additionally show
	the QE calculation of \secref{app:minimal} at the 21 $k$ points that it shares with the path.

	The band alignment is the only quantity of the model that does not transfer between cells without adjustment. SIESTA yields an
	offset of the \sbte{} conduction-band minimum from the Dirac point, CB($\Gamma_c$)$-E_D$, of 25, 51 and $68\meV$ for the three
	cells. It depends linearly on the \sbte{} strain of the cell ($+0.25$, $+0.07$ and $-0.03\,\%$), with a slope of about
	$-15\eV$ per unit strain and a zero-strain value of $63\meV$. We therefore fix the alignment of the model to the nearly unstrained
	$24.50^\circ$ cell, $\Delta=48.1\meV$. With this value the model offset is $69\meV$ in all three cells, $6\meV$ above the
	strain-free DFT value; the difference of $21\meV$ to $\Delta$ is the level repulsion from the graphene states. For a direct
	comparison of the band structures of a given cell we instead use the value $\Delta_{\rm DFT}$ that reproduces the SIESTA offset
	of that strained cell, $\Delta_{\rm DFT}=4.4$, 31.1 and $48.1\meV$, and leave all other parameters unchanged.

	\begin{figure*}[tb]
		\includegraphics[width=\textwidth]{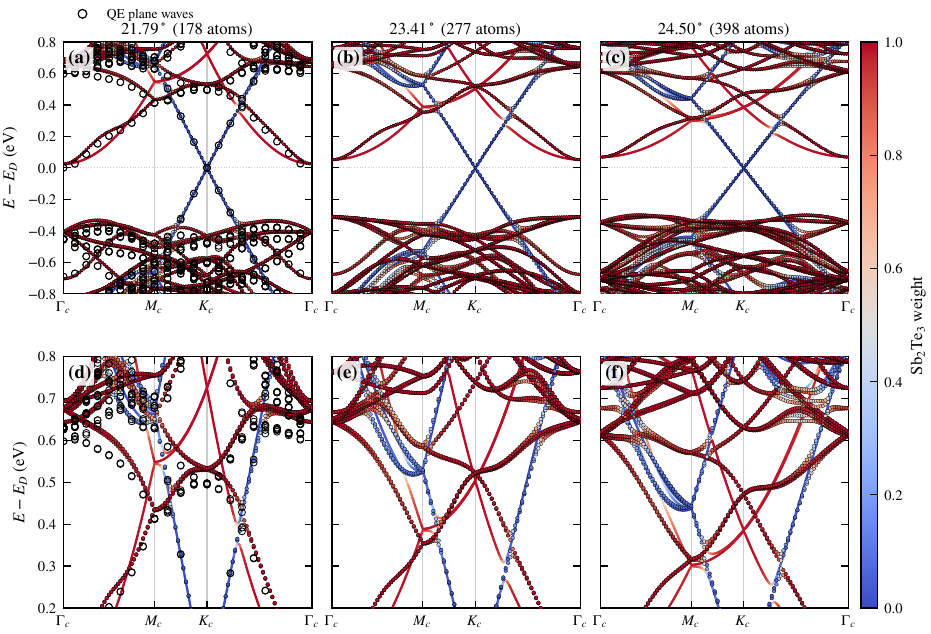}
		\caption{Minimal model (lines) compared with SIESTA (dots) for the $21.79^\circ$ (a,d), $23.41^\circ$ (b,e) and $24.50^\circ$
			(c,f) cells along $\Gamma_c$--$M_c$--$K_c$--$\Gamma_c$ of the mBZ. Energies are relative to the Dirac point and
			the color encodes the \sbte{} weight. The open circles in (a) and (d) show the QE (plane-wave) calculation. The model uses
			$\Delta_{\rm DFT}=4.4$, 31.1 and $48.1\meV$. Top row: $\pm0.8\eV$; bottom row: conduction window with the anticrossings between
			the Dirac cone and the \sbte{} band. The SIESTA bands are Kramers doublets.}
		\label{fig:moire_min}
	\end{figure*}

	\begin{table*}[tb]
		\caption{Characteristic features of the three cells from SIESTA, the minimal model (min) and the refined model of
			\secref{app:refined} (ref), both evaluated with $\Delta_{\rm DFT}$. Energies are given in eV relative to the Dirac point.
			$\hbar v_F$ is the mean over the electron and hole branch and over the two directions along the path. The anticrossing on
			$K_c$--$\Gamma_c$ is characterized by its midpoint energy $E_{\rm mid}$, its distance $k$ from $\Gamma_c$ and its gap (for SIESTA:
			minimal splitting between the centroids of the two Kramers doublets). The last row gives the RMS and maximum deviation of the
			lowest \sbte{}-dominated state from SIESTA below $E_D+0.6\eV$.}
		\label{tab:cells}
		\begin{ruledtabular}
			\begin{tabular}{lccccccccc}
				                                   & \multicolumn{3}{c}{$21.79^\circ$ (178 atoms)} & \multicolumn{3}{c}{$23.41^\circ$ (277 atoms)} & \multicolumn{3}{c}{$24.50^\circ$ (398 atoms)}                                                                   \\
				                                   & SIESTA                                        & min                                           & ref                                           & SIESTA   & min      & ref      & SIESTA   & min      & ref      \\
				\hline
				$\Delta_{\rm DFT}$ (meV)           &                                               & 4.4                                           & 4.4                                           &          & 31.1     & 31.1     &          & 48.1     & 48.1     \\
				CB($\Gamma_c$)$-E_D$               & $+0.025$                                      & $+0.026$                                      & $+0.026$                                      & $+0.051$ & $+0.052$ & $+0.052$ & $+0.068$ & $+0.069$ & $+0.069$ \\
				$\hbar v_F$ (eV\,\Ang)             & 5.32                                          & 5.35                                          & 5.35                                          & 5.27     & 5.33     & 5.34     & 5.23     & 5.30     & 5.32     \\
				\sbte{} state at $K_c$             & $+0.530$                                      & $+0.724$                                      & $+0.491$                                      & $+0.519$ & $+0.502$ & $+0.460$ & $+0.469$ & $+0.383$ & $+0.422$ \\
				anticrossing, $E_{\rm mid}$        & $+0.425$                                      & $+0.376$                                      & $+0.392$                                      & $+0.354$ & $+0.289$ & $+0.328$ & $+0.304$ & $+0.233$ & $+0.282$ \\
				anticrossing, $k$ (\Ang$^{-1}$)    & 0.162                                         & 0.173                                         & 0.168                                         & 0.126    & 0.139    & 0.134    & 0.105    & 0.119    & 0.108    \\
				anticrossing, gap (meV)            & 41                                            & 43                                            & 35                                            & 42       & 45       & 42       & 36       & 44       & 41       \\
				lowest \sbte{} band, RMS/max (meV) &                                               & 83/194                                        & 39/72                                         &          & 59/119   & 37/61    &          & 65/119   & 29/59    \\
			\end{tabular}
		\end{ruledtabular}
	\end{table*}

	\figref{fig:moire_min} shows the model bands together with the SIESTA states, and \tableref{tab:cells} lists their
	characteristic features. In all three cells the SIESTA states lie on the Dirac cone of the model at $K_c$, on the \sbte{}
	parabola emerging from $\Gamma_c$ and its folded copies, and on the replicas of the cone of the other valley. There is no charge
	transfer between the layers, as the Fermi level lies in the gap of the \sbte{} layer. The Fermi velocities of SIESTA and the model
	agree to within 0.6--$1.3\,\%$, and the Dirac point is split by only 0.7--$2.5\meV$ in SIESTA, due to SOC and a
	sublattice-asymmetric coupling that are both absent in the model.

	The electron branch of the cone anticrosses the \sbte{} band on $K_c$--$\Gamma_c$ with a gap of 36--$42\meV$ in SIESTA and
	43--$45\meV$ in the model, i.e., the interlayer coupling in DFT is slightly weaker than the calibrated $t_0$ suggests. The
	\sbte{}-derived features inherit the systematic error of the monolayer discussed in \secref{app:minimal}: the anticrossing of
	the model lies 0.05--$0.07\eV$ below the one of SIESTA, and the lowest \sbte{} band deviates from SIESTA by 59--$83\meV$ (RMS)
	along the path. By construction, the model contains neither the \sbte{} valence bands, whose maximum lies 0.30--$0.33\eV$ below
	the Dirac point, nor the dense manifold of QL bands above $\approx0.6\eV$, nor the Kramers doublets. Finally, the QE
	states in \figref{fig:moire_min}(a,d) coincide with the SIESTA cone but lie slightly below the SIESTA \sbte{} bands, which is
	the residual basis effect discussed in \secref{app:minimal}.

	\subsection{Displacement field}
	\label{app:gate}

	A dual gate with opposite charges on the two gates applies a displacement field $D$ across the heterostructure without doping
	it. We model it in SIESTA by a uniform external field $E_\perp=D/\varepsilon_0$ along the stacking direction, combined with the
	slab dipole correction. Positive $E_\perp$ points from graphene to the QL and raises the electron energy on the QL relative to
	graphene. We compute the $21.79^\circ$ cell for eleven fields between $-0.08$ and $+0.08\,$V/\Ang. Since the field can push the
	\sbte{} conduction-band minimum below the Dirac point, we define CB($\Gamma_c$) as the lowest \sbte{}-dominated state at
	$\Gamma_c$ above the Fermi level, which lies inside the \sbte{} gap in all calculations.

	\begin{figure*}[tb]
		\includegraphics[width=\textwidth]{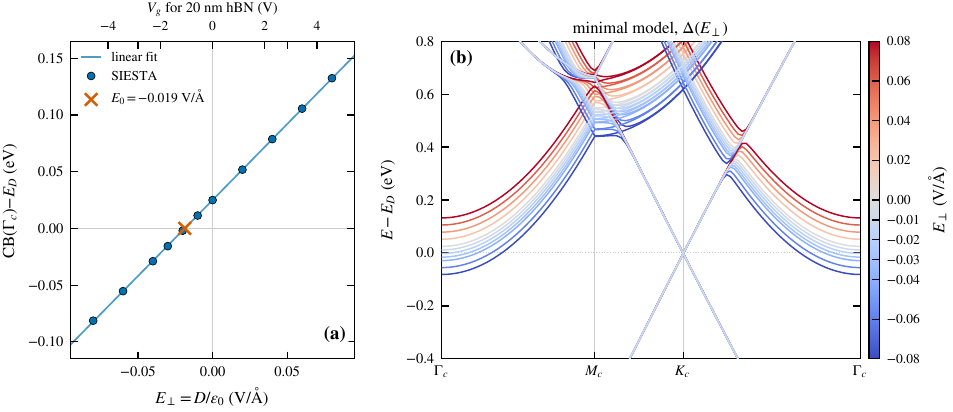}
		\caption{Response of the $21.79^\circ$ cell to a perpendicular field $E_\perp=D/\varepsilon_0$. (a)~Offset of the \sbte{}
			conduction-band minimum from the Dirac point in SIESTA (circles) with a linear fit (line); the cross marks the field $E_0$ at
			which the offset vanishes. The upper axis converts $E_\perp$ into the voltage per gate for a dual gate with 20\,nm of hBN on each
			side ($V_g=E_\perp d/\varepsilon$ with $\varepsilon=3.5$). (b)~Bands of the minimal model for the same fields (color), with the
			alignment $\Delta(E_\perp)$ fitted to the SIESTA offset at each field and all other parameters unchanged. Energies are relative to
			the Dirac point.}
		\label{fig:gate}
	\end{figure*}

	\begin{table}[tb]
		\caption{Field response of the $21.79^\circ$ cell from SIESTA [linear fits over eleven fields, see \figref{fig:gate}(a)].
			$E_0$ is the field at which the offset CB($\Gamma_c$)$-E_D$ vanishes, $V_g$ the corresponding voltage per gate for 20 (30)\,nm of
			hBN on each side, and $n_1=\varepsilon_0|E_0|/e$ the carrier density that a single gate producing the same field would induce.
			The last two rows characterize the screening via the planar-averaged Hartree potential: the field in the van der Waals gap
			in units of $E_\perp$ and the change of the potential energy at the center of the QL relative to graphene (unscreened:
			$7.3\,e\Ang$).}
		\label{tab:gate}
		\begin{ruledtabular}
			\begin{tabular}{lc}
				CB($\Gamma_c$)$-E_D$ at $E_\perp=0$                   & $25\meV$                      \\
				$\mathrm d[\text{CB}(\Gamma_c)-E_D]/\mathrm dE_\perp$ & $1.34\,e\Ang$                 \\
				$\lambda_\Delta=\mathrm d\Delta/\mathrm dE_\perp$     & $1.35\,e\Ang$                 \\
				$E_0$                                                 & $-0.019\,$V/\Ang              \\
				$\Delta(E_0)$                                         & $-21\meV$                     \\
				$V_g$ for 20 (30)\,nm of hBN                          & 1.1 (1.6)\,V                  \\
				$n_1$                                                 & $1.0\times10^{12}\,$cm$^{-2}$ \\
				field in the van der Waals gap                        & $0.59\,E_\perp$               \\
				potential at the QL center                            & $1.37\,e\Ang\cdot E_\perp$    \\
			\end{tabular}
		\end{ruledtabular}
	\end{table}

	The offset responds linearly to the field over the whole range [\figref{fig:gate}(a) and \tableref{tab:gate}],
	CB($\Gamma_c$)$-E_D=25.0\meV+1.34\,e\Ang\cdot E_\perp$, with residuals below $0.4\meV$, and vanishes at $E_0=-0.019\,$V/\Ang.
	The field shifts the entire \sbte{} manifold rigidly with respect to the Dirac cone: the \sbte{} state at $K_c$ and the
	valence-band maximum move with slopes of 1.34 and $1.32\,e\Ang$, whereas the cone itself is essentially unaffected (the Fermi
	velocity changes by $1.7\,\%$ over the whole field range). In the minimal model, the field therefore enters solely via the
	alignment,
	\begin{equation}
		\Delta(E_\perp)=\Delta_0+\lambda_\Delta E_\perp ,
		\label{eq:gate}
	\end{equation}
	where we obtain $\lambda_\Delta=1.35\,e\Ang$ by fitting $\Delta$ to the SIESTA offset at each field. The resulting model bands
	are shown in \figref{fig:gate}(b). The offset of the model closes at $\Delta=-21\meV$. Starting from the calibrated alignment
	$\Delta_0=48.1\meV$ of \tableref{tab:params} instead of the $\Delta_0=4.4\meV$ of the $21.79^\circ$ cell, this requires
	$E_0=-0.051\,$V/\Ang; the difference reflects the strain dependence of the alignment discussed in \secref{app:siesta}.

	The slope of $1.34\,e\Ang$ is 5.4 times smaller than the unscreened value $e z_{\rm QL}$, with $z_{\rm QL}=7.3\,\Ang$ the height
	of the center of the QL above graphene. The planar-averaged Hartree potential shows where the field is screened: the vacuum
	carries the full $E_\perp$, the van der Waals gap $0.59\,E_\perp$, and the interior of the QL almost none
	(\tableref{tab:gate}). We note that in the self-consistent calculations the Fermi level stays $0.12\eV$ below the \sbte{}
	conduction-band minimum at all fields, which is about $2k_BT$ at the electronic temperature used.
	In a dual-gated device, the carrier density and
	the displacement field are independent, such that band edge and Fermi level can be tuned to the Dirac point simultaneously.

	The required fields are experimentally accessible. With hBN as gate dielectric ($\varepsilon\simeq3.5$, \refcite{Laturia2018}),
	$|E_0|=0.19\,$V/nm corresponds to a field of $0.053\,$V/nm inside the hBN, well below its breakdown field of about
	$1\,$V/nm (\refcite{Hattori2015}), and to a voltage of $1.1\,$V per gate for 20\,nm of hBN on each side. A single gate producing
	the same displacement field would induce a carrier density of $1.0\times10^{12}\,$cm$^{-2}$. Since $E_0<0$, the field has to
	point from the QL to graphene, which lowers the electron energy on the QL; the gate on the \sbte{} side is thus the positively
	biased one. Two caveats apply. First, the residual basis offset of $28\pm6\meV$ (\secref{app:minimal}) is as large as the
	zero-field offset of the $21.79^\circ$ cell. Correcting for it leaves an offset of $-3\pm6\meV$ and shifts $E_0$ by
	$+0.02\,$V/\Ang{} to $+0.002\pm0.005\,$V/\Ang. For this cell, the \sbte{} band edge thus coincides with the Dirac point within
	the accuracy of the basis already at zero field, and the sign of $E_0$ is not determined. For the calibrated alignment, the same
	correction reduces $|E_0|$ to about $0.03\,$V/\Ang{} without changing its sign, such that the field direction stated above relies
	on the calibrated alignment rather than on the $21.79^\circ$ cell. The fields and gate voltages quoted here are therefore upper
	bounds. Second, the response is specific to the cell at hand: for the 11-atom $\sqrt3\times\sqrt3$ approximant
	of the $30^\circ$ structure we find a much smaller slope of $0.49\,e\Ang$, such that the
	slope should be recomputed rather than rescaled when changing the structure.

	\subsection{Refined \sbte{} layer and the approach to $30^\circ$}
	\label{app:refined}

\begin{figure*}[tb]
		\includegraphics[width=\textwidth]{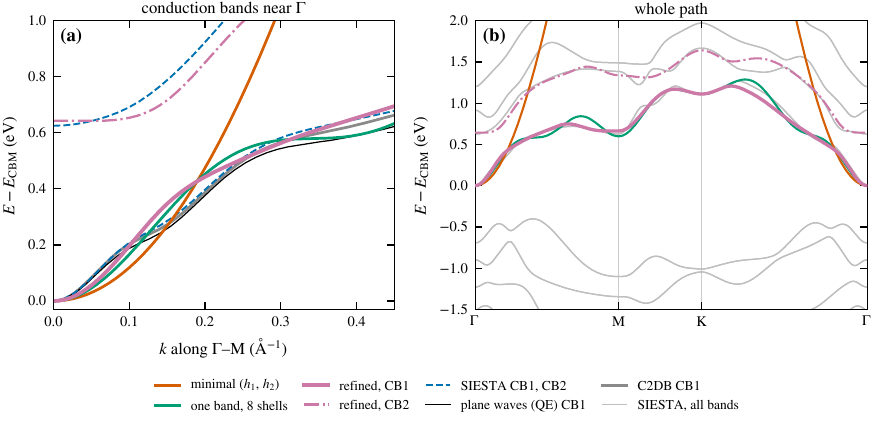}
		\caption{The refined two-band \sbte{} layer compared with DFT. (a)~Conduction bands along $\Gamma$--M close to $\Gamma$: CB1 and
			CB2 from SIESTA, CB1 from QE and C2DB, the minimal parabola, a one-band layer with eight neighbor shells, and the refined layer.
			(b)~The whole path, with all SIESTA bands in gray.}
		\label{fig:lr2mono}
	\end{figure*}

	The shoulder of the conduction band of the QL cannot be captured by a single band, even with long-range hoppings: a one-band
	fit with eight neighbor shells reduces the RMS error of the lowest band in the moir\'e window from 182 to $40\meV$, but retains
	an error of $\pm50\meV$ around the shoulder [\figref{fig:lr2mono}(a)]. The shoulder is a two-band feature, in which the lowest
	conduction band CB1 anticrosses with a second band CB2 through a coupling that is linear in $k$. We therefore use two orbitals
	per site of the triangular lattice, each with hoppings $h^\alpha_n$ to the first eight neighbor shells, coupled by a chiral
	nearest-neighbor hopping,
	\begin{align}
		H^S_{\alpha\alpha}(\vec{k}) & =e_\alpha+\sum_{n=1}^{8}h^\alpha_n\sum_{\vec{R}\in\text{shell }n}\cos\vec{k}\cdot\vec{R},\nonumber \\
		H^S_{12}(\vec{k})           & =\lambda_{12}\sum_{\vec{R}\in\text{shell }1}e^{i\varphi_{\vec{R}}}e^{i\vec{k}\cdot\vec{R}}
		\simeq 3ia_S\lambda_{12}\,(k_x+ik_y),
		\label{eq:twoband}
	\end{align}
	where $\varphi_{\vec{R}}$ is the polar angle of the bond vector $\vec{R}$. This is one spin block of a
	Bernevig--Hughes--Zhang-type $\vec{k}\cdot\vec{p}$ Hamiltonian \cite{Bernevig2006,Zhang2009} on the lattice. In the
	heterostructure only orbital~1, which forms CB1 at $\Gamma$, couples to graphene via $t(d)$ of \equref{eq:td}, and the
	on-site energies are shifted such that $E_{\rm CB1}(\Gamma)=\varepsilon_C+\Delta$. Graphene, $t(d)$ and $\Delta$ are
	unchanged, such that the refined model differs from the minimal one only in the \sbte{} dispersion.

	\begin{table}[tb]
		\caption{Parameters of the refined two-band \sbte{} layer, \equref{eq:twoband}: on-site energies $e_\alpha$ (eV), intra-orbital
			hoppings $h^\alpha_n$ for the shells $r_n/a_S=1,\sqrt3,2,\sqrt7,3,\sqrt{12},\sqrt{13},4$ and nearest-neighbor coupling
			$\lambda_{12}$ (meV).}
		\label{tab:lr2}
		\begin{ruledtabular}
			\begin{tabular}{llll}
				orbital & $e_\alpha$ & $h_1\ldots h_8$ (meV)                & coupling            \\
				\hline
				1 (CB1) & 0          & $-105.3$, $-18.1$, $-20.5$, $-12.0$, & $\lambda_{12}=87.2$ \\
				        &            & $-0.0$, $-1.1$, $-10.9$, $-9.2$      &                     \\
				2 (CB2) & $-0.221$   & $-54.9$, $+16.5$, $-52.2$, $+17.5$,  &                     \\
				        &            & $-13.4$, $-4.5$, $+5.1$, $+6.4$      &                     \\
			\end{tabular}
		\end{ruledtabular}
	\end{table}

	We fit the parameters (\tableref{tab:lr2}) to the SIESTA bands CB1 and CB2 of the monolayer along $\Gamma$--M--K--$\Gamma$ by
	weighted least squares, with the largest weight on CB1 inside the moir\'e window. \figref{fig:lr2mono} compares the result with
	the DFT bands. The RMS error of CB1 in the window is $33\meV$, the band-edge mass is $0.18\,m_e$ (DFT: $0.11\,m_e$), and CB2 lies
	$0.64\eV$ above the minimum at $\Gamma$. The shoulder is followed more closely than by the minimal model, but not exactly: the
	refined band lies about $30\meV$ below the DFT band for $k=0.05$--$0.08\,\Ang^{-1}$ and 50--$70\meV$ above it for
	$k=0.15$--$0.20\,\Ang^{-1}$.

	In the three DFT cells (columns ``ref'' of \tableref{tab:cells}) the refined model halves the deviation of the lowest \sbte{}
	band from SIESTA to 29--$39\meV$ (RMS). The anticrossing on $K_c$--$\Gamma_c$ moves to within 22--$33\meV$ of the SIESTA energy
	and to within $0.008\,\Ang^{-1}$ of its position, and its gap of 35--$42\meV$ agrees with DFT to within $6\meV$.

\begin{figure*}[tb]
		\includegraphics[width=\textwidth]{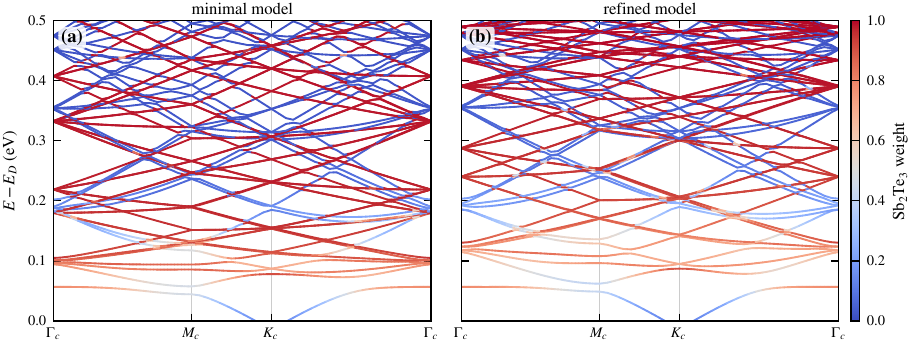}
		\caption{Bands of the $28.90^\circ$ cell ($m=30$, 9902 atoms) for (a)~the minimal and (b)~the refined model with
			$\Delta=48.1\meV$. The color encodes the \sbte{} weight.}
		\label{fig:large}
	\end{figure*}

	Finally, we evaluate both models for the cells with $m=7$--30, i.e., $\theta=25.28^\circ$--$28.90^\circ$ with up to 9902 atoms,
	using the calibrated $\Delta=48.1\meV$; there is no DFT reference for these cells. The moir\'e wave vector
	$|K_c|=4\pi/3a_c$ shrinks as $1/m$, from $0.243\,\Ang^{-1}$ at $21.79^\circ$ to $0.033\,\Ang^{-1}$ at $28.90^\circ$, and the
	\sbte{} band minimum is folded towards the Dirac point. \figref{fig:large} shows the bands of the largest cell. We observe
	four trends. First, the crossing of the cone with the \sbte{} band does not converge to $\Gamma_c$ but to a ring around the
	Dirac point: its distance from $K_c$ decreases from $0.08\,\Ang^{-1}$ at $21.79^\circ$ to $0.015\,\Ang^{-1}$ at $28.90^\circ$
	and approaches $E_{\rm CB}/\hbar v_F=0.013\,\Ang^{-1}$, as expected for the $30^\circ$ limit, in which the band minimum sits on
	top of the Dirac point. Second, level repulsion moves the band minimum and the Dirac point towards each other: the offset drops
	from $69\meV$ to $57\meV$ at $28.90^\circ$, and the Dirac pair, which remains exactly degenerate, shifts from $-2$ to $-15\meV$.
	Third, the Fermi velocity is reduced monotonically, by $13\,\%$ (minimal) and $11\,\%$ (refined) at $28.90^\circ$. Fourth, the
	anticrossing gap stays at 40--$44\meV$ (minimal) and 35--$43\meV$ (refined) as long as the crossing is well separated from the
	band minimum, and the gap between the two lowest conduction bands on $K_c$--$\Gamma_c$ decreases to $23$ and $29\meV$ at
	$28.90^\circ$.

	The two models agree in all low-energy features that are controlled by the coupling to graphene, and their \sbte{}-derived
	features converge as $|K_c|$ drops below the shoulder region in which the two layers differ. What remains model dependent is the
	density of folded \sbte{} bands above $\approx0.15\eV$ (\figref{fig:large}): the flat shoulder of the refined layer fills this
	window with a dense set of bands, whereas the minimal parabola leaves it sparse. Three caveats apply to these predictions. The
	alignment is fixed to the nearly unstrained $24.50^\circ$ cell; with the strain dependence found in \secref{app:siesta}, the
	large cells (\sbte{} strain $\simeq-0.25\,\%$) would have an offset of $\simeq0.10\eV$, which increases the radius of the crossing
	ring to $\approx0.019\,\Ang^{-1}$, while the residual basis offset of \secref{app:minimal} acts in the opposite direction.
	Since DFT finds a slightly weaker interlayer coupling than $t_0$ (\tableref{tab:cells}), the gaps and hybridization shifts are
	upper estimates. And the incommensurate $30^\circ$ structure itself, in which the interlayer coupling becomes quasicrystalline
	\cite{Koshino2015,Ahn2018,Yao2018,MoonKoshinoSon2019}, is beyond the reach of commensurate cells.

	\section{DFT-fitted tight-binding model of \sbte{} on Bernal bilayer graphene}
	\label{app:bilayer}
	We now repeat the construction of \SI~\ref{app:tb} with Bernal (AB) bilayer graphene in place of the monolayer. The
	\sbte{} layer, the interlayer coupling $t(d)$ of \equref{eq:td} and the commensurate cells are those of \secref{app:minimal},
	and all SIESTA calculations use the same settings. The QL faces the top graphene layer, and the second layer is added below it.

	\subsection{Tight-binding Hamiltonian}
	\label{app:blmodel}

	Layer~2 (top) faces the QL and takes the place of the monolayer of \secref{app:minimal}. Layer~1 (bottom) lies at $z=-d_{BL}$
	and is shifted by one bond vector, such that B$_1$ sits below A$_2$ (the dimer sites) and A$_1$ below the center of a hexagon of
	layer~2. We use the PBE-D3 layer spacing of the isolated bilayer obtained with QE, $d_{BL}=3.53\,\Ang$, rather than the experimental value of
	$3.35\,\Ang$, such that model and DFT are compared at the same geometry. The bottom layer is $7.1\,\Ang$ away from the Te plane,
	i.e., beyond $d_{\max}$, and therefore does not couple to \sbte{} directly.

	The bilayer replaces the graphene part of \equref{eq:H} by
	\begin{align}
		H_{\rm BL} & =\sum_{l=1,2}\Big[\varepsilon_l\sum_{i\in l}c_i^\dagger c_i+h_{\rm gr}\sum_{\langle ij\rangle\in l}c_i^\dagger c_j\Big]
		+\Delta'\!\!\sum_{i\in\{{\rm A}_2,{\rm B}_1\}}\!\!c_i^\dagger c_i\nonumber                                                                                                                 \\
		           & +\sum_{\langle ij\rangle_\perp}\gamma_1\,c_i^\dagger c_j-\sum_{\langle ij\rangle_3}\gamma_3\,c_i^\dagger c_j+\sum_{\langle ij\rangle_4}\gamma_4\,c_i^\dagger c_j+\text{h.c.},
		\label{eq:HBL}
	\end{align}
	with $\varepsilon_{1,2}=\varepsilon_C\mp u/2$. Here $\langle ij\rangle_\perp$ runs over the vertical dimer pairs A$_2$--B$_1$,
	$\langle ij\rangle_3$ over the A$_1$--B$_2$ pairs and $\langle ij\rangle_4$ over the A$_1$--A$_2$ and B$_1$--B$_2$ pairs at
	in-plane distance $a_G/\sqrt3$. Only the top layer couples to the QL via $t(d)$. For the isolated bilayer, in the basis
	(A$_1$, B$_1$, A$_2$, B$_2$) and with $f(\vec{k})=\sum_{j=1}^3e^{i\vec{k}\cdot\vec{\delta}_j}$, where $\vec{\delta}_j$ are the
	nearest-neighbor vectors, this gives
	\begin{equation}
		H_{\rm BL}(\vec{k})=\varepsilon_C+\begin{pmatrix} -\tfrac u2   & h_{\rm gr}f & \gamma_4 f        & -\gamma_3 f^* \\[1pt] h_{\rm gr}f^* & \Delta'-\tfrac u2 & \gamma_1 & \gamma_4 f\\[1pt]
		                \gamma_4 f^* & \gamma_1    & \Delta'+\tfrac u2 & h_{\rm gr}f   \\[1pt] -\gamma_3 f & \gamma_4 f^* & h_{\rm gr}f^* & \tfrac u2\end{pmatrix},
		\label{eq:HBLk}
	\end{equation}
	which is the Slonczewski--Weiss--McClure (SWM) parametrization of Bernal bilayer graphene in the form of
	\refcite{McCannKoshino2013} with $h_{\rm gr}=-\gamma_0$. Here $\gamma_1$ is the vertical dimer hopping, $\gamma_3$ the skew
	hopping between the non-dimer sites (trigonal warping), $\gamma_4$ the skew hopping between dimer and non-dimer sites
	(electron--hole asymmetry), $\Delta'$ the on-site energy of the dimer sites and $u$ the layer asymmetry, where $u>0$ raises the
	top layer. At $K$ the non-dimer states lie at $\varepsilon_C\mp u/2$ and the dimer states at
	$\varepsilon_C+\Delta'\pm\sqrt{\gamma_1^2+u^2/4}$; eliminating the latter yields the familiar massive chiral quasiparticles
	\cite{McCannFalko2006} with $m=\gamma_1/2v_F^2=0.033\,m_e$ for $k\to0$.

\begin{figure*}[tb]
		\includegraphics[width=\textwidth]{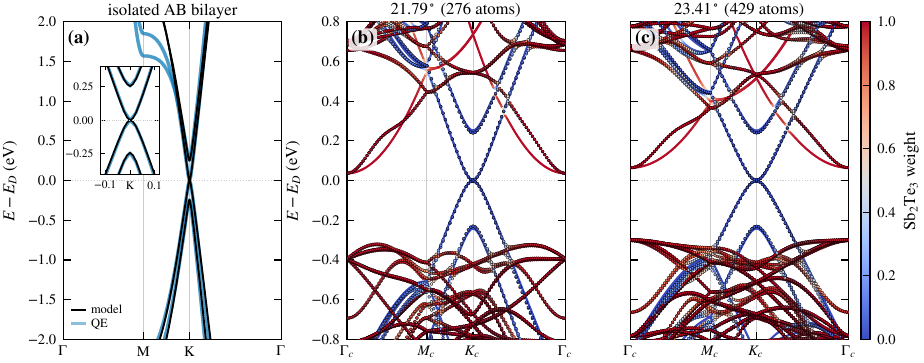}
		\caption{(a)~The isolated AB bilayer, \equref{eq:HBLk} with the parameters of \tableref{tab:blparams} and $u=0$, compared
			with the QE bands (PBE+SOC) it is fitted to; inset: the two touching bands and the two dimer bands around K. (b,c)~The bilayer
			model (lines) compared with SIESTA (dots) for the $21.79^\circ$ and the $23.41^\circ$ cell. The color encodes the \sbte{} weight,
			and energies are relative to the center $E_D$ of the gap of the touching bands at $K_c$.}
		\label{fig:blmoire}
	\end{figure*}

	We fix $\gamma_1$ and $\Delta'$ by the dimer states at $K$ of a QE calculation (PBE+SOC, settings of \secref{app:minimal}) of the isolated bilayer, which lie at
	$\Delta'\pm\gamma_1=-0.242$ and $+0.253\eV$, and $\gamma_3$ and $\gamma_4$ by a least-squares fit of the four $\pi$ bands within
	$|E|<0.8\eV$ (\tableref{tab:blparams}). With these values the model reproduces the QE bands with an RMS error of $5.5\meV$
	within $\pm0.3\eV$ [\figref{fig:blmoire}(a)]. Our values are smaller than the SWM parameters commonly quoted from experiment,
	e.g., $\gamma_0=3.16$, $\gamma_1=0.381$, $\gamma_3=0.38$, $\gamma_4=0.14$ and $\Delta'=0.022\eV$ (\refcite{Kuzmenko2009}), for two
	reasons. First, the Fermi velocity of PBE is about $20\,\%$ smaller than in experiment, because the many-body renormalization is
	absent from the Kohn--Sham bands; fits to DFT bands likewise give $\gamma_0\simeq2.6\eV$ (\refcite{JungMacDonald2014}). Second, the
	interlayer parameters refer to the PBE-D3 spacing rather than to the experimental one; a QE calculation at $3.35\,\Ang$ gives
	$\gamma_1=0.340\eV$. We further note that the signs of $\gamma_3$ and $\gamma_4$ depend on the phase convention of the basis
	\cite{JungMacDonald2014}. In the convention of \equref{eq:HBLk} our fit corresponds to positive real space A$_1$--B$_2$ and
	A$_1$--A$_2$ hoppings, which is the sign pattern found in
	\refscite{JungMacDonald2014,Charlier1991,Konschuh2012}. In \secref{app:blswm} we verify that the moir\'e bands are
	insensitive to the choice of the bilayer parameters. The layer asymmetry $u$ vanishes in the isolated bilayer and is determined
	from the moir\'e cells below. Energies of the heterostructure are measured from the center $E_D$ of the gap between the two
	touching bands at $K_c$.

	\begin{table}[tb]
		\caption{Parameters of the bilayer, \equsref{eq:HBL}{eq:HBLk}; all other parameters as in \tableref{tab:params}.}
		\label{tab:blparams}
		\begin{ruledtabular}
			\begin{tabular}{l@{\hspace{4pt}}l@{\hspace{4pt}}l}
				parameter          & value            & fixed by                                   \\
				\hline
				$d_{BL}$           & 3.530\,\Ang      & PBE-D3 bilayer (QE)                        \\
				$\gamma_1$         & $+0.2475$\,eV    & QE dimer states at $K$                     \\
				$\Delta'$          & $+0.0055$\,eV    & QE dimer states at $K$                     \\
				$\gamma_3$         & $-0.1226$\,eV    & fit to the QE $\pi$ bands                  \\
				$\gamma_4$         & $+0.1087$\,eV    & fit to the QE $\pi$ bands                  \\
				$u$                & $-6$ / $-5$\,meV & SIESTA, $21.79^\circ$ / $23.41^\circ$ cell \\
				$\Delta_{\rm DFT}$ & 14.2 / 41.8\,meV & SIESTA, $21.79^\circ$ / $23.41^\circ$ cell \\
			\end{tabular}
		\end{ruledtabular}
	\end{table}

	\subsection{Commensurate cells: DFT versus the bilayer model}
	\label{app:blsiesta}
	We compute the $21.79^\circ$ (276 atoms) and $23.41^\circ$ (429 atoms) cells with the bilayer in SIESTA, with the settings of
	\secref{app:siesta}. As for the monolayer, we evaluate the model at the $\Delta_{\rm DFT}$ that reproduces the SIESTA offset
	CB($\Gamma_c$)$-E_D$ of each cell, and we fit the layer asymmetry $u$ to the gap of the touching bands at $K_c$. The two
	calculations are compared in \figref{fig:blmoire}(b,c) and \tableref{tab:blcells}.

	\begin{table*}[tb]
		\caption{Characteristic features of the two bilayer cells from SIESTA and from the bilayer model with $\Delta_{\rm DFT}$ and the
			fitted $u$. Energies are given in eV relative to the gap center $E_D$ at $K_c$. The masses of the touching bands (electron/hole)
			follow from parabolic fits for $0.02<|k-K_c|<0.06\,\Ang^{-1}$ towards $M_c$. The anticrossing gaps on $K_c$--$\Gamma_c$ are
			defined as in \tableref{tab:cells}.}
		\label{tab:blcells}
		\begin{ruledtabular}
			\begin{tabular}{lcccc}
				                                                & \multicolumn{2}{c}{$21.79^\circ$ (276 atoms)} & \multicolumn{2}{c}{$23.41^\circ$ (429 atoms)}                                             \\
				                                                & SIESTA                                        & model                                         & SIESTA              & model               \\
				\hline
				CB($\Gamma_c$)$-E_D$                            & $+0.037$                                      & $+0.037$                                      & $+0.064$            & $+0.064$            \\
				gap of the touching bands at $K_c$ (meV)        & 7.8                                           & 7.9                                           & 7.9                 & 7.8                 \\
				dimer bands at $K_c$                            & $-0.230$ / $+0.240$                           & $-0.242$ / $+0.253$                           & $-0.231$ / $+0.240$ & $-0.242$ / $+0.252$ \\
				$m^*$, electron / hole ($m_e$)                  & 0.062 / 0.069                                 & 0.063 / 0.071                                 & 0.065 / 0.073       & 0.066 / 0.074       \\
				anticrossing gap, touching / dimer branch (meV) & 27 / 33                                       & 29 / 33                                       & 25 / 27             & 29 / 31             \\
				$E_F-E_D$                                       & $-0.083$                                      & --                                            & $-0.022$            & --                  \\
			\end{tabular}
		\end{ruledtabular}
	\end{table*}

	The \sbte{} conduction-band minimum lies 37 and $64\meV$ above $E_D$, which is 12--$13\meV$ higher than on the monolayer and
	translates into $\Delta_{\rm DFT}=14.2$ and $41.8\meV$. The touching bands are not degenerate at $K_c$: SIESTA shows two Kramers
	doublets split by 7.8 and $7.9\meV$, where the upper one resides on the bottom layer and the lower one on the top layer facing
	the QL. About 2--$3\meV$ of this gap arise from the level repulsion with the \sbte{} bands through $t(d)$. The remainder is
	reproduced by a layer asymmetry of $u=-6$ and $-5\meV$, which we interpret as the residual electrostatic potential step across
	the bilayer at the \sbte{} interface. The dispersion of the bilayer is essentially unaffected by the QL: the dimer bands shift by
	at most $5\meV$ with respect to the isolated bilayer, and the model reproduces the masses of the touching bands to within
	$0.002\,m_e$ and the graphene-dominated states close to $K_c$ with an RMS error of 6--$7\meV$.

	Both graphene branches above $E_D$, i.e., the touching band and the dimer band, anticross with the lowest \sbte{} band on
	$K_c$--$\Gamma_c$. The gaps of 25--$33\meV$ in SIESTA and 29--$33\meV$ in the model are smaller than for the monolayer by about
	a factor of $1/\sqrt2$, because the bilayer states at the crossing carry only about half of their weight on the top layer, which
	is the only one that couples to \sbte{}. As for the monolayer, the Fermi level is pinned 0.09--$0.12\eV$ below the \sbte{}
	conduction-band minimum, which places it 83 and $22\meV$ below $E_D$.

	\subsection{Displacement field}
	\label{app:blgate}
\begin{figure*}[tb]
		\includegraphics[width=\textwidth]{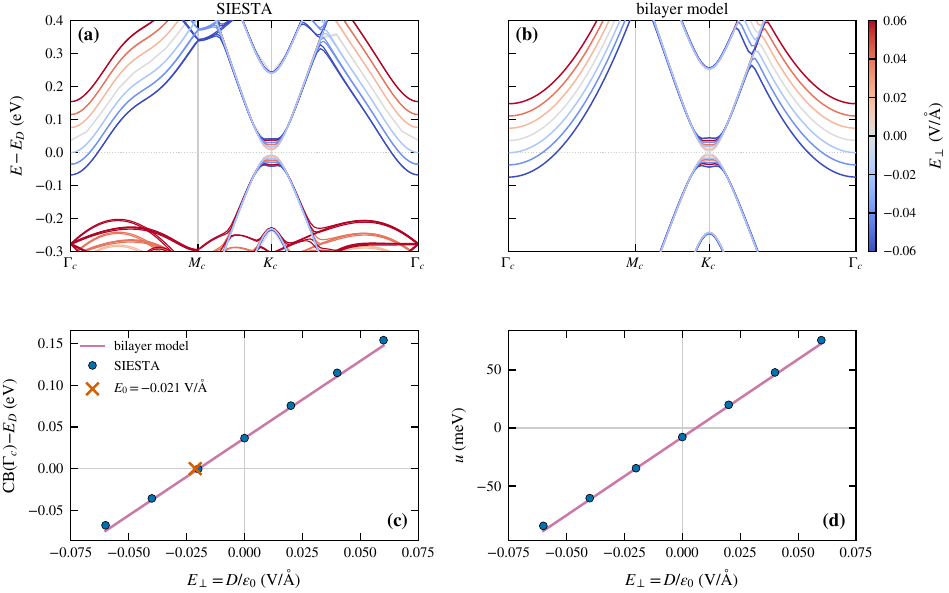}
		\caption{The $21.79^\circ$ bilayer cell under a perpendicular field. (a)~SIESTA bands for all fields (color), with energies
			relative to the gap center $E_D$ of each calculation. (b)~Bilayer model with the field entering via
			\equsref{eq:bleps}{eq:blfield} with $\lambda_\Delta=1.86\,e\Ang$ and $s=0.38$. (c)~Offset CB($\Gamma_c$)$-E_D$ and
			(d)~layer asymmetry $u$ as a function of the field for SIESTA (circles) and the model (lines); the cross marks $E_0$.}
		\label{fig:blgate}
	\end{figure*}

	We compute the $21.79^\circ$ bilayer cell with the field of \secref{app:gate} for $E_\perp=\pm0.02$, $\pm0.04$ and
	$\pm0.06\,$V/\Ang\ [\figref{fig:blgate}(a)]. Under the field, we define $E_D$ as the center of the two touching doublets at
	$K_c$ and the layer asymmetry $u_{\rm DFT}$ as their signed splitting, which is positive if the top-layer doublet is the upper
	one. Both quantities respond linearly to the field [\figref{fig:blgate}(c,d)],
	CB($\Gamma_c$)$-E_D=39.6\meV+1.86\,e\Ang\cdot E_\perp$ and $u_{\rm DFT}=-6.2\meV+1.34\,e\Ang\cdot E_\perp$. The offset vanishes
	at $E_0=-0.021\,$V/\Ang, close to the value of the monolayer cell, and the layer asymmetry changes sign at $+0.005\,$V/\Ang.

	Since the field only changes electrostatic potentials, it enters the model through the on-site energies of the three layers,
	\begin{align}
		\varepsilon_{1,2} & =\varepsilon_C\mp\tfrac12u(E_\perp),\nonumber \\
		\varepsilon_S     & =\varepsilon_C+\Delta(E_\perp)-6(h_1+h_2),
		\label{eq:bleps}
	\end{align}
	with
	\begin{equation}
		u(E_\perp)=u_0+s\,d_{BL}\,E_\perp,\qquad \Delta(E_\perp)=\Delta_0+\lambda_\Delta E_\perp .
		\label{eq:blfield}
	\end{equation}
	Here $u_0$ and $\Delta_0$ are the zero-field values of \secref{app:blsiesta}, and the factor $s$ accounts for the screening
	of the field by the bilayer. Taking this screening into account is essential, as the bare potential drop $E_\perp d_{BL}$ would
	open the gap of the touching bands 2.6 times too fast. From the linear fits to the SIESTA data we obtain $s=0.38$ and
	$\lambda_\Delta=1.86\,e\Ang$; the planar-averaged Hartree potential of the SIESTA calculations independently yields 0.37 and
	$1.88\,e\Ang$. With these values the model reproduces the SIESTA offset to within $7\meV$ and the layer asymmetry to within
	$5\meV$ at all fields, as well as the bands [\figref{fig:blgate}(b)]. The lever arm $\lambda_\Delta$ is larger than for the
	monolayer because $E_D$ is the mean of the two layer potentials, such that half of the potential drop across the bilayer adds
	to the drop between the top layer and the QL.

	In the model with the parameters of the $21.79^\circ$ cell, the \sbte{} conduction-band minimum at $\Gamma_c$ and the
	conduction-band minimum of the bilayer close to $K_c$ coincide at $E^*=-0.013\,$V/\Ang, where the gap of the touching bands is $24\meV$. The fields $E_0$ and $E^*$ correspond to 1.2
	and $0.7\,$V per gate for 20\,nm of hBN on each side. The remarks of \secref{app:gate} on the field direction, the Fermi level
	and the residual basis offset apply here as well.

	\subsection{Larger cells}
	\label{app:blfamily}
\begin{figure*}[tb]
		\includegraphics[width=\textwidth]{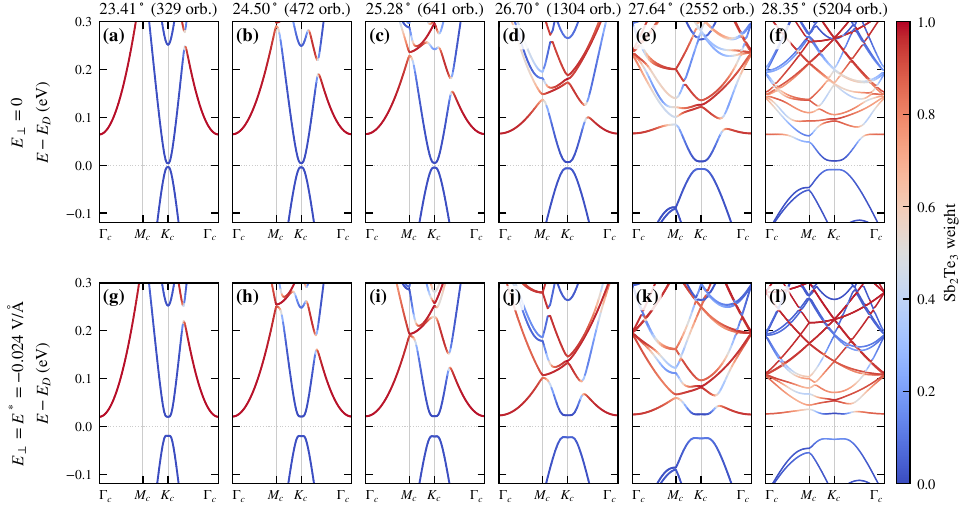}
		\caption{Bilayer model for the cells with $m=5$--20 at zero field (a--f) and at $E^*=-0.024\,$V/\Ang\ (g--l). The color encodes
			the \sbte{} weight, and energies are relative to the gap center $E_D$. At zero field the lowest conduction band is the upper
			touching band of the bilayer, $0.06\eV$ below the \sbte{} minimum. At $E^*$ the \sbte{} minimum at $\Gamma_c$ and the bilayer
			band at $K_c$ form a degenerate two-valley conduction-band edge, and the anticrossing of the bilayer band with the folded \sbte{}
			band on $K_c$--$\Gamma_c$ descends towards this edge for $\theta\to30^\circ$.}
		\label{fig:blfamily}
	\end{figure*}

	With the parameters of the $23.41^\circ$ cell ($\Delta_0=41.8\meV$, $u_0=-5\meV$) and the values of $s$ and $\lambda_\Delta$
	from \secref{app:blgate}, we evaluate the bilayer model for the cells with $m=5$, 6, 7, 10, 14 and 20
	($\theta=23.41^\circ$--$28.35^\circ$) at zero field and at the field $E^*$ at which the \sbte{} minimum at $\Gamma_c$ and the
	conduction-band minimum of the bilayer coincide. For the $23.41^\circ$ parameters this is $E^*=-0.024\,$V/\Ang, i.e., $1.4\,$V
	per gate for 20\,nm of hBN. \figref{fig:blfamily} shows the low-energy bands and \tableref{tab:blfamily} their
	characteristic features.

	\begin{table*}[tb]
		\caption{Characteristic features of the bilayer model for the cells of \figref{fig:blfamily} at zero field and at
			$E^*=-0.024\,$V/\Ang. Energies are given in eV relative to the gap center $E_D$ at $K_c$. CB($\Gamma_c$) is the \sbte{}
			conduction-band minimum; CB$_{\rm BL}$ and VB$_{\rm BL}$ are the edges of the touching bands along the path, with the top-layer
			fraction of the conduction-band edge in parentheses. The last column gives the \sbte{} state at $K_c$ and the gap and midpoint
			energy of the anticrossing of the touching branch with the folded \sbte{} band on $K_c$--$\Gamma_c$.}
		\label{tab:blfamily}
		\begin{ruledtabular}
			\begin{tabular}{lccccccc}
				$\theta$      & $m$ & $E_\perp$ (V/\Ang) & CB($\Gamma_c$) & CB$_{\rm BL}$ (top fr.) & VB$_{\rm BL}$ & gap at $K_c$ (meV) & \sbte{} at $K_c$; anticrossing \\
				\hline
				$23.41^\circ$ & 5   & 0                  & $+0.064$       & $+0.004$ (0.00)         & $-0.004$      & 7.8                & 0.515; 29\,meV at $+0.26$      \\
				$24.50^\circ$ & 6   & 0                  & $+0.065$       & $+0.004$ (0.00)         & $-0.004$      & 8.8                & 0.379; 29\,meV at $+0.21$      \\
				$25.28^\circ$ & 7   & 0                  & $+0.065$       & $+0.005$ (0.00)         & $-0.005$      & 9.9                & 0.297; 30\,meV at $+0.17$      \\
				$26.70^\circ$ & 10  & 0                  & $+0.066$       & $+0.006$ (0.00)         & $-0.006$      & 12.8               & 0.173; 29\,meV at $+0.11$      \\
				$27.64^\circ$ & 14  & 0                  & $+0.066$       & $+0.008$ (0.00)         & $-0.008$      & 15.8               & 0.122; 29\,meV at $+0.09$      \\
				$28.35^\circ$ & 20  & 0                  & $+0.064$       & $+0.009$ (0.00)         & $-0.009$      & 18.4               & 0.092; 25\,meV at $+0.07$      \\
				\hline
				$23.41^\circ$ & 5   & $-0.024$           & $+0.020$       & $+0.020$ (0.00)         & $-0.020$      & 40.2               & 0.470; 31\,meV at $+0.24$      \\
				$24.50^\circ$ & 6   & $-0.024$           & $+0.021$       & $+0.021$ (0.01)         & $-0.020$      & 41.3               & 0.334; 33\,meV at $+0.17$      \\
				$25.28^\circ$ & 7   & $-0.024$           & $+0.021$       & $+0.021$ (0.01)         & $-0.020$      & 42.5               & 0.229; 31\,meV at $+0.14$      \\
				$26.70^\circ$ & 10  & $-0.024$           & $+0.023$       & $+0.023$ (0.01)         & $-0.023$      & 46.3               & 0.133; 31\,meV at $+0.08$      \\
				$27.64^\circ$ & 14  & $-0.024$           & $+0.025$       & $+0.025$ (0.03)         & $-0.024$      & 50.5               & 0.081; 24\,meV at $+0.05$      \\
				$28.35^\circ$ & 20  & $-0.024$           & $+0.026$       & $+0.026$ (0.06)         & $-0.026$      & 54.1               & 0.053; 18\,meV at $+0.04$      \\
			\end{tabular}
		\end{ruledtabular}
	\end{table*}

	At zero field the alignment is independent of the twist angle, with CB($\Gamma_c$) at 64--$66\meV$, whereas the gap of the
	touching bands grows from 8 to $18\meV$ between $23.41^\circ$ and $28.35^\circ$. The reason is that the part of the gap induced
	by $t(d)$ grows as the folded \sbte{} band at $K_c$ descends from $0.52$ to $0.09\eV$; since $|K_c|\to0$ at $30^\circ$, this band
	approaches the \sbte{} band minimum. The anticrossing of the touching branch with it, with a gap of 25--$30\meV$, follows it
	down from $0.26$ to $0.07\eV$.

	At $E^*$ the \sbte{} minimum at $\Gamma_c$ and the conduction-band minimum of the bilayer at $K_c$ are degenerate to within
	$0.3\meV$ in all six cells, since the effective $\Delta$ and $u$ are the same in every cell. The heterostructure then has a
	two-valley conduction-band edge, formed by \sbte{} at $\Gamma_c$ and by the bottom graphene layer at $K_c$. The gap of the
	touching bands grows from 40 to $54\meV$ towards $30^\circ$. Most importantly, the anticrossing of the bilayer band with the
	folded \sbte{} band descends towards the common band edge, from $0.22\eV$ above it at $23.41^\circ$ to $13\meV$ at $28.35^\circ$.
	The lowest conduction band thereby narrows from $0.33\eV$ at $23.41^\circ$ to $35\meV$ at $27.64^\circ$ and $10\meV$ at
	$28.35^\circ$, where it is separated from all higher bands by 7--$9\meV$ [\figref{fig:blfamily}(k,l)]. Towards $30^\circ$ the
	moir\'e hybridization thus reaches the conduction-band edge itself and creates an isolated flat band, which carries a \sbte{}
	weight of 0.9 at $\Gamma_c$ and none at $K_c$. A field scan of the $28.35^\circ$ cell shows that this band stays separated from
	its neighbors between about $-0.01$ and $-0.03\,$V/\Ang; at more negative fields the \sbte{} manifold drops below the bilayer
	band edge and the low-lying bands touch.

	Three caveats apply. The lever arm and the screening factor are those of the $21.79^\circ$ cell; since the $30^\circ$ approximant
	of \secref{app:gate} responds more weakly to the field, $\lambda_\Delta$ may decrease towards $30^\circ$ and $|E^*|$ grow
	correspondingly. The Fermi level is not part of the model and lies in the valence band of the bilayer at $E^*$ unless the
	carrier density is set independently by the gates. And the single-band \sbte{} layer places the crossing energies somewhat too
	low (\secref{app:siesta}); as in \secref{app:refined}, we expect the features controlled by the coupling to graphene to be
	robust against the choice of the \sbte{} layer, in contrast to the density of folded \sbte{} bands above $\approx0.1\eV$.

	\subsection{Experimental bilayer parameters}
	\label{app:blswm}
\begin{figure*}[tb]
		\includegraphics[width=\textwidth]{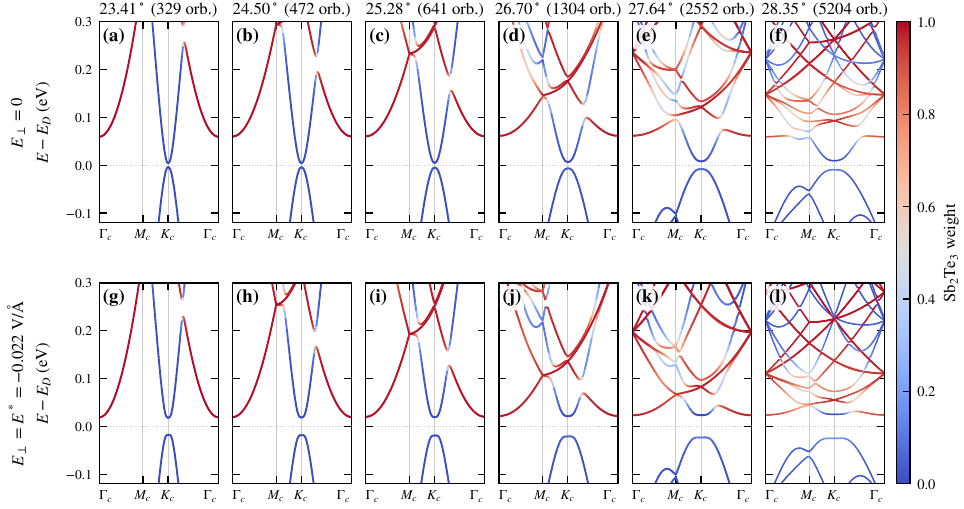}
		\caption{Same as \figref{fig:blfamily}, but with the experimental bilayer parameters of \refcite{Kuzmenko2009}
			($\gamma_0=3.16$, $\gamma_1=0.381$, $\gamma_3=0.38$, $\gamma_4=0.14$, $\Delta'=0.022\eV$, $d_{BL}=3.35\,\Ang$) and the
			corresponding $E^*=-0.022\,$V/\Ang.}
		\label{fig:blswm}
	\end{figure*}

	To test the sensitivity of these results to the bilayer parameters, we repeat the calculations of \secref{app:blfamily} with
	the experimental parameters of \refcite{Kuzmenko2009}, $\gamma_0=3.16$, $\gamma_1=0.381$, $\gamma_3=0.38$, $\gamma_4=0.14$,
	$\Delta'=0.022\eV$ and $d_{BL}=3.35\,\Ang$, inserted into \equref{eq:HBLk} and leaving everything else unchanged. The field
	at which the two conduction-band minima coincide in the $23.41^\circ$ cell changes from $-0.024$ to $E^*=-0.022\,$V/\Ang. The
	result, shown in \figref{fig:blswm}, is very similar to \figref{fig:blfamily}. At zero field the band edges and the gap of
	the touching bands agree to within $1\meV$ and the offset CB($\Gamma_c$)$-E_D$ to within $5\meV$. At $E^*$ the two
	conduction-band minima are again degenerate in every cell (to within $1.4\meV$), and the gap at $K_c$ grows from 36 to $50\meV$
	instead of from 40 to $54\meV$. The anticrossing gaps of the touching branch with the folded \sbte{} band are 32--$36\meV$
	instead of 29--$33\meV$ at small angles. At $28.35^\circ$ the lowest conduction band at $E^*$ is $20\meV$ wide instead of
	$10\meV$ and approaches the next band to within $2\meV$. The two-valley conduction-band edge at $E^*$, the angle-independent
	alignment and the moir\'e hybridization reaching the band edge towards $30^\circ$ are therefore insensitive to the bilayer
	parameters, whereas the isolation of the flat band at $28.35^\circ$ is weaker for the experimental parameters.

\end{appendix}

\end{document}